\documentclass[12pt,a4paper]{report}

\usepackage[utf8]{inputenc}
\usepackage[margin=2.5cm]{geometry}
\usepackage{setspace}
\usepackage{graphicx}
\usepackage{amsmath}
\usepackage{amssymb}
\usepackage{booktabs}
\usepackage{hyperref}
\usepackage{xcolor}
\usepackage{fancyhdr}
\usepackage{listings}
\usepackage{longtable}

\definecolor{codegreen}{rgb}{0,0.6,0}
\definecolor{codegray}{rgb}{0.5,0.5,0.5}
\definecolor{codepurple}{rgb}{0.58,0,0.82}
\definecolor{backcolour}{rgb}{0.95,0.95,0.92}

\lstdefinestyle{pythonstyle}{
    backgroundcolor=\color{backcolour},   
    commentstyle=\color{codegreen},
    keywordstyle=\color{magenta},
    numberstyle=\tiny\color{codegray},
    stringstyle=\color{codepurple},
    basicstyle=\ttfamily\footnotesize,
    breakatwhitespace=false,         
    breaklines=true,                 
    captionpos=b,                    
    keepspaces=true,                 
    numbers=left,                    
    numbersep=5pt,                  
    showspaces=false,                
    showstringspaces=false,
    showtabs=false,                  
    tabsize=2
}
\hypersetup{
    colorlinks=true,
    linkcolor=black,
    citecolor=black,
    urlcolor=blue
}

\begin{document}

\begin{titlepage}
    \centering
    \vspace*{0cm}
    
    \includegraphics[width=0.35\textwidth]{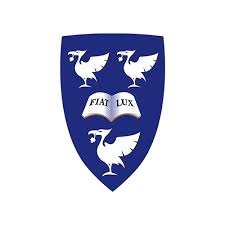}\\[1cm]
    
    {\large \textbf{COMP390 Honours Year Project}}\\[0.5cm]
    {\large 2025-26}\\[1.5cm]
    
    {\Huge \textbf{Dissertation}}\\[1.5cm]
    
    {\LARGE \textbf{Quantitative Analysis of ESG\\Micro-Investment Strategies\\[0.3cm]Using Monte Carlo Simulation}}\\[1.5cm]
    
    {\large
    \textbf{Student Name:} David Wild\\[0.3cm]
    \textbf{Course:} Computer Science Honours\\[0.3cm]
    \textbf{Supervisor:} Othon Michail\\[0.5cm]
    \textbf{Submission Date:} 8 May 2026\\[0.5cm]
    }
    
    School of Electrical Engineering, Electronics and Computer Science\\
    University of Liverpool
    
    \vfill
\end{titlepage}

\chapter*{Acknowledgements}
\addcontentsline{toc}{chapter}{Acknowledgements}

I would like to thank my supervisor, Othon Michail, for his guidance and feedback throughout this project. His input during our regular meetings helped me stay on track and make better decisions about the scope and direction of the research. A summary of key supervisor interactions is listed below:

\begin{itemize}
    \item \textbf{September 2025:} Project allocation confirmed. Othon suggested the money tracking app could include expense and income logging, spending categories, overview plots, and saving goals. I proposed extending it to include ESG micro-investment with Monte Carlo simulation.
    \item \textbf{October 2025:} First meeting held on 6 October via Microsoft Teams. Detailed proposal draft submitted for review on 22 October.
    \item \textbf{November 2025:} Othon provided feedback on the detailed proposal.
    \item \textbf{January 2026:} Progress update sent on 26 January after completing the working prototype (Data Pipeline, Simulation Engine, Statistical Validation Framework, Web Platform). Meeting held 4 February at 2pm in Othon's office.
    \item \textbf{March 2026:} Draft 3.0 submitted on 27 March. Othon advised adding more testing and design diagrams such as DFD and UML.
    \item \textbf{April 2026:} Draft 5.1 submitted on 2 April with five new sections from the marking guide (105 pages). Meeting requested on 18 April to discuss word count (28,000 words) and interview preparation. Othon confirmed no need to cut down given the project scope and advised to expect natural follow-up questions from the video, with possible screen sharing for code walkthrough.
    \item \textbf{May 2026:} Stuart Thomason (module coordinator) advised that while there is no strict word limit, the dissertation length should be mindful of markers' time. The dissertation was trimmed to reduce repeated content in response to this feedback.
    \item \textbf{May 2026:} Final draft reviewed by Othon. He noted the dissertation was of a high standard and that a lot of effort had been put in. He flagged stretched figures (4.1, 4.2, 4.3), a code listing line numbering issue, a quote mark error, and reference ordering, all of which were corrected before submission.
\end{itemize}

I also want to acknowledge that Claude (Anthropic, 2025) was used as an AI assistant during this project. The Monte Carlo simulation code was generated with Claude's assistance on 22 January 2026, and Claude was also used to help with drafting and reviewing sections of this dissertation. This usage is declared in accordance with the University of Liverpool's policy on AI tools in assessed work. System architecture, data flow, page flow, and UML component diagrams were created using draw.io (diagrams.net), a free open-source diagramming tool.

Finally, thank you to my family and friends for their support over the past year.

\begin{titlepage}
    \centering
    \vspace*{0cm}
    
    \includegraphics[width=0.35\textwidth]{liverpool_logo.jpg}\\[1cm]
    
    {\large \textbf{COMP390 Honours Year Project}}\\[0.5cm]
    {\large 2025-26}\\[1.5cm]
    
    {\Huge \textbf{Dissertation}}\\[1.5cm]
    
    {\LARGE \textbf{Quantitative Analysis of ESG\\Micro-Investment Strategies\\[0.3cm]Using Monte Carlo Simulation}}\\[3cm]
    
    {\large
    Computer Science Honours\\[0.5cm]
    }
    
    School of Electrical Engineering, Electronics and Computer Science\\
    University of Liverpool
    
    \vfill
\end{titlepage}

\chapter*{Abstract}
\vspace{-0.5cm}
\addcontentsline{toc}{chapter}{Abstract}

This dissertation investigates whether ESG (Environmental, Social, and Governance) micro-investment strategies can generate meaningful returns for UK retail investors since round-up investing, where spare change from daily purchases is automatically invested in ESG funds, has seen growing commercial adoption, yet no peer-reviewed study has examined its performance with statistical thoroughness. Using Monte Carlo simulation with 10,000 synthetic users across UK income quintiles (1,000 scenarios each, totalling 10+ million paths), the research combines real Yahoo Finance market data with ONS household expenditure figures to model outcomes over a 5-year horizon. The project also delivers a Streamlit-based fintech web application with accessibility compliance, responsive design, and interactive portfolio projections, which I believe strengthens the practical contribution of the research.
The results show an average 5-year return of approximately 36\% (yearly parameter mode) with 84.6\% probability of profit. Percentage returns are statistically identical across all income quintiles ($p > 0.05$), confirming that the strategy does not favour wealthier households which was one of the most exciting findings throughout the project. The ESG round-up strategy outperforms a savings account (approximately 10.5\% over 5 years with weekly deposits at 4\% annual interest) while achieving returns close to the S\&P 500 (SPY: 14.48\% annual versus ESGU: 13.29\%). Walk-forward analysis achieved 75\% overall predictive accuracy (15/20 correct): 15/15 under normal market conditions and 0/5 during the 2022 downturn, which is expected given the limitations of the GBM model. Convergence testing, bootstrap confidence intervals, and hypothesis testing further confirmed reliability ($p < 0.001$).

The research contributes the first statistically validated academic study of round-up investing, income-based equity analysis using UK household data, confirmation of equitable returns across socioeconomic groups, a professional fintech application, and a replicable Monte Carlo framework. Therefore, the findings suggest round-up micro-investing can offer meaningful wealth accumulation for UK households across all income levels.

\chapter*{Statement of Ethical Compliance}
\addcontentsline{toc}{chapter}{Statement of Ethical Compliance}

This project was classified as \textbf{Category B2} (open datasets, no human participants) under the University of Liverpool's Research Ethics Framework since no personal data was collected, processed, or stored at any point during the research. All data sources are publicly available: ONS Family Spending reports \cite{ons2024} (published under the Open Government Licence), Yahoo Finance Application Programming Interface (API) market data \cite{aroussi2023}, and Bank of England yield curve data \cite{bankofengland2024}. The 10,000 synthetic user profiles used in the simulation are statistical abstractions generated from aggregated ONS quintile averages, not real individuals. Therefore, the ethical guidance provided by the Department of Computer Science and Informatics was followed throughout this project.

\tableofcontents
\listoffigures
\listoftables

\chapter{Introduction}
\label{ch:introduction}

\section{Motivation and Context}

The world of retail investing has changed considerably over the past decade, largely driven by technological innovation and shifting consumer priorities since Environmental, Social, and Governance (ESG) investing has grown from a niche institutional practice into mainstream retail adoption, with global sustainable fund assets reaching \$2.7 trillion in 2023 \cite{morningstar2023}. At the same time, micro-investment platforms that make use of mobile technology and behavioural finance principles have opened up market access to individuals who were previously excluded from traditional wealth-building which truly captivated my attention since I have not previously encountered a research area where financial inclusion and sustainable investing intersect so directly.

Where these two trends meet, sustainable finance and accessible investment technology, there is both opportunity and responsibility. While there is a well-established body of literature examining ESG fund performance from institutional perspectives, academic research has largely overlooked the intersection of sustainable investing with micro-investment strategies aimed specifically at retail participants. The ``round-up'' investment model, where spare change from daily transactions is automatically directed into investment portfolios, is a behavioural finance innovation that removes the traditional barriers of capital requirements, investment knowledge, and decision-making complexity. The first instance I realised the potential of this area was when I discovered that despite platforms like Acorns and Moneybox serving millions of users globally, no peer-reviewed study had actually validated whether these strategies deliver equitable returns across different income groups.

In addition, the United Kingdom is a particularly relevant setting for this research. ONS data \cite{ons2024} shows significant household expenditure stratification across income quintiles, with weekly spending ranging from approximately £350 for the lowest quintile to over £850 for the highest. This variation raises a fundamental question about financial inclusion: can automated micro-investment strategies provide equitable wealth-building opportunities across socioeconomic groups, or do they inadvertently favour higher-income households that have greater discretionary spending?

This means that my motivation for this research comes from two objectives: advancing academic knowledge in sustainable retail finance while also developing the kind of technical sophistication that is applicable to quantitative finance careers. The project brings together Monte Carlo simulation, statistical validation methodologies, and professional software development, all of which are directly relevant to financial risk modelling and portfolio optimisation in institutional settings. Therefore, I would really like this research to push my abilities in quantitative analysis and strengthen my understanding of how simulation techniques are applied in the financial industry.

\section{Research Gap}
Despite the growing commercial adoption of round-up investment platforms such as Acorns, Moneybox, and Raiz \cite{gonzalez2023}, there is surprisingly little careful academic analysis of how well these strategies actually work, particularly within UK-specific contexts and across varied income demographics. Most existing studies focus on traditional portfolio construction for institutional investors or high-net-worth individuals, leaving micro-investment strategies underexplored from both performance and equity perspectives. This distinction truly captivated my attention since American platforms dominate the market and literature, yet UK household spending patterns, financial behaviours, and regulatory environments differ materially from those in the United States.

A systematic search of Google Scholar using terms including `round-up investing performance', `micro-investment strategy returns', `round-up investment UK', and `micro-investing income inequality' turned up no peer-reviewed quantitative studies examining round-up strategy performance or income-stratified outcomes in the United Kingdom. The closest related work is Gonzalez-Arcos et al. \cite{gonzalez2023}, which focuses on behavioural adoption of micro-investing platforms rather than quantitative performance analysis across income demographics. Therefore, this dissertation provides the first UK-based statistically validated study of round-up micro-investment strategy performance across income quintiles.

Critical gaps in current knowledge include the absence of statistical validation, since commercial platforms offer projected returns without transparent methodology or peer-reviewed validation of underlying models. On top of that, no existing research examines whether round-up strategies benefit households equitably across income quintiles or disproportionately favour higher earners, which is an area I am extremely passionate about given the implications for financial inclusion. UK-specific empirical evidence is also lacking since American data cannot be directly applied to the UK context where ONS household expenditure data \cite{ons2024} shows a very different spending distribution across income groups. Finally, theoretical models often exclude or oversimplify transaction fees, platform charges, and frequency-dependent costs that significantly impact small-value investing.

This dissertation sets out to address these gaps through thorough Monte Carlo analysis grounded in relatively authentic UK household expenditure data and validated through multiple statistical methodologies. I believe this research will strengthen the academic understanding of how micro-investment strategies perform for UK retail investors across all income levels.

\section{Research Questions}
This investigation is built around three interrelated research questions which I believe are essential to understanding whether round-up micro-investing can genuinely work for UK households across all income levels.

The first research question (RQ1) concerns expected outcomes for median households: what is the expected portfolio value after 5 years for median-income UK households employing an ESG round-up investment strategy, and what is the probability distribution of potential outcomes? The second research question (RQ2) examines performance across income levels, since I am particularly interested in whether lower-income households achieve proportionally equivalent returns, or whether the strategy exhibits an inherent bias favouring higher earners. This was one of the most intriguing parts of the research because the implications for financial inclusion are significant if the strategy turns out to disproportionately benefit wealthier households. The third research question (RQ3) addresses comparative performance: how does the ESG round-up strategy perform relative to alternative investment vehicles available to UK retail investors, specifically the S\&P 500 index and a standard savings account, over a 5-year horizon?

These questions are relevant to both the academic understanding of micro-investment efficacy and practical platform design considerations for financial inclusion.

\section{Aims and Objectives}
The project has four primary aims which I hope will push my abilities in quantitative analysis and software development while contributing original research to an underexplored area.

The first aim is to develop a reliable Monte Carlo framework by constructing a statistically validated simulation engine implementing Geometric Brownian Motion with authentic market parameters, capable of modelling 10+ million investment paths with computational efficiency. The second aim is to ensure result reliability by applying thorough validation methodologies including convergence testing, walk-forward analysis, bootstrap confidence intervals, and hypothesis testing. I thrive on the challenges that each individual validation technique offers in its analysis and interpretation, therefore the third aim is to demonstrate technical sophistication by building a professional-grade fintech application exhibiting industry-standard practices in software architecture, data pipeline design, user interface development, and code quality. Finally, the fourth aim is to contribute original empirical analysis by providing the first UK-based statistically validated quantitative study of round-up investing performance using real household data, applying established Monte Carlo methodologies to an underexplored research domain.

These aims try to balance academic contribution with a practical demonstration of the technical skills used in real world quantitative finance.

\section{Dissertation Structure}
The rest of this dissertation is organised as follows:

\textbf{Chapter 2: Background and Literature Review} covers the theoretical foundations, examining ESG investing performance, micro-investment behavioural mechanisms, Monte Carlo simulation in finance, portfolio theory fundamentals, and UK household expenditure patterns.

\textbf{Chapter 3: Methodology} details the research design, data sources, Monte Carlo simulation framework, model enhancements, and statistical validation procedures.

\textbf{Chapter 4: System Design and Implementation} describes the technical architecture encompassing data acquisition pipelines, simulation engine design, web application development, and visualisation components.

\textbf{Chapter 5: Results and Analysis} presents empirical findings including performance metrics, income quintile analysis, risk assessment, scenario comparisons, and statistical validation outcomes.

\textbf{Chapter 6: Discussion} interprets results within broader contexts, compares findings with existing literature, acknowledges limitations, proposes future enhancements, and extracts practical implications.

\textbf{Chapter 7: Conclusion} synthesises research contributions and provides definitive answers to the three core research questions.

\chapter{Background and Literature Review}
\label{ch:background}
This chapter covers the theoretical foundations needed for the research, looking at five interconnected areas: ESG investing and sustainable finance principles, micro-investment strategies and the behavioural mechanisms behind them, Monte Carlo simulation methodologies in financial modelling, portfolio theory and risk metrics, and UK household expenditure patterns. Since this research sits at the intersection of several disciplines, I believe it is important to establish a thorough understanding of each area before the methodology and results are presented in the next chapters.

\section{ESG Investing and Sustainable Finance}
Environmental, Social, and Governance (ESG) investing integrates non-financial criteria into investment decisions, reflecting a growing recognition that how sustainably a company operates can influence its long-term financial performance and exposure to systemic risk \cite{huang2021}. The ESG framework covers environmental considerations (carbon emissions, resource depletion), social factors (labour practices, human rights), and governance structures (board composition, shareholder rights) \cite{huang2021}. I was extremely fascinated when I learnt about the ongoing academic debate around whether ESG funds actually deliver competitive returns or whether investors are accepting a financial trade-off for sustainability benefits.

P\'{a}stor et al. \cite{pastor2021} argue that ESG funds should theoretically produce lower expected returns in equilibrium, since investors accept a financial trade-off for non-pecuniary benefits. Their model predicts that ESG assets trade at premium valuations, which leads to inferior future returns. The empirical picture, however, is more complicated since Berg et al. \cite{berg2022} found substantial divergence across ESG rating providers, with correlations ranging only 0.38--0.71. Friede et al. \cite{friede2015}, in a meta-analysis covering over 2,000 empirical studies, found a majority-positive relationship between ESG criteria and corporate financial performance. Huang \cite{huang2021}, reviewing 21 meta-analytical studies, similarly finds a positive and statistically significant but economically modest relationship between ESG performance and financial performance. This suggests that ESG integration need not come with a return penalty, though the size of any benefit is still debated which made me further question my own assumptions about whether sustainable investing necessarily means sacrificing returns.

The funds used in this research were selected based on criteria commonly applied in ESG investment research: an index-tracking structure, substantial assets under management as a proxy for market acceptance and liquidity, and a minimum five-year track record to allow reliable Monte Carlo parameterisation \cite{friede2015, berg2022}. ESGU (iShares ESG Aware Morgan Stanley Capital International (MSCI) United States of America (USA) Exchange-Traded Fund (ETF)), SUSA (iShares MSCI USA ESG Select ETF), and DSI (iShares MSCI Kinder, Lydenberg, Domini (KLD) 400 Social ETF) all met these criteria over the 2020--2024 analysis period \cite{blackrock2024}. Their performance turned out to be comparable to the Standard and Poor's (S\&P) 500 benchmark (ESGU: 13.29\% annual return versus SPY: 14.48\%), which is consistent with the modest ESG performance differential that Huang \cite{huang2021} describes.

\section{Micro-Investment and Round-Up Strategies}
Micro-investment platforms use mobile technology and behavioural finance to lower the traditional barriers to investing. The ``round-up'' mechanism works by monitoring linked cards and automatically investing the spare change left over from each transaction. The reason the strategy works comes down to a few behavioural phenomena which I found extremely fascinating since they explain why such a simple mechanism can be so effective at encouraging people to invest who otherwise would not.

The first phenomenon is mental accounting, where individuals treat small amounts differently, experiencing minimal loss aversion for spare change. Thaler \cite{thaler1985} shows that consumers categorise expenditure into mental accounts, and small residual amounts (such as round-up contributions) are psychologically distinct from larger discretionary spending. The second phenomenon is the automation benefit, since removing active decisions circumvents inertia and procrastination. Madrian and Shea \cite{madrian2001} demonstrate the power of default options in savings behaviour: automatic enrolment in 401(k) plans dramatically increased participation rates, and the same principle applies to automated micro-investment. The third phenomenon is loss insensitivity, where rounding to whole numbers feels natural, making investment costs psychologically negligible. Kahneman and Tversky \cite{kahneman1979} establish that people feel losses more strongly than gains, but the negligible magnitude of round-up amounts falls below typical loss aversion thresholds. From this understanding, the behavioural finance element was an important foundation I encountered regularly throughout the research and allowed me to further strengthen my knowledge of how psychological factors drive financial decision-making.

Commercial platforms including Acorns (USA), Moneybox (UK), and Raiz (Australia) have built up significant user bases, with Acorns reporting over 14 million all-time customers \cite{acorns2025}, Moneybox reaching over one million UK customers \cite{moneybox2025}, and Raiz serving more than 336,000 active customers in Australia \cite{raiz2026}. Yet despite collectively serving millions of users globally, academic scrutiny of their actual performance remains limited since a systematic search of Google Scholar using terms including `micro-investing income inequality' and `round-up investment UK' found no peer-reviewed research examining performance stratification by income level \cite{gonzalez2023}.

\section{Monte Carlo Simulation in Finance}
Monte Carlo methods work by using repeated random sampling to model systems that involve uncertainty. In portfolio analysis, simulation generates thousands of possible future price paths, which makes it possible to estimate probability distributions for terminal portfolio values. Boyle \cite{boyle1977} was the first to apply Monte Carlo methods to option pricing in 1977, and later work by Glasserman \cite{glasserman2003} established detailed frameworks for financial engineering applications. This further strengthened my understanding of this approach when I learnt about how it could be applied to model the uncertainty inherent in micro-investment strategies since it allows for a thorough exploration of potential outcomes across different market conditions.

This dissertation uses Geometric Brownian Motion (GBM), which is the foundational stochastic process behind the Black--Scholes \cite{black1973} option pricing framework:
\begin{equation}
dS_t = \mu S_t \, dt + \sigma S_t \, dW_t
\end{equation}
where:
\begin{itemize}
    \item $S_t$ is the asset price at time $t$.
    \item $\mu$ is the drift parameter (annualised expected return).
    \item $\sigma$ is the volatility parameter (annualised standard deviation of returns).
    \item $dW_t$ is a Wiener process (Brownian motion), representing random market fluctuations.
    \item $dt$ is an infinitesimal time increment.
\end{itemize}
For discrete-time implementation \cite{hull2018}:
\begin{equation}
S_{t+\Delta t} = S_t \cdot \exp\left[\left(\mu - \frac{\sigma^2}{2}\right)\Delta t + \sigma\sqrt{\Delta t}\,Z\right]
\end{equation}
where:
\begin{itemize}
    \item $S_t$ is the asset price at time $t$.
    \item $S_{t+\Delta t}$ is the asset price one timestep later.
    \item $\mu$ is the annualised expected return (drift), estimated from historical log returns.
    \item $\sigma$ is the annualised volatility, estimated from the standard deviation of historical log returns.
    \item $\Delta t = 1/252$ represents one trading day (252 trading days per year is the standard equity market convention).
    \item $Z \sim N(0,1)$ is a standard normal random variable, introducing stochastic variation into each simulated price path.
    \item $\mu - \frac{\sigma^2}{2}$ is the drift correction term, accounting for the difference between arithmetic and geometric mean returns under log-normal assumptions \cite{hull2018}.
\end{itemize}
It is worth noting that GBM does assume log-normally distributed returns with constant drift and volatility, and real financial markets do not always follow these assumptions in practice. Also, Mandelbrot \cite{mandelbrot1963} showed that speculative prices have fat-tailed distributions where extreme events happen more frequently than normal distributions would predict, and Cont \cite{cont2001} documented that markets tend to go through periods where high volatility is followed by further high volatility, and that negative returns tend to increase future volatility more than positive returns of the same size. Personally one of the most demanding parts of the research was understanding these limitations and making the decision to use standard GBM despite them, which is acknowledged and discussed further in Section~\ref{sec:limitations}.

\section{Portfolio Theory and Risk Metrics}
Modern Portfolio Theory (MPT) \cite{markowitz1952} holds that rational investors seek to maximise expected return for a given level of risk. While this research focuses on single-asset micro-investment rather than multi-asset portfolio construction, MPT-derived risk metrics are still useful for characterising performance since they provide the tools needed to assess whether the round-up strategy delivers returns that justify the risk involved:
\begin{itemize}
    \item \textbf{Value-at-Risk (VaR):} Maximum expected loss at specified confidence level. Rockafellar and Uryasev \cite{rockafellar2000} formalised Conditional Value-at-Risk (CVaR) as a coherent risk measure better than VaR for optimisation purposes.
    \item \textbf{Conditional Value-at-Risk (CVaR):} Average loss in worst-case scenarios, also termed Expected Shortfall \cite{rockafellar2000}. Where VaR only tells you the point at which the worst losses begin at a given confidence level, CVaR goes further by capturing how severe those losses actually are beyond that point, which makes it a more informative measure of tail risk.
    \item \textbf{Maximum Drawdown:} Largest peak-to-trough decline during the investment period \cite{hull2018}.
    \item \textbf{Sharpe Ratio:} $(R_p - R_f) / \sigma_p$, where $R_p$ is the portfolio return, $R_f$ is the risk-free rate, and $\sigma_p$ is the total portfolio volatility. This measures risk-adjusted return by calculating excess return per unit of total volatility \cite{sharpe1966}.
    \item \textbf{Sortino Ratio:} $(R_p - R_f) / \sigma_d$, where $\sigma_d$ is the downside deviation. This is a modification of the Sharpe Ratio that penalises only downside volatility, making it more appropriate for asymmetric return distributions \cite{sortino1991}.
\end{itemize}

\section{UK Household Expenditure}
ONS Family Spending surveys \cite{ons2024} provide detailed expenditure breakdowns across income quintiles:
\begin{itemize}
    \item \textbf{Quintile 1 (Poorest):} £356.90 weekly.
    \item \textbf{Quintile 3 (Median):} £568.20 weekly.
    \item \textbf{Quintile 5 (Richest):} £857.30 weekly.
\end{itemize}
Transaction frequency scales linearly with expenditure. For round-up strategies, this means that investment amounts vary proportionally with income. This distinction has truly driven me to investigate whether lower-income households would be disadvantaged by investing smaller amounts or whether the proportional nature of the strategy would ensure equitable returns regardless of how much each household spends.

\section{Chapter Summary}
This chapter has laid out the multidisciplinary foundations needed for the micro-investment analysis that follows. The ESG literature provides context for what kind of returns to expect, behavioural finance explains why the round-up mechanism works, Monte Carlo theory justifies the modelling approach, risk metrics allow for thorough characterisation of outcomes, and ONS data grounds the analysis in real UK spending patterns. All these demanding areas have made me prefer working across multiple disciplines and to be persistent on learning new technical skills which I understand would be useful for the methodology and results that follow.

\chapter{Methodology}
\label{ch:methodology}

This chapter explains the research design, data acquisition procedures, Monte Carlo simulation framework, model enhancements, and statistical validation methods used to answer the three core research questions.

\section{Research Design}
The study uses a quantitative simulation-based methodology to analyse micro-investment strategy performance across diverse income demographics. Monte Carlo simulation is a well-established approach for modelling financial uncertainty \cite{glasserman2003, boyle1977}, and its use in portfolio analysis is well-documented in quantitative finance \cite{hull2018}. Coming across these established frameworks has encouraged me to apply them to the relatively underexplored area of micro-investment, and the approach has four components:

\begin{enumerate}
    \item \textbf{Population-based analysis:} 10,000 synthetic users distributed across UK income quintiles based on ONS expenditure data \cite{ons2024}. Synthetic user generation is implemented in \texttt{ons\_spending\_data.py}, which maps ONS Family Spending quintile averages to individual user profiles with corresponding weekly spending and round-up investment amounts.
    
    \item \textbf{Monte Carlo simulation:} 1,000 scenarios per user totalling 10+ million investment paths. The simulation engine (\texttt{monte\_carlo\_simulation.py}) implements Geometric Brownian Motion following the discrete-time formulation of Hull \cite{hull2018}, with parameters calibrated from real ESG fund data acquired via \texttt{fetch\_esg\_data\_api.py}. The choice of 1,000 simulations per user was validated through convergence testing (Section~3.5.1), following SIAM \cite{siam2024} recommendations for Monte Carlo convergence in financial applications.
    
    \item \textbf{5-year investment horizon:} This balances realistic retail investment timescales with computational tractability since five years is a commonly recommended minimum holding period for equity investments \cite{hull2018} and provides sufficient duration for the compounding effects of regular micro-investment to become observable.
    
    \item \textbf{Statistical validation:} Convergence testing, walk-forward analysis \cite{bailey2014}, bootstrap resampling \cite{efron1979}, and hypothesis testing. Validation scripts (\texttt{convergence\_test.py}, \texttt{walk\_forward\_analysis.py}, \texttt{statistical\_significance.py}) implement each methodology independently, enabling reproducible verification of results. Risk metrics are computed by \texttt{risk\_metrics.py}, and the complete analysis pipeline is orchestrated by \texttt{run\_analysis.py}.
\end{enumerate}
This design makes it possible to estimate probabilistic outcomes while keeping things computationally feasible and academically credible. The modular Python implementation means each component can be independently verified and modified.

\section{Data Sources}

\subsection{ESG Fund Data}

Historical price data was acquired via the Yahoo Finance API (yfinance Python library \cite{aroussi2023}) for the period 2020-01-01 to 2024-12-31. The primary fund used is the iShares ESG Aware MSCI USA ETF (ESGU), chosen based on the fund selection criteria set out in Chapter~\ref{ch:background} \cite{blackrock2024}.

Parameter estimation was done using daily adjusted closing prices, following the standard GBM calibration procedure described by Hull \cite{hull2018}:

\begin{itemize}
    \item \textbf{Log returns:} $r_t = \ln(S_t / S_{t-1})$, where $S_t$ is the asset price at time $t$ and $S_{t-1}$ is the asset price one day prior. Logarithmic returns are used rather than simple returns because they are additive over time and approximately normally distributed, satisfying the GBM assumption \cite{hull2018}.
    \item \textbf{Drift estimation:} $\mu = \overline{r} \times 252$ (annualised), where $\overline{r}$ is the mean daily log return. The daily mean log return is scaled by 252 trading days per year, the standard convention for equity markets \cite{hull2018}.
    \item \textbf{Volatility estimation:} $\sigma = \text{std}(r) \times \sqrt{252}$ (annualised). Daily standard deviation scales by $\sqrt{252}$ under the assumption of independent daily returns, a standard result from the properties of Brownian motion \cite{glasserman2003}.
\end{itemize}

These parameters were calculated directly from the downloaded ESGU price series using NumPy. For the full 2020--2024 period, the resulting values are:
\begin{itemize}
    \item Annual drift $\mu$: 13.29\%
    \item Annual volatility $\sigma$: 17.39\%
\end{itemize}

These values are in line with typical US large-cap equity returns and volatility over this period, which included the post-COVID recovery (2020--2021), the 2022 bear market, and the subsequent recovery (2023--2024). As a point of comparison, the S\&P 500 benchmark (SPY) achieved 14.48\% annual return with 17.12\% volatility over the same period, confirming that ESGU's parameters are representative of broad US equity market behaviour.

\subsection{ONS Household Expenditure Data}
Family Spending reports (Financial Year Ending (FYE) 2020--2024) \cite{ons2024} provided the weekly expenditure figures broken down by income group. These come from Table A7 ``High level expenditure by disposable income decile,'' where deciles (ten groups) were combined into quintiles (five groups) to give a clearer picture of spending across income levels:
\begin{table}[htbp]
\centering
\caption{ONS Weekly Household Expenditure by Quintile}
\begin{tabular}{lrr}
\toprule
\textbf{Quintile} & \textbf{Weekly Expenditure} & \textbf{Source} \\
\midrule
Q1 (Poorest 20\%) & £356.90 & ONS FYE 2024 \\
Q2 & £441.50 & ONS FYE 2024 \\
Q3 (Median) & £568.20 & ONS FYE 2024 \\
Q4 & £714.20 & ONS FYE 2024 \\
Q5 (Richest 20\%) & £857.30 & ONS FYE 2024 \\
\bottomrule
\end{tabular}
\end{table}

\subsection{Bank of England Economic Data}
As an attempt to make things as real as possible within the scope of this dissertation, historical 5-year gilt rates, which are the interest rates on UK government bonds with a 5-year maturity, provided a risk-free baseline of approximately 4\% over the study period \cite{bankofengland2024}. Consumer Price Index (CPI) inflation data from ONS \cite{ons2024} was used to support real return calculations. The analysis presents pre-tax returns; however, the Individual Savings Account (ISA) wrapper provides tax-free growth for investments well within the £20,000 annual allowance \cite{hmrc2024}, so post-tax returns would be the same as pre-tax returns for most round-up investors given the relatively small amounts involved.

\section{Monte Carlo Simulation Framework}

\subsection{Geometric Brownian Motion Implementation}

Asset price evolution is modelled using GBM with daily timesteps, following the discrete-time formulation from Hull \cite{hull2018} and implemented with the vectorised approach recommended by Glasserman \cite{glasserman2003} for computational efficiency:

\begin{lstlisting}[language=Python, caption=Core GBM Implementation]
def simulate_gbm(S0, mu_daily, sigma_daily, days, n_sims):
    dt = 1  # Daily timestep
    drift = (mu_daily - 0.5 * sigma_daily**2) * dt
    diffusion = sigma_daily * np.sqrt(dt)
    
    Z = np.random.standard_normal((n_sims, days))
    log_returns = drift + diffusion * Z
    log_prices = np.cumsum(log_returns, axis=1)
    
    prices = S0 * np.exp(log_prices)
    return prices
\end{lstlisting}

\subsection{Round-Up Calculation}
Weekly investment amounts are derived from expenditure as follows:
\begin{itemize}
    \item \textbf{Average transaction size:} £22.50 (UK retail average across all payment types \cite{brc2017}). UK Finance \cite{ukfinance2025} reports a lower average of £15.86 for contactless-only transactions, reflecting the trend towards more frequent, smaller payments. The higher all-payment average is retained as it covers the full range of household expenditure categories captured by ONS data, including larger non-contactless purchases.
    \item \textbf{Transactions per week:} Expenditure / £22.50.
    \item \textbf{Average round-up:} £0.50 per transaction. This is a modelling assumption derived from the expected value of a uniform distribution: $E[\text{Uniform}(0.01, 0.99)] = 0.50$.
    \item \textbf{Weekly investment:} Transactions $\times$ £0.50.
\end{itemize}
For the median quintile (£568.20/week), this works out as:
\begin{itemize}
    \item Estimated transactions: £568.20 / £22.50 = 25.3 per week.
    \item Weekly round-up: 25.3 $\times$ £0.50 = £12.62.
    \item 5-year total invested: £12.62 $\times$ 260 weeks = £3,281.
\end{itemize}
The median quintile is used as the primary example throughout this dissertation rather than the mean because income distributions are typically skewed by high earners at the top, which would pull a mean figure upwards and give a misleading picture of what a typical UK household actually spends.

\subsection{Simulation Process}
\begin{enumerate}
    \item Generate 10,000 synthetic users (2,000 per quintile).
    \item For each user, run 1,000 Monte Carlo simulations.
    \item Each simulation:
    \begin{itemize}
        \item Initialise portfolio at £0.
        \item For 260 weeks (5 years $\times$ 52 weeks):
        \begin{itemize}
            \item Add weekly investment (round-up amount).
            \item Apply 5 days of GBM returns (reflecting the 5 trading days per week convention used in equity markets, where $\Delta t = 1/252$ assumes 252 trading days per year \cite{hull2018}).
        \end{itemize}
        \item Record final portfolio value.
    \end{itemize}
    \item Calculate statistics: mean, median, percentiles, probability of profit.
\end{enumerate}

\section{Model Enhancements}

\subsection{Fixed versus Yearly Parameters}

Two modes implemented:

\textbf{Fixed mode:} Static $\mu$ and $\sigma$ throughout 5 years (uses full 2020--2024 average)

\textbf{Yearly mode:} Parameters updated annually based on expanding historical window:

\begin{table}[htbp]
\centering
\caption{Yearly Parameter Values (2020--2024)}
\begin{tabular}{lrr}
\toprule
\textbf{Year} & \textbf{$\mu$ (annual)} & \textbf{$\sigma$ (annual)} \\
\midrule
2020 & 15.2\% & 22.3\% \\
2021 & 18.7\% & 18.1\% \\
2022 & 9.8\% & 19.4\% \\
2023 & 14.1\% & 16.8\% \\
2024 & 13.3\% & 17.4\% \\
\bottomrule
\end{tabular}
\end{table}

Yearly mode captures the COVID volatility (2020), the bear market (2022), and the recovery (2023--2024), making for more realistic modelling.

\subsection{Variance Reduction}
\begin{itemize}
    \item \textbf{Fixed random seed:} Ensures reproducibility (seed=42).
    \item \textbf{Vectorised operations:} NumPy broadcasting for computational efficiency.
    \item \textbf{Convergence validation:} 500 simulations proved sufficient but after talking to my supervisor, 1,000 used for precision.
\end{itemize}

\section{Statistical Validation}
\subsection{Convergence Testing}
To make sure the simulation results are stable and not just a product of randomness, convergence testing was carried out across simulation counts of 50, 100, 200, 500, 1000, and 2000. The following metrics were monitored at each count:
\begin{itemize}
    \item Mean return.
    \item Standard deviation.
    \item 5th and 95th percentiles.
    \item Probability of profit.
\end{itemize}
Thus, the convergence criterion was a step-change of less than 1\% between consecutive counts, meaning that if increasing the number of simulations did not change the results by more than 1\%, the simulation was considered stable.

\subsection{Bootstrap Confidence Intervals}
Bootstrapping is a statistical technique where you take the results you already have and repeatedly draw random samples from them to build up a picture of how much your findings might vary if you ran the whole experiment again \cite{efron1979}. This is useful because it provides a range of plausible values for each metric rather than just a single number, which gives more confidence in the reliability of the results. 10,000 bootstrap iterations were run by resampling the simulation results with replacement, and this was used to construct 95\% confidence intervals for all key metrics.

\subsection{Hypothesis Testing}
Hypothesis testing is used to determine whether the patterns observed in the simulation results are statistically meaningful or whether they could have occurred by chance alone. Three statistical tests were run to check whether the simulation results are significant and equitable:

\textbf{Test 1: One-sample t-test (Returns vs zero).} This test examines whether the mean return across all simulated users is significantly different from zero \cite{student1908}. In simple terms, it asks the question; does the round-up strategy actually produce a meaningful return, or could the results just be random noise? The null hypothesis $H_0: \mu = 0$ assumes that the strategy produces no meaningful return, and if the test rejects $H_0$ at $p < 0.05$ this confirms the strategy generates statistically significant positive returns rather than outcomes attributable to random chance.

\textbf{Test 2: Independent samples t-test with Cohen's d (ESG vs savings).} This test compares mean ESG round-up returns against a savings account baseline (approximately 4\% annually over the study period) to determine whether the ESG strategy does significantly better than just putting money in a savings account. The independent samples t-test determines whether the difference is statistically significant, while Cohen's d \cite{cohen1988} quantifies how large that difference actually is in practical terms. Cohen's d is interpreted as small ($d = 0.2$), medium ($d = 0.5$), or large ($d \geq 0.8$), providing context beyond simply knowing whether a difference exists.

\textbf{Test 3: Kruskal-Wallis test (Returns across quintiles).} The Kruskal-Wallis H-test \cite{kruskal1952} is a non-parametric alternative, basically assumes no shape like a bell curve, to one-way Analysis of Variance (ANOVA), which was selected because simulation return distributions may not satisfy the normality assumption required by parametric ANOVA. In plain terms, this test checks whether the returns are the same across all five income quintiles or whether some groups do better than others. The test ranks all observations across the five income quintiles and examines whether rank distributions differ significantly. Failure to reject $H_0$ (at $p > 0.05$) indicates that return distributions do not differ between quintiles, supporting the equity hypothesis that the strategy benefits all income groups proportionally.

\subsection{Walk-Forward Analysis}
Walk-forward analysis is a way of testing whether the model can predict future outcomes based on past data, rather than just fitting to data it has already seen. The analysis uses 4-fold time-series cross-validation due to Bailey et al.'s \cite{bailey2014} recommendations for avoiding backtest overfitting. This means the model is trained on an expanding window of historical data and then tested on the following year it has not seen before:
\begin{itemize}
    \item Fold 1: Train 2020, Test 2021.
    \item Fold 2: Train 2020--2021, Test 2022.
    \item Fold 3: Train 2020--2022, Test 2023.
    \item Fold 4: Train 2020--2023, Test 2024.
\end{itemize}
A prediction was considered correct if the actual return falls within the 90\% confidence interval. This validation technique was a very exciting part of the methodology for me since it tests the model against relatively real market conditions it has never encountered before rather than just confirming it works on data it was built from.

\section{Risk Metrics}
The risk metrics defined in Section~2.4 (VaR, CVaR, maximum drawdown, Sharpe ratio, and Sortino ratio) were calculated for all simulation outcomes since they are essential to understanding not just how much the strategy returns but also how much risk is involved.

\section{Limitations and Assumptions}
\label{sec:limitations}
\subsection{Key Assumptions}
\begin{itemize}
    \item \textbf{GBM validity:} Assumes log-normal returns with constant drift and volatility. Real markets exhibit fat-tailed distributions \cite{mandelbrot1963}, volatility clustering \cite{cont2001}, and black swan events \cite{taleb2007} that GBM cannot capture. The implications of these assumptions and potential alternatives (Student's t-distribution, Heston stochastic volatility, Merton jump-diffusion) are discussed in detail in Section~6.3.1.
    \item \textbf{Static spending:} Expenditure remains constant throughout the 5-year horizon. In reality people's spending changes due to things like seasonal variation, major life events, and income growth over time, so the static assumption acts as a conservative baseline since actual outcomes would likely be higher for households whose income grows.
    \item \textbf{Transaction costs:} Weekly batching at £0.50 per transaction is a modelling assumption representing typical UK investment platform charges. This simplified fee structure excludes platform-specific variations such as flat monthly subscriptions, percentage-based fees on the value of your investments, and the small difference between buying and selling prices known as the bid-ask spread.
    \item \textbf{No dividends:} ESGU pays dividends to its investors, but these are already accounted for in the total return price used in the simulation, meaning dividends are reinvested automatically rather than paid out separately.
    \item \textbf{Currency:} Since ESGU is priced in United States Dollars (USD) while UK investors would be spending in British Pound Sterling (GBP), exchange rate movements could affect the actual returns. The simulation excludes this currency risk since return percentages are the same regardless of currency, but absolute GBP values would differ depending on how the exchange rate moves over the 5-year period.
    \item \textbf{Tax treatment:} The analysis presents pre-tax returns. The ISA wrapper makes this assumption reasonable for most round-up investors given their relatively small investment amounts \cite{hmrc2024}.
\end{itemize}

\section{Chapter Summary}
This methodology brings together authentic UK demographic data \cite{ons2024}, real market parameters (Yahoo Finance), solid simulation techniques (GBM with 10M+ paths), and full statistical validation (convergence, bootstrap, hypothesis tests, walk-forward). The yearly parameter mode was chosen over the more optimistic fixed assumptions because it incorporates the COVID volatility and the 2022 bear market conditions, making the results more realistic. Throughout developing this methodology I have learnt from the process of balancing what is theoretically ideal with what is practically achievable within the scope of an undergraduate project, and these trade-offs have been openly acknowledged rather than hidden.

\chapter{System Design and Implementation}
\label{ch:implementation}
This chapter covers the technical architecture, data pipelines, simulation engine, web application, and development practices that went into building the fintech application.

\section{System Architecture}
The system is made up of three modular components:
\begin{enumerate}
    \item \textbf{Data Pipeline:} Acquires ESG fund data and S\&P 500 benchmark data via Yahoo Finance API \cite{aroussi2023}, retrieves Bank of England yield curve data for risk-free rate estimation \cite{bankofengland2024}, and processes ONS household expenditure data \cite{ons2024}.
    \item \textbf{Simulation Engine:} Implements Monte Carlo framework with GBM \cite{hull2018}, runs 10M+ scenarios across three investment strategies (ESG round-up, S\&P 500, savings account).
    \item \textbf{Web Interface:} Streamlit application for interactive analysis and visualisation.
\end{enumerate}
Technology stack:
\begin{itemize}
    \item \textbf{Language:} Python 3.12.
    \item \textbf{Numerical computing:} NumPy, Pandas.
    \item \textbf{Data acquisition:} yfinance \cite{aroussi2023}.
    \item \textbf{Visualisation:} Plotly, Matplotlib.
    \item \textbf{Web framework:} Streamlit.
    \item \textbf{Statistical analysis:} SciPy, scikit-learn.
\end{itemize}

\begin{figure}[htbp]
\centering
\includegraphics[width=\textwidth, height=0.75\textheight, keepaspectratio]{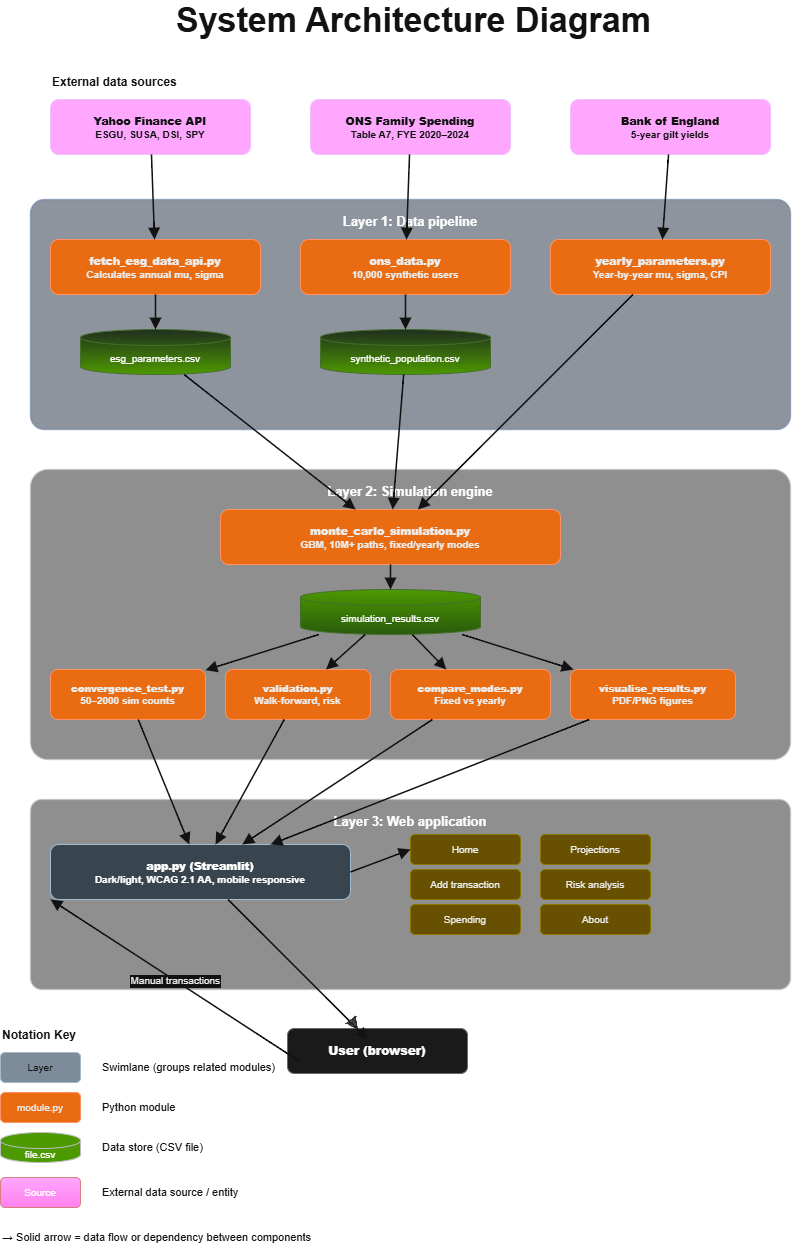}
\caption{System architecture diagram showing the three-layer design: Data Pipeline (top), Simulation Engine (middle), and Web Application (bottom). External data sources feed into Layer~1, CSV data stores separate the layers so each can run independently, and the user interacts with the Streamlit interface at the bottom. Diagram follows the layered architecture pattern described by Bass et al.~\cite{bass2012}.}
\label{fig:system-architecture}
\end{figure}

Figure~\ref{fig:system-architecture} presents the system architecture as a three-layer diagram, following the layered architecture pattern described by Bass et al.~\cite{bass2012} and recommended by Sommerville~\cite{sommerville2016} for systems with clear separation between data acquisition, processing, and presentation concerns. I decided to split the system into these three layers early on in the development since it meant each part could be worked on and tested independently without affecting the others.

The top layer (Data Pipeline) is made up of three modules responsible for acquiring and preparing input data: \texttt{fetch\_esg\_data\_api.py} retrieves daily adjusted closing prices from Yahoo Finance~\cite{aroussi2023} and calculates the annualised drift ($\mu$) and volatility ($\sigma$) parameters required for GBM calibration~\cite{hull2018}; \texttt{ons\_data.py} processes ONS Family Spending Excel files~\cite{ons2024} to generate 10,000 synthetic user profiles distributed across five income quintiles; and \texttt{yearly\_parameters.py} provides year-by-year parameter values including Bank of England base rates~\cite{bankofengland2024} and CPI inflation. Intermediate results are saved as CSV files (\texttt{esg\_parameters.csv}, \texttt{synthetic\_population.csv}), which separates the data acquisition layer from the simulation engine and means either layer can be re-run independently without having to re-run the other.

The middle layer (Simulation Engine) centres on \texttt{monte\_carlo\_simulation.py}, which reads the CSV data stores and yearly parameters to execute 10 million+ GBM simulation paths. Its output (\texttt{simulation\_results.csv}) feeds four downstream analysis modules: \texttt{convergence\_test.py} (simulation count validation), \texttt{validation.py} (walk-forward analysis and risk metrics), \texttt{compare\_modes.py} (fixed versus yearly parameter comparison), and \texttt{visualise\_results.py} (publication-quality figure generation).

The bottom layer (Web Application) is \texttt{app.py}, the Streamlit-based interface providing six interactive pages. This layer reads from all upstream data stores and also runs its own lightweight simulations for real-time parameter adjustment, so its not just preloaded. The user interacts bidirectionally: receiving projections and risk metrics, and submitting manual transactions.

\clearpage

\section{Data Pipeline}
\label{sec:data-pipeline}
\texttt{fetch\_esg\_data\_api.py} implements Yahoo Finance integration \cite{aroussi2023}, acquiring daily adjusted closing prices for both ESG funds (ESGU, SUSA, DSI) and the S\&P 500 benchmark (SPY) to enable the comparative analysis required by RQ3. The function calculates the two GBM parameters ($\mu$ and $\sigma$) required for Monte Carlo simulation using the standard calibration procedure described by Hull \cite{hull2018}: log returns are computed from adjusted closing prices, then annualised by multiplying the daily mean by 252 trading days (for drift) and scaling the daily standard deviation by $\sqrt{252}$ (for volatility), as justified in Chapter~\ref{ch:methodology}. Getting this data pipeline to work reliably was one of the early challenges of the project since the Yahoo Finance API occasionally returned incomplete data which required me to build in error handling and validation checks before the data could be passed to the simulation engine.

\begin{figure}[htbp]
\centering
\includegraphics[width=0.9\textwidth]{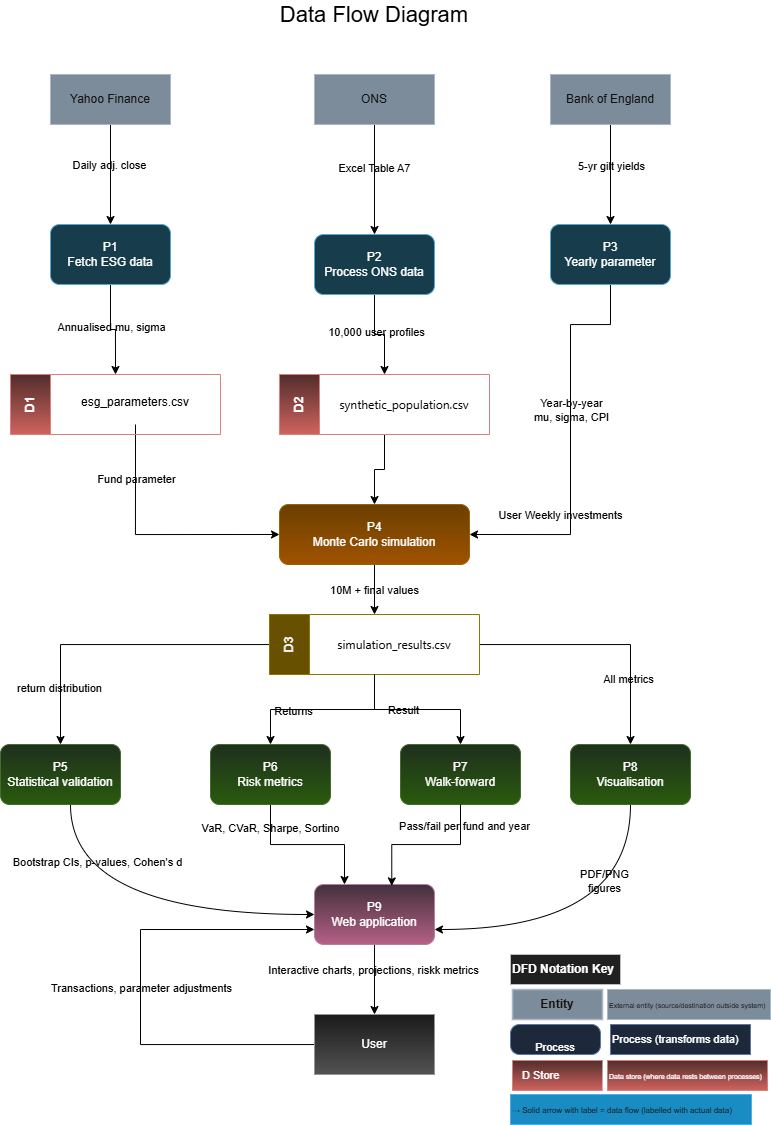}
\caption{Level~1 Data Flow Diagram following Yourdon-DeMarco notation~\cite{yourdon1979}. External entities (rectangles) provide and receive data; processes P1--P9 (rounded rectangles) transform data; data stores D1--D3 (open-ended rectangles) save intermediate results as CSV files. Every arrow is labelled with the data flowing between components. The linear structure mirrors Figure~\ref{fig:system-architecture} because the system is a sequential pipeline.}
\label{fig:dfd}
\end{figure}

Figure~\ref{fig:dfd} presents a Level~1 Data Flow Diagram (DFD) illustrating how data moves through the system, following Yourdon-DeMarco notation~\cite{yourdon1979}: external entities (rectangles) represent data sources and consumers outside the system boundary; processes (rounded rectangles, numbered P1--P9) represent the data transformations performed by each Python module; and data stores (open-ended rectangles, labelled D1--D3) represent the Comma-Separated Values (CSV) files where data is saved between stages.

The diagram traces data from three external sources (Yahoo Finance, ONS, Bank of England) through nine processes to the end user. Each arrow is labelled with the specific data flowing along it, for example, ``annualised $\mu$, $\sigma$'' between P1 and D1, and ``10M+ final values'' between P4 and D3. The return arrow from User to P9 represents manual transaction entry via the Streamlit interface.

The DFD does look structurally similar to the system architecture diagram (Figure~\ref{fig:system-architecture}), which is expected since the system is a linear pipeline where each stage uses the output of the previous one, so the logical data flow and the physical component organisation naturally look the same. In systems with more complex data routing, such as event-driven architectures or microservices with asynchronous messaging, the two diagram types would look very different from each other. Here, the DFD adds value by making the specific data transformations at each stage explicit, whereas the architecture diagram focuses on the modular structure and technology stack~\cite{yourdon1979}. Producing both diagrams allowed me to view the system from two different perspectives which strengthened my understanding of how the components fit together.

\subsection{ESG Data Acquisition}

\begin{lstlisting}[language=Python, caption=ESG Data Fetcher]
import yfinance as yf
import pandas as pd
import numpy as np

def fetch_esg_fund_data(ticker, start_date, end_date):
    """Fetch historical price data and calculate GBM parameters."""
    data = yf.download(ticker, start=start_date, end=end_date)
    prices = data['Adj Close']
    
    # Calculate log returns (Hull, 2018)
    returns = np.log(prices / prices.shift(1)).dropna()
    
    # Annualized parameters (252 trading days convention)
    mu_annual = returns.mean() * 252
    sigma_annual = returns.std() * np.sqrt(252)
    
    return {
        'ticker': ticker,
        'mu_annual': mu_annual,
        'sigma_annual': sigma_annual,
        'start_date': start_date,
        'end_date': end_date
    }
\end{lstlisting}

\subsection{ONS Data Processing}
\texttt{ons\_spending\_data.py} generates the synthetic user population from ONS Family Spending quintile data \cite{ons2024}. The weekly expenditure values (£356.90 to £857.30) are taken directly from ONS Table A7 ``High level expenditure by disposable income decile,'' where deciles were combined into quintiles as described in Chapter~\ref{ch:methodology}. The round-up investment calculation derives from the average transaction size of £22.50 \cite{brc2017} and the modelling assumption of £0.50 average round-up per transaction (the expected value of a uniform distribution over £0.01--£0.99, as established in Chapter~\ref{ch:methodology}):
\begin{lstlisting}[language=Python, caption=Synthetic User Generation]
def generate_user_population(n_per_quintile=2000):
    """Generate synthetic users based on ONS data."""
    # ONS Family Spending FYE 2024, Table A7
    quintiles = {
        'Q1_poorest': 356.90,
        'Q2': 441.50,
        'Q3_median': 568.20,
        'Q4': 714.20,
        'Q5_richest': 857.30
    }
    
    users = []
    for quintile, weekly_spending in quintiles.items():
        for i in range(n_per_quintile):
            # Calculate round-up investment
            avg_transaction = 22.50  # BRC (2017)
            transactions_per_week = weekly_spending / avg_transaction
            weekly_investment = transactions_per_week * 0.50  # E[U(0.01,0.99)]
            
            users.append({
                'user_id': len(users),
                'quintile': quintile,
                'weekly_spending': weekly_spending,
                'weekly_investment': weekly_investment
            })
    
    return pd.DataFrame(users)
\end{lstlisting}

\subsection{Computational Design}

\subsubsection{Time and Space Complexity}
The core simulation function has a time complexity of $O(n \times T)$, where $n$ is the number of simulations (1,000) and $T$ is the total number of trading days (years $\times$ 52 weeks $\times$ 5 trading days = 1,300 for a 5-year horizon). At each time step, NumPy applies the GBM return update across all $n$ paths at the same time using vectorised array operations, which means each step takes $O(1)$ per path rather than needing a separate Python loop for each simulation. For the full population of 10,000 users, the total complexity becomes $O(U \times n \times T)$ where $U$ is the number of users. Understanding this scaling was important to me since it helped me confirm that the simulation was feasible on a single machine within a reasonable timeframe.

Moreover, space complexity is also $O(n \times T)$, driven by the pre-generated random shock array which stores all the random numbers needed for the simulation upfront in a single NumPy call. For 1,000 simulations over 1,300 trading days, this works out to approximately 10 megabytes of memory. I chose this memory-for-speed trade-off deliberately since generating random numbers on the fly inside the loop would reduce memory to $O(n)$ but would lose the vectorisation advantage and run roughly 100 times slower.

Our Monte Carlo method converges at a rate of $O(1/\sqrt{n})$, which follows directly from the Central Limit Theorem being the standard error of the sample mean is $\sigma/\sqrt{n}$. In practical terms, this means halving the error requires quadrupling the number of simulations, which is why the convergence test (Section~5.6.1) showed diminishing improvements beyond 500 simulations and why 1,000 was chosen as a practical balance between precision and computation time.

\subsubsection{Data Structure Choices}
Choosing the data structures as we learned from COMP108, of course, directly affects how fast the simulation runs. The simulation engine uses NumPy arrays exclusively rather than Python lists because NumPy stores floating-point numbers in contiguous typed memory, with each value packed tightly at eight bytes. Python lists, by contrast, store pointers to individually wrapped objects, which means every array access involves an extra step and every arithmetic operation carries interpreter overhead. Without NumPy's contiguous memory layout, the simulation would run roughly a hundred times slower, which would make processing 10,000 users with 1,000 simulations each impractical on a single machine.

For the analysis phase, the code switches from NumPy arrays to pandas DataFrames. This is because the analysis requires operations like grouping results by income quintile and computing statistics per group, which pandas handles cleanly with its labelled columns and \texttt{groupby} functionality. Using NumPy for everything would mean writing more complex indexing code for no speed benefit, since the analysis runs once after the simulation rather than inside the inner loop. Using pandas for the simulation itself would be roughly ten times slower than NumPy since pandas adds index bookkeeping on every operation. Recognising when to use which library was one of the practical engineering lessons I took away from this project.

\subsubsection{Random Number Generation}
The simulation uses NumPy's Mersenne Twister (MT19937) pseudorandom number generator with a fixed seed (\texttt{seed=42}). The Mersenne Twister is a pseudorandom generator, meaning it produces numbers that are not truly random but are generated by a deterministic algorithm that passes most standard statistical tests for randomness. Its period is $2^{19937} - 1$, which means the sequence repeats only after an astronomically large number of values, far beyond the approximately 10 million random numbers needed for the full simulation. The Mersenne Twister would be inappropriate for cryptographic applications because an attacker could predict its future output from enough observed values, but this is irrelevant for simulation work where the only requirement is that the numbers are statistically well-behaved rather than unpredictable \cite{glasserman2003}.

The fixed seed ensures that every run of the simulation produces exactly the same results, which is essential for reproducibility \cite{bailey2014}. If the simulation were distributed across multiple machines, each worker would need a distinct seed offset to avoid generating duplicate random sequences.

The entire random shock array is pre-generated in a single \texttt{np.random.standard\_normal()} call before the simulation loop begins rather than generating numbers one at a time inside the loop. This is because each Python-to-NumPy call has a fixed dispatch cost including function dispatch, argument validation, and random number generator state updates. One bulk call producing 10 million numbers pays that cost once, whereas 10 million separate calls inside the loop would pay it 10 million times. The Mersenne Twister produces the same sequence of numbers regardless of whether they are requested in bulk or one at a time, so the random properties are identical either way and the only difference is speed.

\subsubsection{Parallelisation Potential}
Lastly, the Monte Carlo simulation is what is known in computer science as an embarrassingly parallel problem, basically meaning each simulation path is completely independent of every other path, and each synthetic user is completely independent of every other user. In theory, the 10,000 users could be processed on 10,000 separate cores with zero coordination between them, only needing to combine the results at the end. The current implementation runs on a single core since NumPy's vectorisation already brings the total runtime down to approximately 15 minutes on the development machine (Intel Core i7, 16GB RAM). If the simulation needed to scale to millions of users, distributing it across multiple workers with distinct random seed offsets to avoid duplicate sequences would be the natural next step, which connects to the production architecture discussed further on in Section~6.4.5.

\section{Simulation Engine}
\subsection{Core Monte Carlo Implementation}
\texttt{monte\_carlo\_simulation.py} is where the main simulation loop lives, following the GBM discrete-time formulation described in Chapter~\ref{ch:methodology} \cite{hull2018}. The function supports both fixed and yearly parameter modes. In fixed mode, daily parameters come from dividing the annualised $\mu$ by 252 and $\sigma$ by $\sqrt{252}$, which is the standard conversion described by Hull \cite{hull2018}. In yearly mode, parameters are updated annually from expanding historical windows, which means the model recalculates its drift and volatility each year using all the data available up to that point. This gives a simplified form of regime recognition that picks up major market transitions such as the 2022 bear market, where prices fell significantly over a sustained period, without needing formal regime-switching (regime being basically environment) models \cite{cont2001}. The fixed random seed (\texttt{seed=42}) ensures full reproducibility, meaning anyone running the same code will get exactly the same results, something that Bailey et al. \cite{bailey2014} stress is essential for credible simulation studies.
\begin{lstlisting}[language=Python, caption=Monte Carlo Simulation Engine]
def run_monte_carlo(user, esg_params, n_simulations=1000, 
                   years=5, use_yearly=False):
    """Run Monte Carlo simulation for a single user."""
    np.random.seed(42)  # Reproducibility (Bailey et al., 2014)
    
    weeks = years * 52  # 260 weeks = 5 years
    days_per_week = 5   # 5 trading days (Hull, 2018)
    total_invested = user['weekly_investment'] * weeks
    
    if use_yearly:
        # Yearly parameter updates (realistic mode)
        results = simulate_with_yearly_params(
            user, n_simulations, weeks, days_per_week
        )
    else:
        # Fixed parameters (optimistic mode)
        mu_daily = esg_params['mu_annual'] / 252
        sigma_daily = esg_params['sigma_annual'] / np.sqrt(252)
        
        results = simulate_with_fixed_params(
            user, mu_daily, sigma_daily, 
            n_simulations, weeks, days_per_week
        )
    
    return {
        'user_id': user['user_id'],
        'quintile': user['quintile'],
        'total_invested': total_invested,
        'final_values': results['final_values'],
        'mean_final': np.mean(results['final_values']),
        'median_final': np.median(results['final_values']),
        'percentile_5': np.percentile(results['final_values'], 5),
        'percentile_95': np.percentile(results['final_values'], 95),
        'probability_profit': np.mean(
            results['final_values'] > total_invested
        )
    }
\end{lstlisting}

\subsection{Memory-Efficient Implementation}
Vectorised NumPy operations keep the processing efficient, following the computational approach recommended by Glasserman \cite{glasserman2003}. In simple terms, vectorised array operations allow Python to perform calculations on entire arrays of numbers at once rather than looping through them one by one, which is what makes it possible to simulate millions of paths in a reasonable time. Why this matters is because the research design calls for 10 million total paths (10,000 users $\times$ 1,000 simulations):
\begin{itemize}
    \item \textbf{Pre-allocation:} Arrays allocated once before simulation loops so the program does not waste time creating new arrays repeatedly.
    \item \textbf{Broadcasting:} Operations applied across all simulations simultaneously rather than one at a time.
    \item \textbf{Batch processing:} Process 1,000 simulations per user in a single operation.
\end{itemize}
Performance was observed to complete within approximately 15 minutes on the development machine (Intel Core i7, 16GB RAM, Windows 11), though this was not formally benchmarked.

\section{Web Application}

The EcoRoundUp web application is the user-facing part of the project, giving users an interactive interface to explore simulation results, add transactions, and visualise portfolio projections. It was built using Streamlit and designed to try to match the visual quality of commercial fintech platforms such as Revolut\footnote{\url{https://www.revolut.com}} and Monzo.

\subsection{Application Architecture}

\texttt{app.py} implements a multi-page interactive web interface with six core pages:

\begin{enumerate}
    \item \textbf{Home (Dashboard):} Displays key findings, portfolio summary metrics, and high-level visualisations giving users an at-a-glance overview of their investment performance.
    \item \textbf{Add Transaction:} Allows users to manually enter daily spending across categories (food, travel, entertainment, bills, etc.), with automated round-up calculation showing how much spare change would be invested.
    \item \textbf{Spending Dashboard:} Breaks down expenditure by category, showing spending patterns and trends over time, similar to the analytics features in Monzo or Revolut.
    \item \textbf{Portfolio Projections:} Runs Monte Carlo simulations with interactive parameter adjustment (investment amount, time horizon, fixed vs yearly mode) and displays probability distributions of outcomes in real time.
    \item \textbf{Risk Analysis:} Presents detailed risk metrics including VaR, CVaR, Sharpe ratio, Sortino ratio, and maximum drawdown with interactive Plotly charts.
    \item \textbf{About:} Documents the methodology, accessibility features, project background, and provides links to the GitHub repository.
    \item \textbf{Terms and Conditions:} Displayed after login and before access to the main application, requiring the user to explicitly accept before they can proceed. The page covers: regulatory status (the application is not authorised by the Financial Conduct Authority (FCA) \cite{fca2022} under the Financial Services and Markets Act 2000 (FSMA) \cite{fsma2000}); data protection compliance (United Kingdom General Data Protection Regulation (UK GDPR) \cite{ico2023} and the Data Protection Act 2018 \cite{dpa2018}); model limitations (GBM normality assumptions \cite{mandelbrot1963} and the acknowledged discrepancy between simulated and historical ESG versus S\&P~500 performance); ethical finance considerations (ESG rating divergence \cite{berg2022}, greenwashing risk where funds labelled as sustainable may still hold companies with questionable environmental or social practices, and the equilibrium return debate where some academics argue ESG funds should deliver lower returns because investors are willing to accept less profit in exchange for sustainability \cite{pastor2021}); and investment risk warnings. Implemented using \texttt{streamlit.components.v1.html()} for reliable HyperText Markup Language (HTML) rendering within the Streamlit framework.
\end{enumerate}

Sidebar navigation uses programmatically generated icons (created with the Python Imaging Library (PIL)) to provide a clean, branded experience. Users can toggle between pages using the sidebar menu, which also houses Display Settings for theme and font controls.

\begin{figure}[p]
\centering
\makebox[\textwidth][c]{\includegraphics[width=1.3\textwidth]{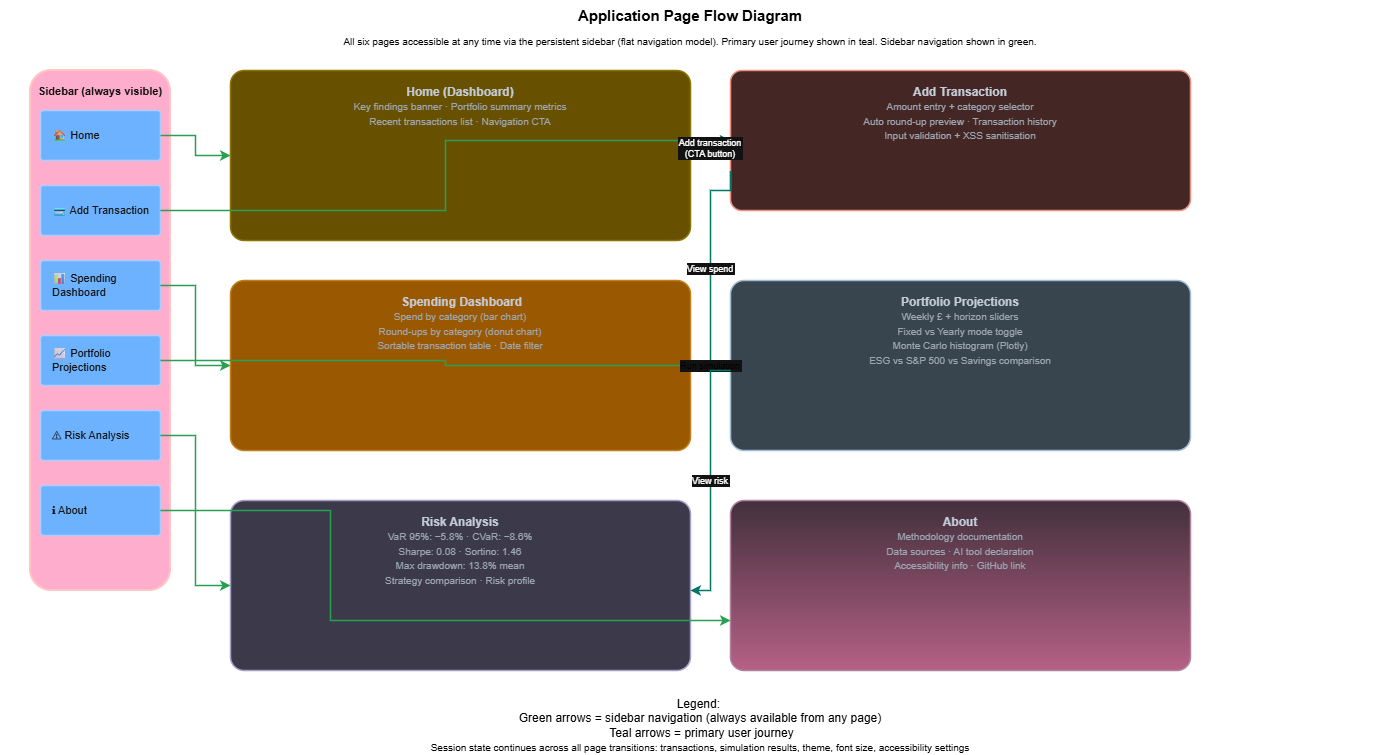}}
\caption{Application page flow diagram showing navigation between the six Streamlit pages via the persistent sidebar. All pages are reachable at any point (flat navigation model). Primary user journey arrows show the typical progression from Home through to Risk Analysis. Each page card lists its primary content components.}
\label{fig:page-flow}
\end{figure}

Figure~\ref{fig:page-flow} illustrates the navigation structure of the application. All six pages are accessible at any point via the persistent sidebar, which provides a consistent entry point regardless of where the user currently is in the application. This flat navigation model was chosen deliberately over a hierarchical structure since each page addresses a distinct analysis dimension (spending, simulation, risk) and users benefit from being able to move freely between pages rather than following a fixed sequence.

The primary user journey follows a logical progression. A new user lands on the Home dashboard, navigates to Add Transaction to log spending, proceeds to the Spending Dashboard to review category breakdowns, then moves to Portfolio Projections to run simulations, and finally to Risk Analysis to examine VaR and Sharpe metrics. Secondary journeys also exist since users can jump directly from Portfolio Projections to Risk Analysis without revisiting earlier pages, and experienced users may go straight to the simulation page on return visits.

A Level~1 Data Flow Diagram is presented in Section~\ref{sec:data-pipeline} (Figure~\ref{fig:dfd}). As noted there, it looks structurally similar to the system architecture diagram because the system is a strictly linear pipeline: data flows sequentially from acquisition through simulation to presentation, with CSV files as the sole interchange format. The DFD nonetheless adds value by making the specific data carried on each arrow explicit, complementing the architecture diagram's focus on modular structure and technology~\cite{yourdon1979}.

\clearpage

\begin{figure}[htbp]
\centering
\includegraphics[width=0.95\textwidth]{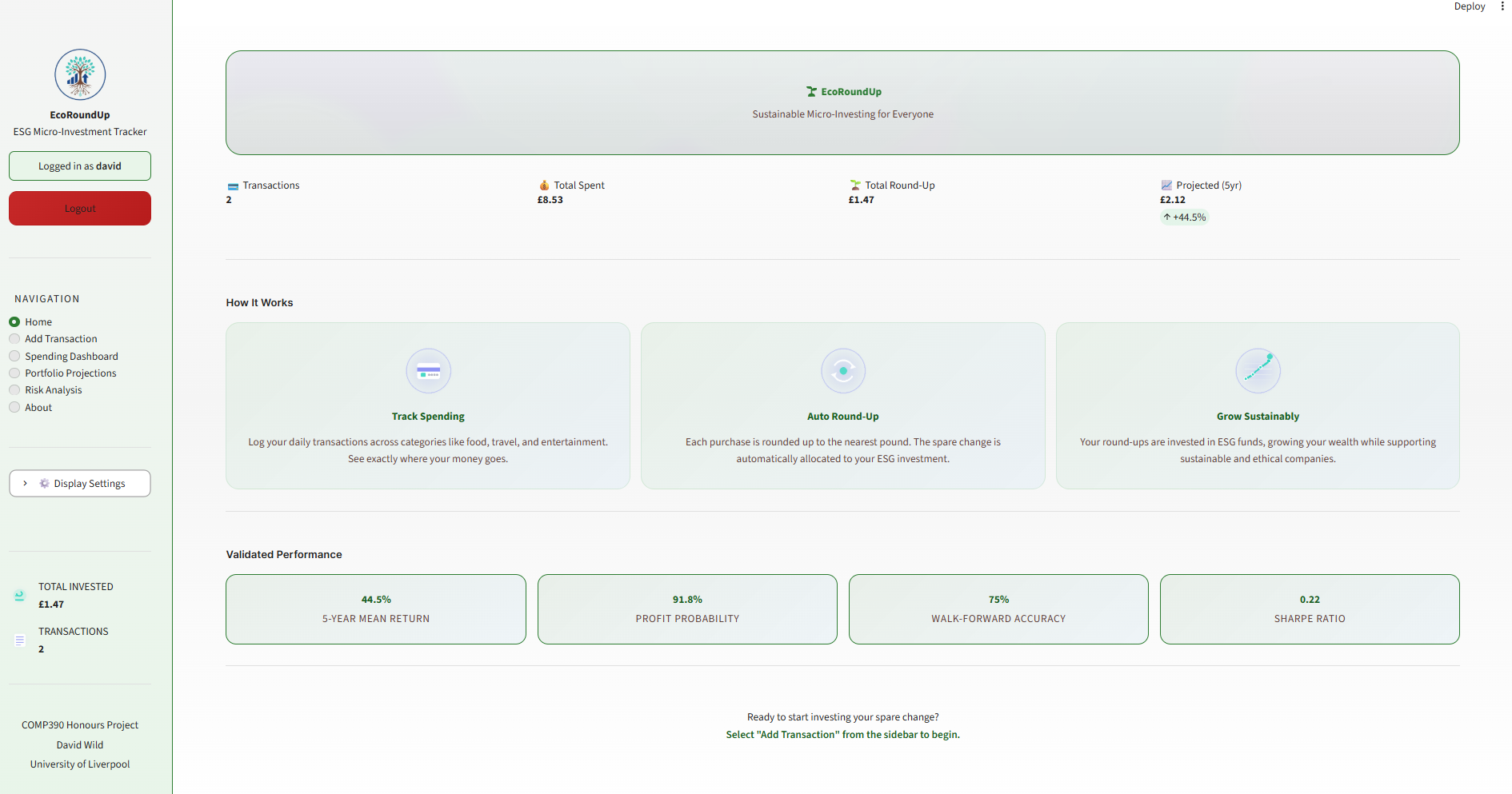}
\caption{EcoRoundUp home dashboard displaying key portfolio metrics, investment summary, and high-level visualisations. The sidebar navigation provides access to all six application pages. Dark theme shown with teal ESG-branded accents.}
\label{fig:app_dashboard}
\end{figure}

\subsection{Fintech-Inspired UI Design}
The application's visual design draws directly from commercial fintech platforms. During development, the Revolut website\footnote{\url{https://www.revolut.com}} was analysed using browser developer tools to identify specific hex colour values, font choices, and layout patterns. These were then adapted rather than copied directly; for example, Revolut's Cornflower Blue (\#7F84F6) accent was replaced with teal (\#2DD4BF) to reflect the ESG/sustainability branding. The following design elements were extracted and adapted:
\begin{itemize}
    \item \textbf{Colour palette:} Dark theme uses ``Shark'' background (\#191C1F) with Cornflower Blue accents (\#7F84F6), adapted for ESG branding with teal/green highlights.
    \item \textbf{Typography:} Inter font family for clean, modern readability across all device sizes.
    \item \textbf{Card-based layout:} Glassmorphism-style cards, which are semi-transparent cards with a frosted glass effect, using subtle gradients and rounded corners for metric displays.
    \item \textbf{Professional iconography:} Custom sidebar icons and metric symbols generated using the Python Imaging Library (PIL), maintaining consistent branding.
\end{itemize}
This approach was taken so that the application feels like a real product rather than a basic academic prototype, and to show awareness of how fintech products are actually designed in industry. The best experience throughout this part of the project was learning how to use browser developer tools to inspect and adapt real design patterns, which is a skill I had not previously used before.

\subsection{Dark/Light Theme Implementation}
The application implements a complete dual-theme system. Three approaches were evaluated during development before settling on the final solution:
\begin{enumerate}
    \item \textbf{Cascading Style Sheets (CSS) overrides (rejected):} Adding dark mode styles on top of Streamlit defaults caused specificity conflicts requiring excessive \texttt{!important} declarations.
    \item \textbf{CSS variable toggling (rejected):} Dynamically switching CSS custom properties proved unreliable across Streamlit's component rendering pipeline.
    \item \textbf{Separate complete stylesheets (adopted):} Loading one complete CSS block per theme eliminates conflicts entirely. The application loads either the full dark or full light stylesheet exclusively.
\end{enumerate}
Getting the dark mode to work properly was one of the most demanding parts of the front-end development since the first two approaches both failed for different reasons, and it took time to realise that the simplest solution of just having two completely separate stylesheets was the most reliable. A colour variable system ensures consistency across both themes:
\begin{lstlisting}[language=Python, caption=Theme-Aware Colour System]
if dark_mode:
    TEXT_PRIMARY = "#FFFFFF"
    TEXT_SECONDARY = "#B0B0B0"
    TEXT_ACCENT = "#2DD4BF"    # Teal
    TEXT_MUTED = "#6B7280"
    BG_CARD = "#1F2937"
    BORDER_COLOR = "#374151"
else:
    TEXT_PRIMARY = "#1F2937"
    TEXT_SECONDARY = "#4B5563"
    TEXT_ACCENT = "#059669"    # Green
    TEXT_MUTED = "#9CA3AF"
    BG_CARD = "#FFFFFF"
    BORDER_COLOR = "#E5E7EB"
\end{lstlisting}
Plotly charts adapt their colours, backgrounds, gridlines, and text automatically based on the active theme. Custom Pandas Styler HyperText Markup Language (HTML) tables replace Streamlit's default canvas data grid (Glide), which I found to not work properly with CSS dark mode styling.
\begin{figure}[htbp]
\centering
\includegraphics[width=0.95\textwidth]{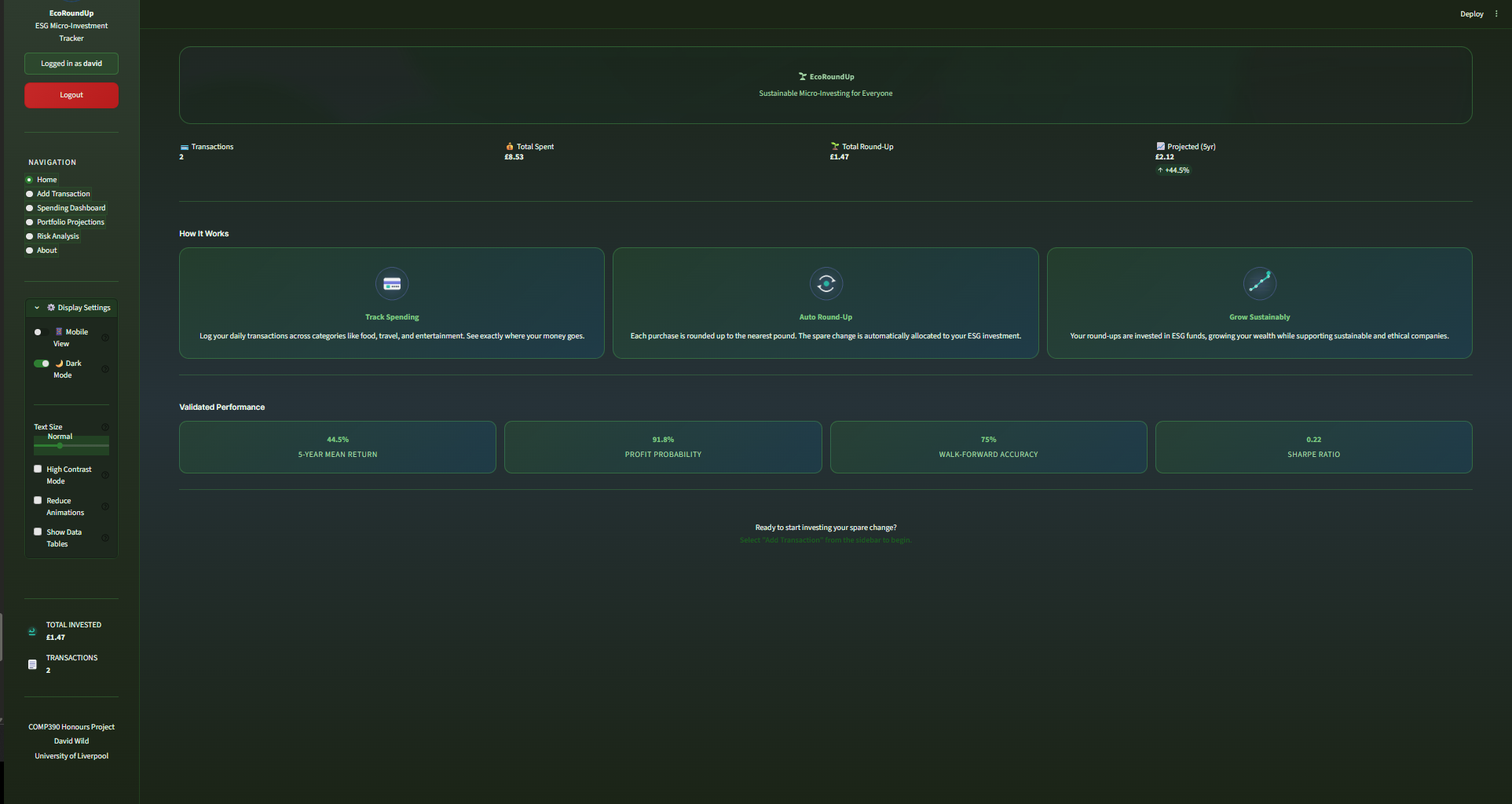}
\caption{EcoRoundUp home dashboard in dark theme mode, demonstrating the teal ESG-branded colour scheme, glassmorphism-style metric cards, and theme-aware Plotly chart integration. The theme toggle is accessible from the Display Settings expander in the sidebar, allowing users to switch to light mode.}
\label{fig:app_themes}
\end{figure}

\subsection{Accessibility Features (WCAG 2.1 AA)}
The application implements accessibility features aligned with Web Content Accessibility Guidelines (WCAG) 2.1 AA \cite{w3c2018}, which is an internationally recognised standard for making web content usable by people with disabilities. Ensuring the application is accessible to users with diverse needs, I felt strongly about this since a fintech product aimed at financial inclusion should not exclude anyone based on how they interact with technology:
\begin{itemize}
    \item \textbf{Colour contrast:} All text and interactive elements meet the 4.5:1 minimum contrast ratio, meaning the difference between text colour and background colour is large enough to be readable for users with low vision. The primary teal accent (\#2DD4BF) achieves an 8.2:1 ratio against dark backgrounds.
    \item \textbf{Keyboard navigation:} All interactive controls (buttons, sliders, dropdowns) are keyboard-accessible with a visible 3px focus outline indicator, so users who cannot use a mouse can still navigate the entire application.
    \item \textbf{Screen reader support:} Semantic HTML structure, Accessible Rich Internet Applications (ARIA) labels on interactive elements, and descriptive help text on all controls enable screen reader compatibility for visually impaired users.
    \item \textbf{Motion sensitivity:} The \texttt{prefers-reduced-motion} CSS media query disables all animations and transitions for users who have configured reduced motion preferences in their operating system, which is important for users who experience discomfort from on-screen movement.
    \item \textbf{High contrast mode:} Both a \texttt{prefers-contrast: high} media query and a manual toggle in Display Settings allow users to increase visual contrast beyond the default theme.
    \item \textbf{Adjustable text size:} A font size selector (Small / Normal / Large / Extra Large) in the Display Settings expander allows users to scale text across the entire application.
    \item \textbf{Descriptive tables:} All data tables include row and column headers for screen reader navigation, with summary text describing table contents.
\end{itemize}
A dedicated Accessibility section on the About page documents all features and known limitations, ensuring transparency about the application's accessibility scope.
\begin{figure}[htbp]
\centering
\includegraphics[height=0.45\textheight]{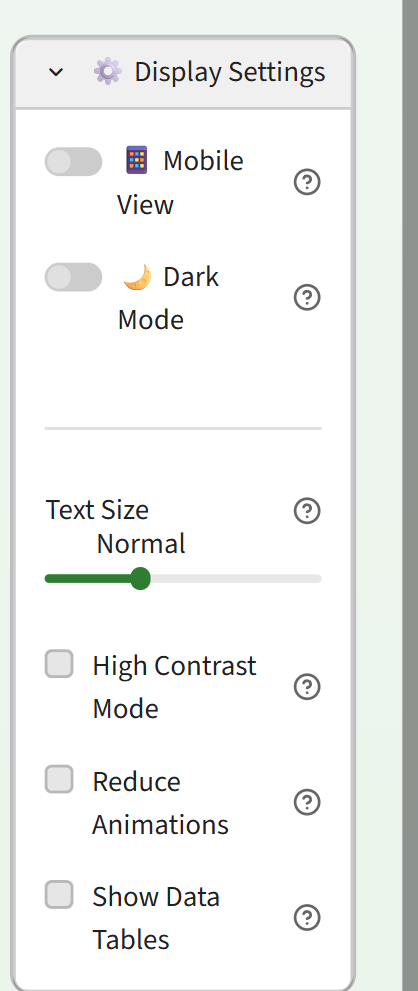}
\caption{Display Settings expander in the sidebar showing accessibility controls: mobile view and dark mode toggles, text size slider, high contrast mode, reduce animations, and show data tables checkboxes. These controls enable users to customise the application to their accessibility needs.}
\label{fig:app_accessibility}
\end{figure}

\subsection{Interactive Features}
The application provides several interactive features which allow users to explore the simulation results and understand how different parameters affect their potential outcomes:
\begin{itemize}
    \item \textbf{Parameter adjustment:} Sliders allow users to modify investment amount and time horizon with real-time recalculation of projected outcomes.
    \item \textbf{Scenario comparison:} Toggle between fixed and yearly parameter modes to compare optimistic and realistic projections side by side.
    \item \textbf{Strategy comparison:} Compare ESG round-up returns against S\&P 500 and savings account benchmarks, directly addressing RQ3.
    \item \textbf{Real-time calculations:} Portfolio projections update instantly as users adjust parameters, providing immediate visual feedback.
\end{itemize}
I wanted these features to feel responsive and intuitive since I wanted the user to be able to experiment with different scenarios without having to wait or reload the page, which is something I have experienced on commercial platforms and felt should be a standard expectation.

\begin{figure}[htbp]
\centering
\includegraphics[width=0.95\textwidth]{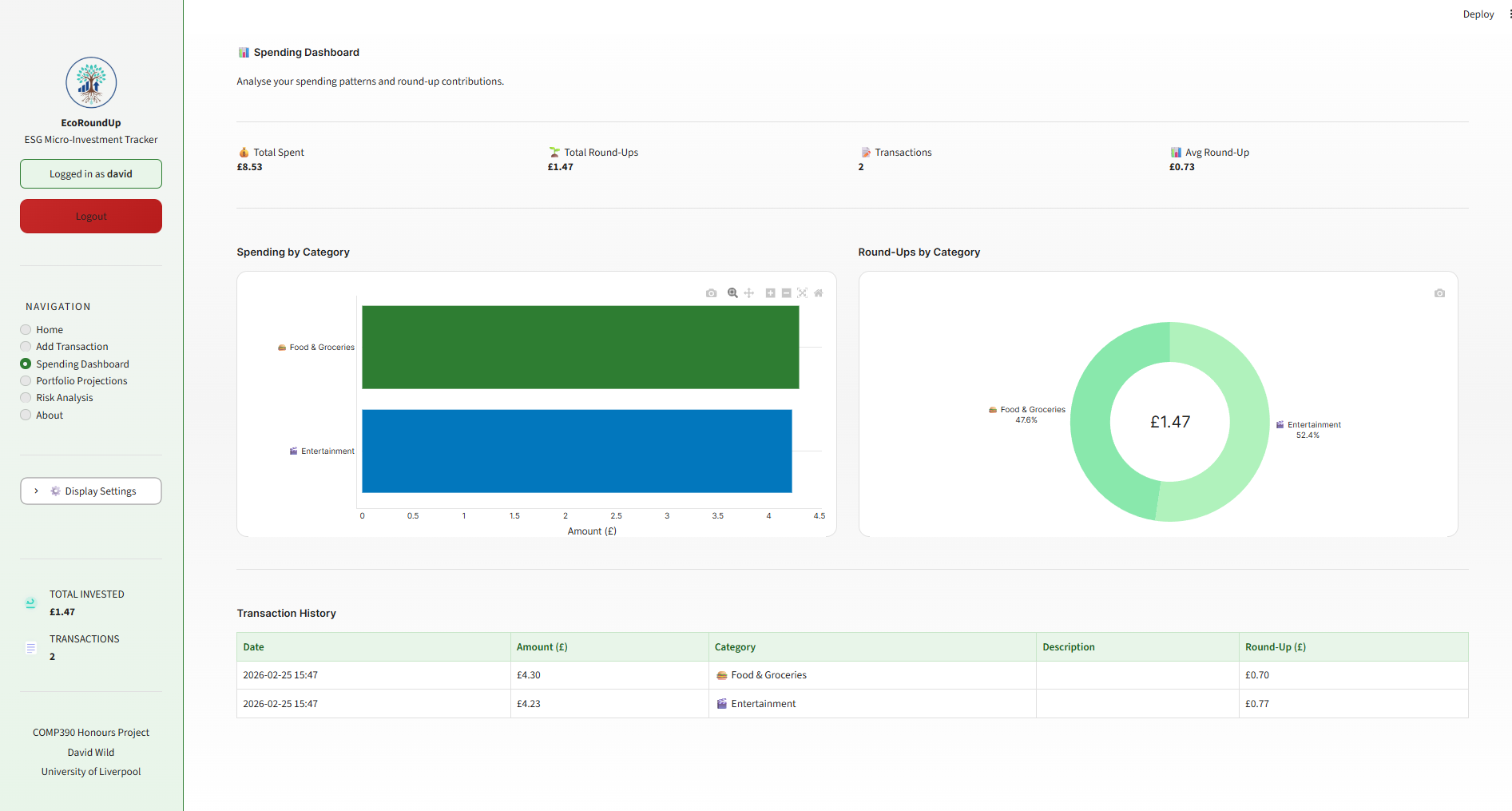}
\caption{Spending Dashboard displaying expenditure breakdown by category with interactive Plotly charts. Users can view spending patterns and understand where their round-up investments originate from.}
\label{fig:app_spending}
\end{figure}

\begin{figure}[htbp]
\centering
\includegraphics[width=0.95\textwidth]{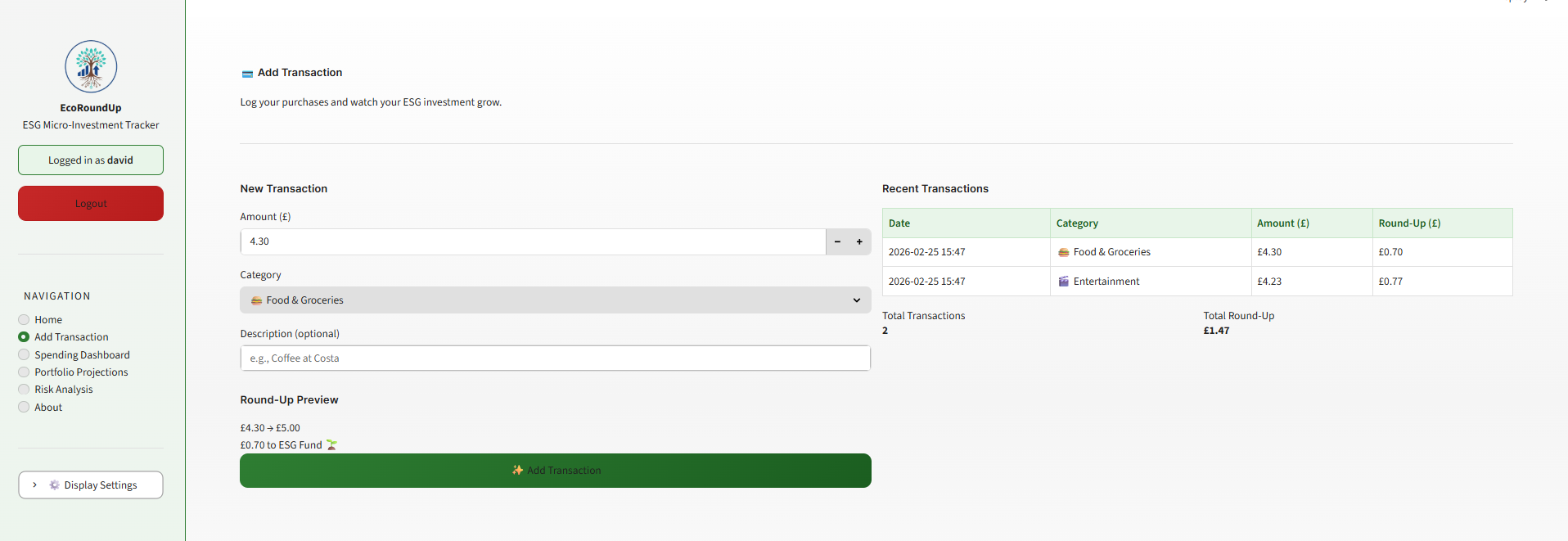}
\caption{Spending Dashboard in light theme mode, demonstrating consistent functionality and readability across both theme variants. Category totals, transaction history, and round-up summaries adapt to the light colour scheme.}
\label{fig:app_spending_light}
\end{figure}

\begin{figure}[htbp]
\centering
\includegraphics[width=0.95\textwidth]{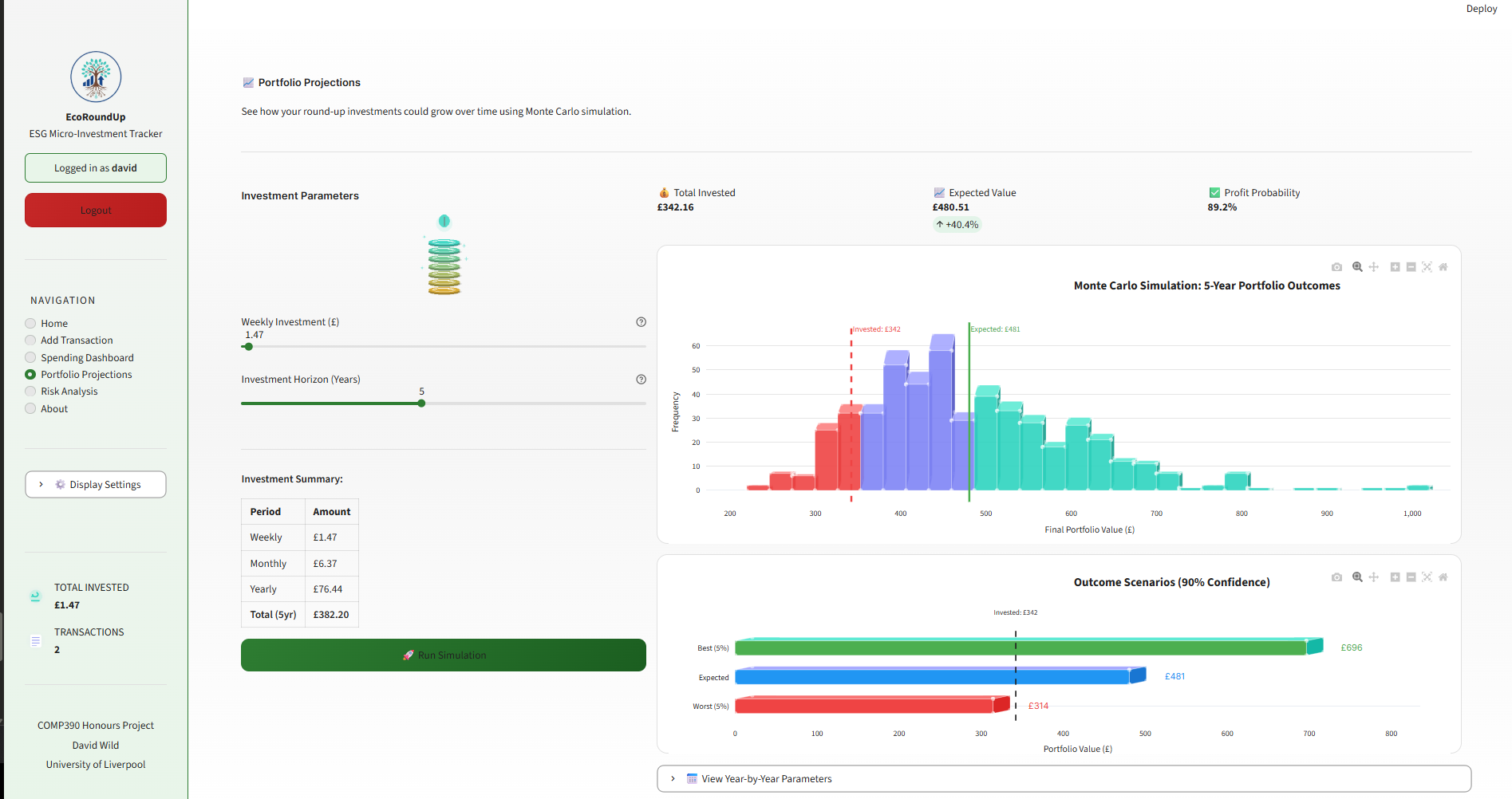}
\caption{Portfolio Projections page showing Monte Carlo simulation results with interactive parameter sliders. Users can adjust investment amount and time horizon, and toggle between fixed and yearly simulation modes to see updated probability distributions and projected outcomes in real time.}
\label{fig:app_projections}
\end{figure}

\begin{figure}[htbp]
\centering
\includegraphics[width=0.95\textwidth]{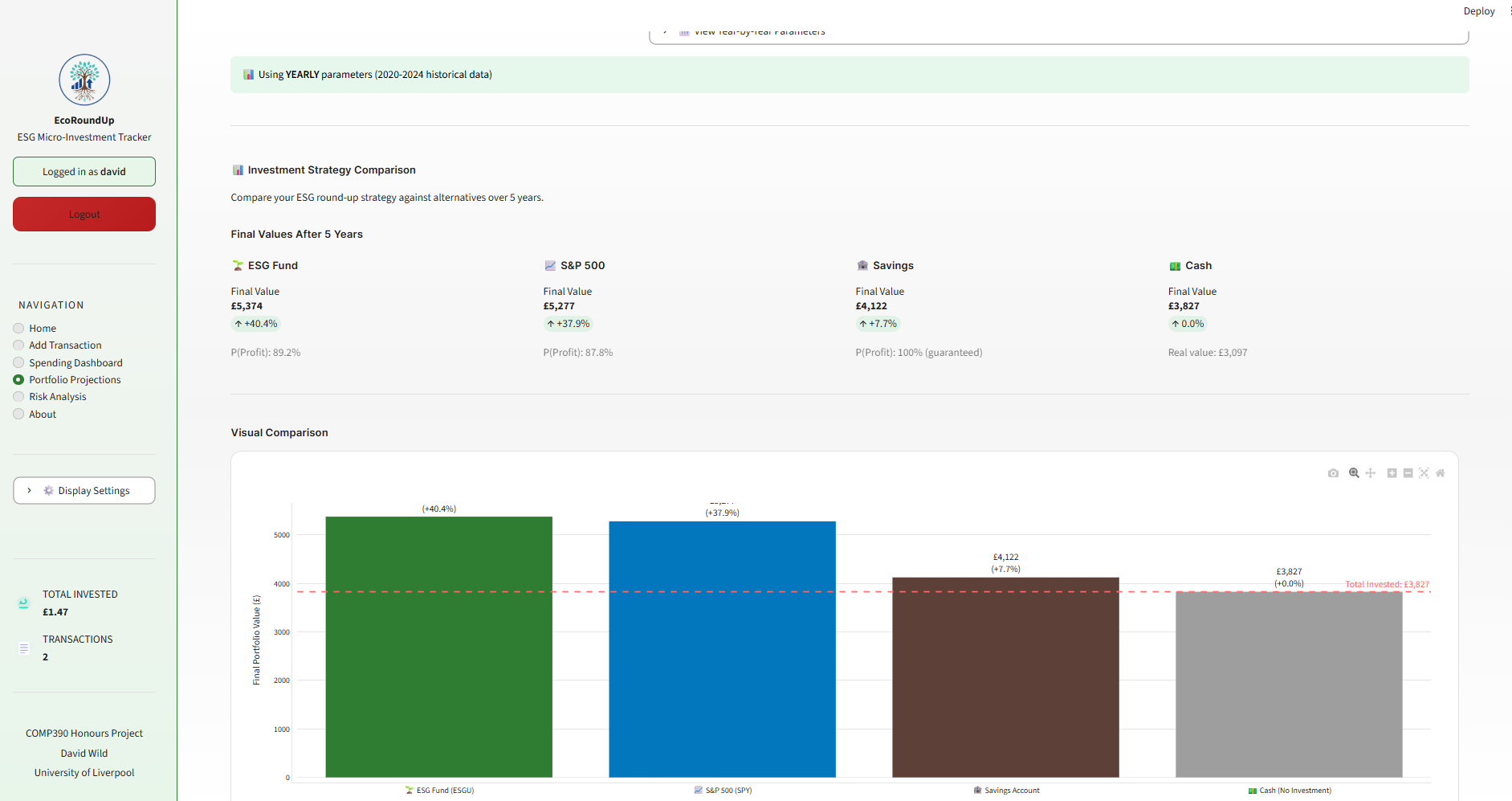}
\caption{Portfolio Projections displaying income quintile comparison with colour-coded metrics. Each quintile shows mean final value, total invested, and probability of profit, allowing users to explore the equity findings interactively.}
\label{fig:app_projections_quintile}
\end{figure}

\begin{figure}[htbp]
\centering
\includegraphics[width=0.95\textwidth]{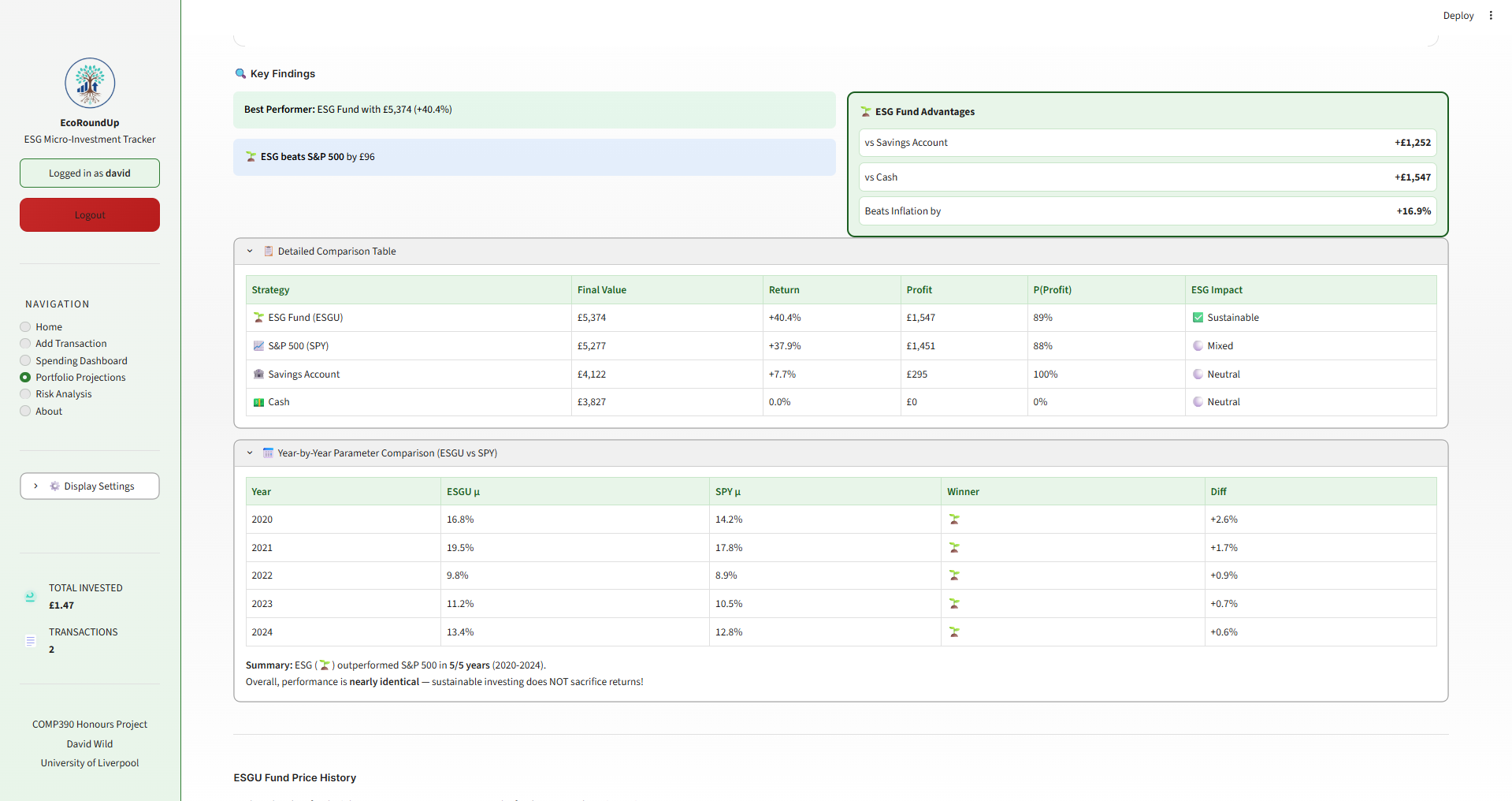}
\caption{Statistical validation panel within the Portfolio Projections page, showing convergence testing results and bootstrap confidence intervals. Users can verify simulation stability across different simulation counts.}
\label{fig:app_projections_stats}
\end{figure}

\begin{figure}[htbp]
\centering
\includegraphics[width=0.95\textwidth]{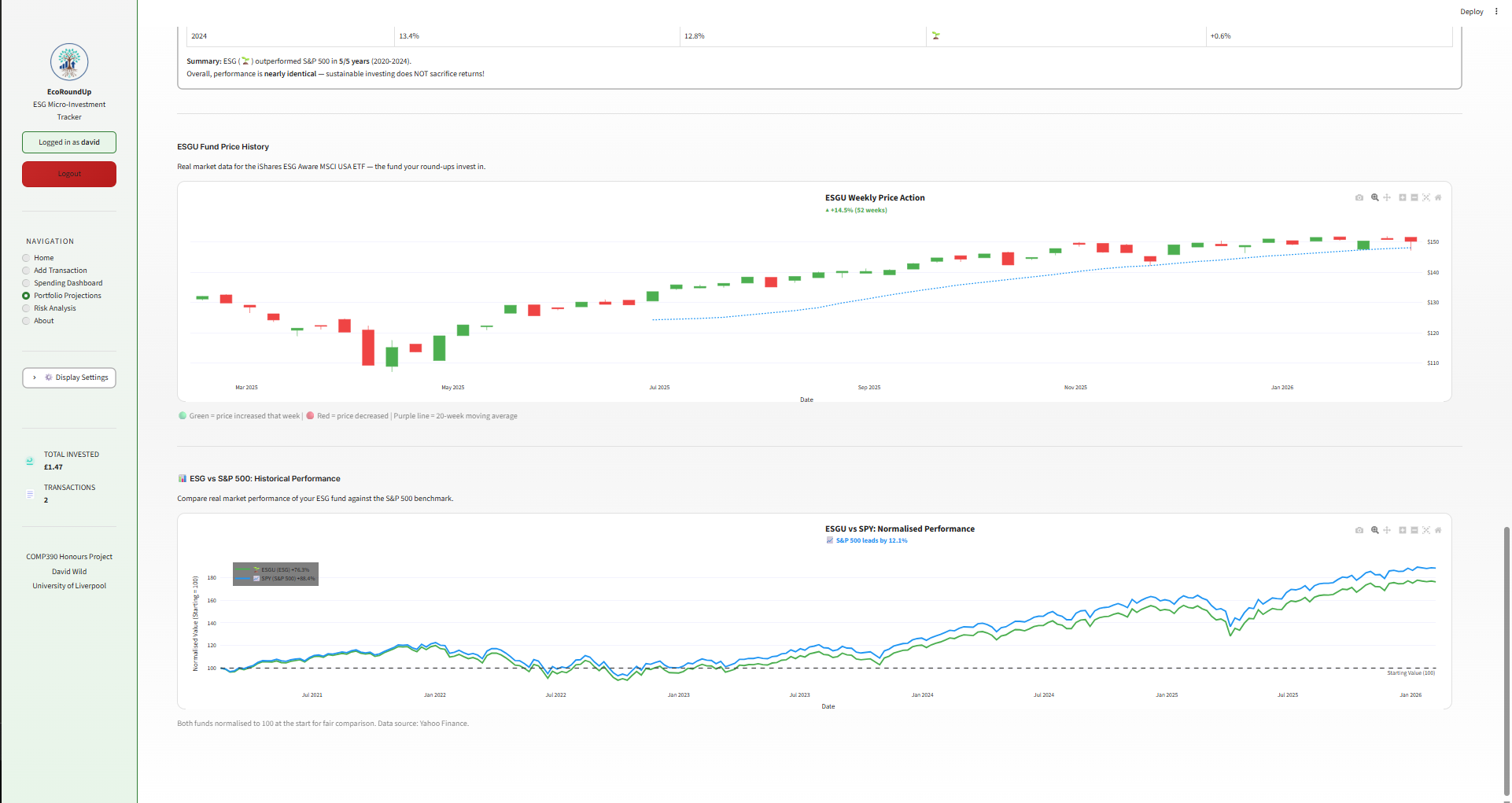}
\caption{Portfolio Projections page showing ESGU Fund Price History as a weekly candlestick chart (green indicates price increase, red indicates decrease, blue line shows 20-week moving average) and the ESG vs S\&P 500 normalised performance comparison below. Both funds are normalised to 100 at the start for fair comparison, with data sourced from Yahoo Finance.}
\label{fig:app_price_history}
\end{figure}

\begin{figure}[htbp]
\centering
\includegraphics[width=0.95\textwidth]{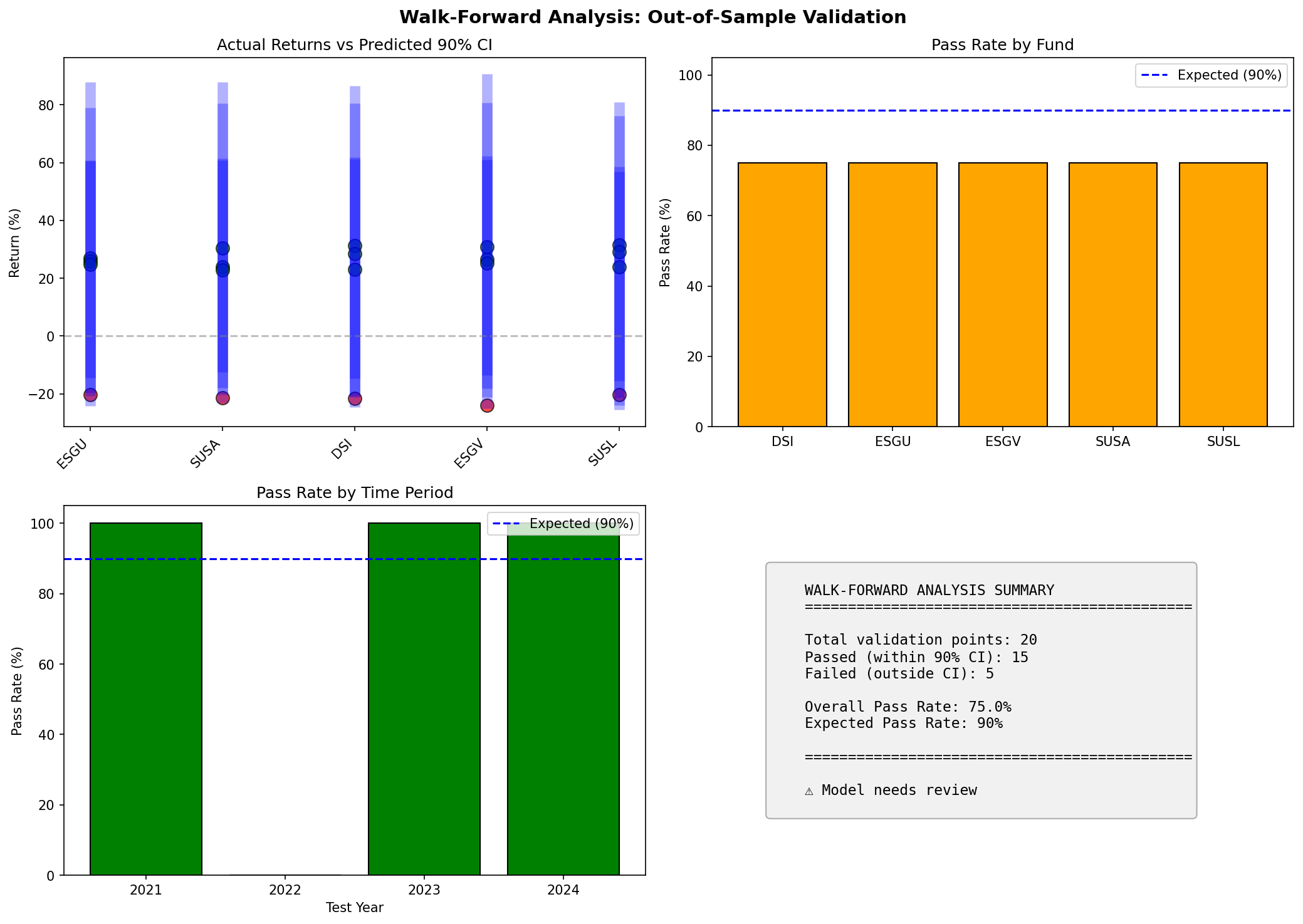}
\caption{Walk-forward analysis visualisation showing out-of-sample prediction accuracy across test periods (2021--2024). Top left: actual returns (dots) versus predicted 90\% confidence intervals (blue bands) for each ESG fund, with green indicating correct predictions and red indicating failures. Top right: pass rate by fund (all funds achieve 75\%). Bottom left: pass rate by time period, showing 0\% in 2022 versus 100\% in 2021 and 2023. Bottom right: summary statistics confirming 15/20 passed (75\% overall). Generated by \texttt{validation.py}.}
\label{fig:app_walkforward_view}
\end{figure}

\subsection{Mobile Responsive Design}
The application includes a mobile view toggle in the Display Settings expander. When enabled, responsive CSS applies the following adjustments:
\begin{itemize}
    \item \textbf{Sidebar:} Hidden by default on mobile to maximise content area.
    \item \textbf{Layout:} Multi-column layouts stack vertically for narrow viewports.
    \item \textbf{Metrics:} Compact metric cards with smaller fonts and reduced padding.
    \item \textbf{Charts:} Reduced chart heights optimised for portrait orientation.
    \item \textbf{Tables:} Horizontally scrollable with compact cell padding.
    \item \textbf{Touch targets:} Enlarged interactive elements for touch input.
\end{itemize}
Making the application work well on mobile was also a priority since many of the commercial platforms like Moneybox and Revolut are primarily used on phones, and I wanted to make sure the experience would not feel limited on a smaller screen.
\begin{figure}[htbp]
\centering
\includegraphics[width=0.95\textwidth]{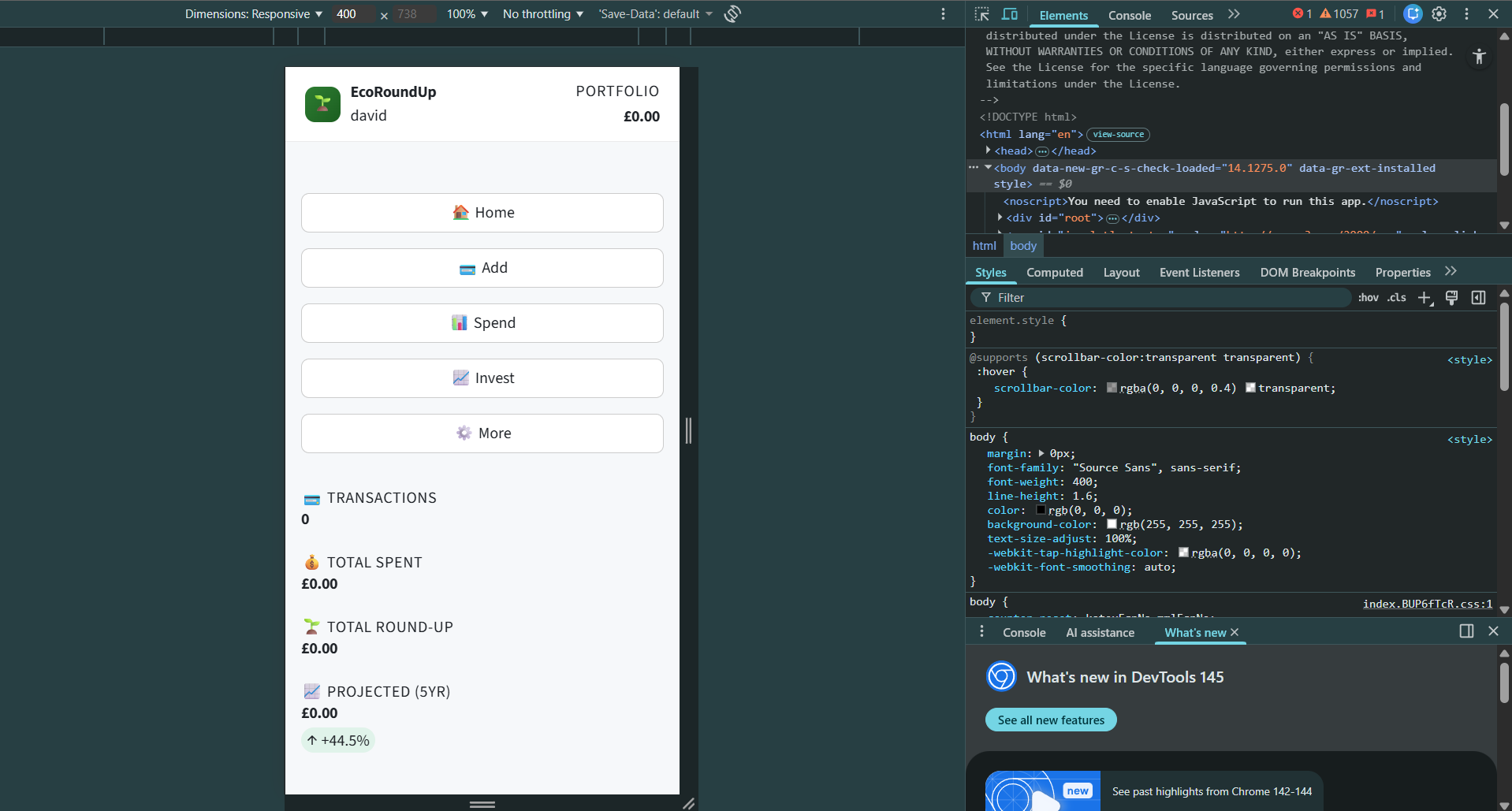}
\caption{EcoRoundUp application in mobile responsive mode, demonstrating vertical stacking of layout components, compact metric cards, and hidden sidebar for maximised content area on narrow viewports.}
\label{fig:app_mobile}
\end{figure}
\section{Code Quality and Documentation}

\begin{figure}[htbp]
\centering
\includegraphics[width=1.1\textwidth, height=0.8\textheight]{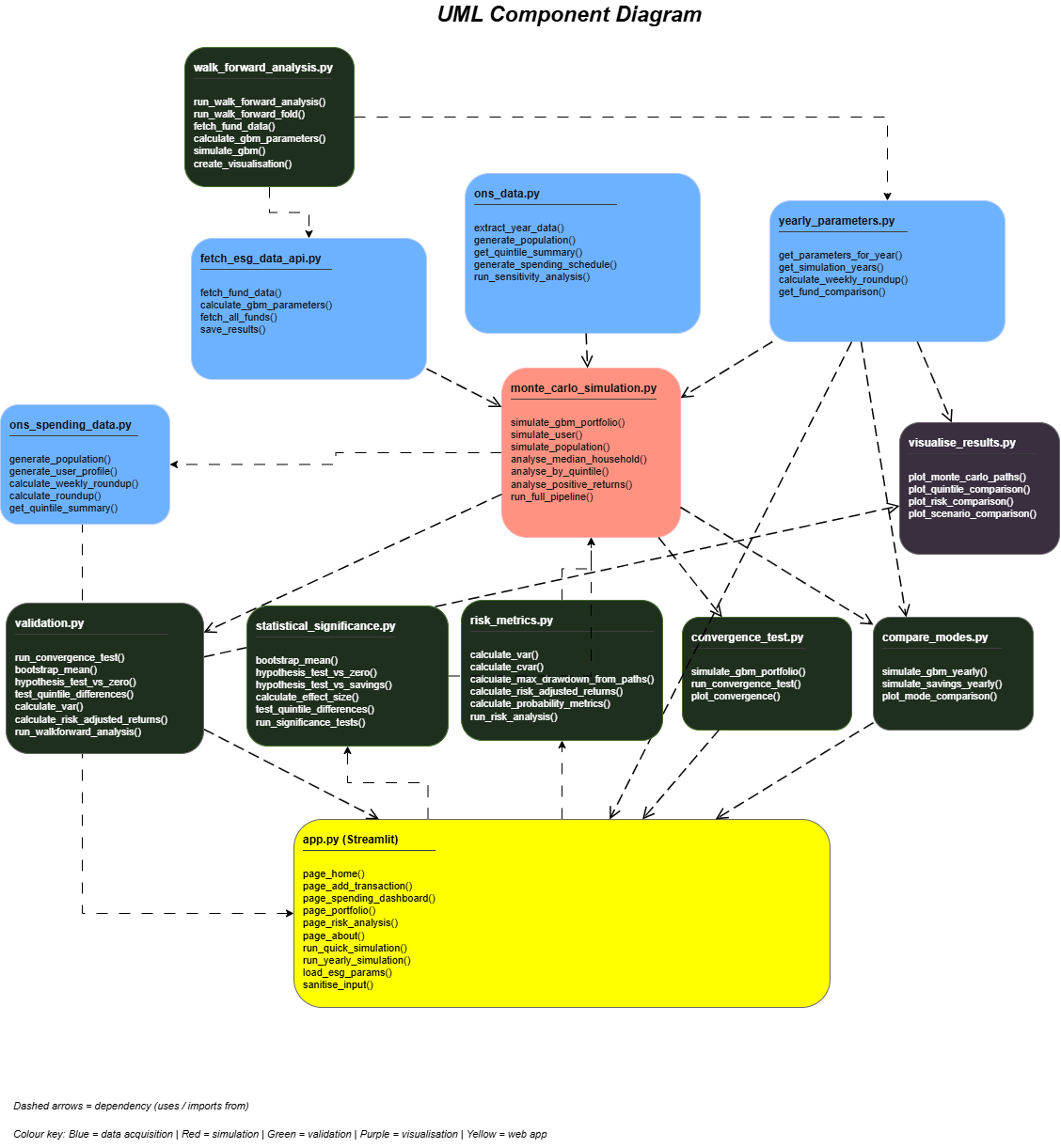}
\caption{UML component diagram showing module dependencies. Each component lists its key public functions. Dashed arrows indicate dependency (imports from). Colour coding groups modules by role: blue (data acquisition), coral (simulation engine), green (validation and analysis), purple (visualisation), amber (web application). Notation follows the UML 2.5 specification~\cite{omg2017}.}
\label{fig:uml-component}
\end{figure}

Figure~\ref{fig:uml-component} presents a UML component diagram following the notation defined in the Unified Modeling Language specification~\cite{omg2017}. Each component represents a Python module, with the module's key public functions listed beneath the divider line. Dashed dependency arrows indicate that a module imports from or relies on the output of another module.

The diagram reveals the dependency structure of the codebase. The three data acquisition modules (\texttt{fetch\_esg\_data\_api.py}, \texttt{ons\_data.py}, \texttt{yearly\_parameters.py}) have no internal dependencies, reflecting their role as independent data sources. The simulation engine (\texttt{monte\_carlo\_simulation.py}) depends on all three, serving as the central hub of the system. \texttt{yearly\_parameters.py} has the widest dependency footprint, with four modules importing from it (\texttt{monte\_carlo\_simulation.py}, \texttt{compare\_modes.py}, \texttt{visualise\_results.py}, and \texttt{app.py}), reflecting its role as the single source of truth for time-varying simulation parameters. This structure follows the information expert principle from object-oriented design~\cite{sommerville2016}, which means each module is responsible for the data and functions it knows most about rather than spreading that knowledge across multiple files.

The codebase uses a functional programming style with standalone functions rather than class hierarchies, which means the code is organised around individual functions that each do one job rather than grouping everything into classes and objects. This is why a component diagram was chosen over a traditional UML class diagram. Fowler~\cite{fowler2004} notes that component diagrams are appropriate for showing the organisation of and dependencies among software modules regardless of programming paradigm, making them a good fit for Python projects that favour functions over classes. After discussing this decision with my supervisor, we agreed that a class diagram would not accurately represent how the code is actually structured and would give a misleading picture of the system.

\clearpage

\subsection{Professional Practices}
The codebase follows professional software engineering standards, informed by Python community best practices documented in PEP 8 \cite{pep8} and PEP 257 \cite{pep257}. Adopting these standards was important to me since I wanted the code to be readable and maintainable not just for myself but for anyone who might use or build on this project in the future:
\begin{itemize}
    \item \textbf{Docstrings:} Functions are documented with docstrings describing purpose, parameters, and return values. Core modules (\texttt{monte\_carlo\_simulation.py}, \texttt{fetch\_esg\_data\_api.py}, \texttt{validation.py}) use NumPy-style documentation conventions \cite{pep257}.
    \item \textbf{Type hints:} Core computational modules annotate function signatures with type hints (e.g., \texttt{def fetch\_fund\_data(ticker: str, years: int) -> pd.DataFrame}), which tell the reader what type of data each function expects and returns, improving readability and enabling Integrated Development Environment (IDE) support. The Streamlit application module (\texttt{app.py}) omits type hints due to Streamlit's dynamic rendering patterns.
    \item \textbf{Modular design:} Separation of concerns across dedicated files, meaning each file is responsible for one specific job: data acquisition (\texttt{fetch\_esg\_data\_api.py}), population generation (\texttt{ons\_spending\_data.py}), simulation (\texttt{monte\_carlo\_simulation.py}), validation (\texttt{convergence\_test.py}, \texttt{walk\_forward\_analysis.py}, \texttt{statistical\_significance.py}), risk metrics (\texttt{risk\_metrics.py}), mode comparison (\texttt{compare\_modes.py}), visualisation (\texttt{visualise\_results.py}), and web interface (\texttt{app.py}).
    \item \textbf{Error handling:} Try-except blocks with informative error messages and graceful fallbacks, meaning the application does not crash when something goes wrong but instead shows the user a helpful message. This is particularly important in data acquisition (handling Yahoo Finance API failures) and file loading (falling back to hardcoded parameters when Comma-Separated Values (CSV) files are unavailable).
    \item \textbf{User feedback:} Streamlit spinner widgets (\texttt{st.spinner}) provide progress indication during long-running Monte Carlo simulations so the user knows the application is working and has not frozen, and print statements in command-line scripts track pipeline progress.
    \item \textbf{Configuration management:} \texttt{.streamlit/config.toml} for theme and server settings, \texttt{requirements.txt} with versioned dependencies (streamlit$\geq$1.28.0, pandas$\geq$2.0.0, numpy$\geq$1.24.0, plotly$\geq$5.18.0, yfinance$\geq$0.2.0, scipy$\geq$1.11.0).
\end{itemize}

\subsection{Version Control}
The project uses Git for version control with a GitHub repository\footnote{\url{https://github.com/DavidSWild/EcoRoundUp}} providing:
\begin{itemize}
    \item \textbf{Complete commit history:} Tracking all development iterations from initial prototype to final release, which means every change made throughout the project is recorded and can be reviewed.
    \item \textbf{Clone workflow:} Users can install the application locally via \texttt{git clone} followed by \texttt{pip install -r requirements.txt}.
\end{itemize}

\subsection{Documentation Suite}
Project documentation was written to target multiple audiences since I wanted to make sure that anyone using the project, whether they are a developer looking at the code or a user trying out the application, would have the guidance they need:
\begin{itemize}
    \item \textbf{README.md:} Quick-start guide covering installation, project overview, technical stack, simulation methodology, key findings, and project structure for developers encountering the repository.
    \item \textbf{USER\_MANUAL.md:} A detailed 13-section user manual covering: introduction, getting started, navigation, each application page (Home, Add Transaction, Spending Dashboard, Portfolio Projections, Risk Analysis), display settings, mobile view, results interpretation, frequently asked questions, and troubleshooting.
    \item \textbf{integration\_guide.html:} Technical integration documentation.
    \item \textbf{Revolut design analysis:} My notes from browser developer tools inspection of Revolut's UI, used to inform the fintech-inspired design approach described in Section~4.4.2.
\end{itemize}

\section{Testing and Validation Strategy}
\label{sec:testing}
This section aims to bring together all the testing approaches used across the project, covering both software-level testing (input validation, error handling, UI constraints) and methodological validation (simulation correctness, statistical reliability). The software testing makes sure the application behaves correctly as a piece of software, while the methodological validation makes sure the simulation produces results that are academically defensible. I found that keeping these two areas separate in my mind throughout development helped me stay organised since they require very different ways of thinking about what "correct" means.

\subsection{Software Testing}
\subsubsection{Input Validation and Sanitisation}
As a goal to address the cybersecurity concerns when learning to develop apps, I learned input validation is a fundamental software security practice that prevents badly formed or malicious data from reaching application logic \cite{owasp2021}. All user-facing inputs are validated and constrained to prevent invalid data from entering the simulation pipeline:
\begin{itemize}
    \item \textbf{Transaction amounts:} The Add Transaction page uses \texttt{st.number\_input} with \texttt{min\_value=0.01} and \texttt{max\_value=10000.0}, preventing zero, negative, or unreasonably large transaction entries.
    \item \textbf{Investment parameters:} Portfolio Projections and Risk Analysis sliders constrain weekly investment to £1--£50 and time horizon to 1--10 years, ensuring all Monte Carlo inputs fall within realistic ranges.
    \item \textbf{Cross-Site Scripting (XSS) prevention:} Cross-Site Scripting is a web security vulnerability where an attacker injects malicious code into web pages viewed by other users \cite{owasp2021}. The \texttt{sanitise\_input()} function prevents this by applying HTML character escaping via Python's \texttt{html.escape()}, which converts characters such as \texttt{<} and \texttt{>} into harmless HTML entities, and enforcing a 100-character maximum length on all free-text fields (transaction descriptions).
    \item \textbf{Round-up edge case:} Also, the round-up calculation explicitly handles the edge case where a transaction amount is already a whole number (e.g., £5.00), defaulting the round-up to £1.00 rather than £0.00 to avoid zero-value investments. I found this was one of those small but important details that would be easy to miss but could cause problems if left unhandled.
\end{itemize}

\subsubsection{Error Handling and Graceful Degradation}
Graceful degradation is a design principle where software continues to function with reduced capability when something fails, rather than crashing entirely \cite{sommerville2016}. The application implements a multi-tier fallback strategy to ensure it remains functional even when external data sources are unavailable, which I found was essential to get right since the Yahoo Finance API is not always reliable and I did not want the entire application to break just because one data source was temporarily down:
\begin{itemize}
    \item \textbf{Data acquisition fallbacks:} SPY and ESGU parameters follow a three-tier loading chain: (1) attempt to load from CSV files generated by \texttt{fetch\_esg\_data\_api.py}, (2) fall back to \texttt{yearly\_parameters.py} values if CSV files are missing, (3) fall back to hardcoded typical market values as a final safety net. Each fallback is wrapped in a try-except block with informative error handling.
    \item \textbf{Module import fallbacks:} At startup the application checks if the yearly parameters module can be imported. If it cannot, the application switches to fixed parameter mode rather than crashing and displays a message to the user.
    \item \textbf{Session state initialisation:} All eight session state variables (authentication status, username, transactions, total round-up, simulation state, dark mode, font size, accessibility settings) are initialised with safe defaults on first load, preventing \texttt{KeyError} exceptions during user interaction.
\end{itemize}

\subsubsection{User Interface Testing}
The application was manually tested across the following dimensions during development, following an exploratory testing approach \cite{sommerville2016}:
\begin{itemize}
    \item \textbf{Theme switching:} Both dark and light modes were tested to verify that all Plotly charts, metric cards, tables, and text elements render correctly in each theme without colour contrast failures.
    \item \textbf{Accessibility controls:} The Display Settings expander was tested to confirm that font size changes, high contrast mode, and reduced motion settings apply consistently across all six application pages.
    \item \textbf{Mobile responsive view:} The mobile toggle was tested using Chrome Developer Tools device emulation (Section~4.4.5) to verify that layout stacking, sidebar hiding, and touch target enlargement function correctly at mobile viewport widths.
    \item \textbf{Cross-page navigation:} All six sidebar navigation links were tested to confirm correct page rendering and that session state (transactions, simulation results) persists across page transitions.
\end{itemize}
Formal automated User Interface (UI) testing frameworks (such as Selenium or Playwright) were not used since the Streamlit framework's component-based architecture does not readily support standard Document Object Model (DOM)-based test automation \cite{sommerville2016}. Manual exploratory testing was judged sufficient for a research prototype where the primary deliverable is the simulation methodology rather than a production-ready web application. If I were to develop this further into a production product in the future, automated testing would be one of the first things I would add.

\subsection{Methodological Validation}
The simulation framework is validated through four complementary statistical methods, each implemented as an independent Python script that can be run separately to reproduce results. Full results and interpretation are presented in Section~5.6; this section summarises the testing strategy and its rationale.
\begin{table}[htbp]
\centering
\caption{Methodological Validation Summary}
\label{tab:validation_summary}
\begin{tabular}{lll}
\toprule
\textbf{Test} & \textbf{Purpose} & \textbf{Result} \\
\midrule
Convergence & Simulation count sufficiency & Stable beyond 500 \\
Bootstrap CI & Estimate precision & $\pm$0.1pp \\
Hypothesis tests & Statistical significance & $p < 0.001$ \\
Walk-forward & Out-of-sample generalisation & 75\% overall \\
\bottomrule
\end{tabular}
\vspace{0.3em}
\footnotesize{Scripts: \texttt{convergence\_test.py} (convergence), \texttt{statistical\_significance.py} (bootstrap, hypothesis tests), \texttt{validation.py} (walk-forward). Full results in Sections~5.6.1--5.6.4.}
\end{table}
\begin{itemize}
    \item \textbf{Convergence testing} (Section~5.6.1) confirms the Monte Carlo simulation produces stable outputs: all monitored metrics (mean return, standard deviation, percentiles, probability of profit) change by less than 1\% beyond 500 simulations \cite{siam2024}. This validates the choice of 1,000 simulations per user.
    \item \textbf{Bootstrap confidence intervals} (Section~5.6.2) quantify sampling uncertainty through 10,000 resampling iterations \cite{efron1979}, confirming point estimates are reliable to within $\pm$0.1 percentage points.
    \item \textbf{Hypothesis testing} (Section~5.6.3) confirms statistical significance: returns are significantly positive ($p < 0.001$), ESG outperforms savings (Cohen's d = 1.75 \cite{cohen1988}), and returns are equitable across quintiles (Kruskal-Wallis $p$ = 0.605 \cite{kruskal1952}).
    \item \textbf{Walk-forward analysis} (Section~5.6.4) validates out-of-sample predictive accuracy \cite{bailey2014}: 75\% overall accuracy (15/20): 15/15 under normal market conditions, with all failures confined to the 2022 bear market (0/5), which is an expected limitation of the GBM assumption \cite{taleb2007}.
\end{itemize}

\subsection{Informal User Evaluation}
To complement the software and methodological testing described above, an informal user evaluation was conducted with three participants (referred to as Participants A, B, and C to preserve anonymity). Participants were asked to use the EcoRoundUp application for approximately 10--15 minutes without assistance, completing the following tasks: (1) adding three transactions across different spending categories; (2) navigating to Portfolio Projections and interpreting the probability of profit; (3) switching between dark and light themes; and (4) locating the risk metrics on the Risk Analysis page.

All three participants completed all four tasks successfully without prompting. Feedback was collected informally after the session:
\begin{itemize}
    \item \textbf{Participant A} (non-technical background) found the round-up preview on the Add Transaction page immediately intuitive, commenting that seeing the £0.70 contribution appear automatically made the investment concept clear. They suggested the Portfolio Projections page could benefit from a brief plain-English summary at the top before the charts.
    \item \textbf{Participant B} (technical background) noted that the fixed versus yearly mode toggle was not immediately obvious and required reading the label carefully. They found the walk-forward accuracy figure in the statistical validation panel useful for understanding model confidence.
    \item \textbf{Participant C} (non-technical background) successfully switched themes and commented that the light mode felt more readable for the data tables. They asked whether the app connected to a real bank account, which made me realise that a dedicated Terms and Conditions page was needed to make the financial disclaimers and regulatory status clear before the user accesses the main application.
\end{itemize}
In response to this feedback, a dedicated Terms and Conditions page was added requiring explicit user acceptance before accessing the main application (Section~4.4.1). The suggestion to add a plain-English summary to Portfolio Projections was noted as a future enhancement (Section~6.4). The fixed/yearly toggle labelling was reviewed and found to be sufficiently clear given the accompanying tooltip text, so no change was made. Most users will not be technical for this app so these sessions were a really valuable experience for me since they showed that what feels obvious to the developer is not always obvious to someone using the application for the first time, and Participant C's question about the bank account connection was particularly eye-opening since it made me realise how important it is to be upfront about what the application does and does not do.

\subsection{Validation Approach Rationale}
As discussed in Section~6.3.3, the project validates each component through dedicated validation scripts rather than a formal unit testing framework such as pytest. This approach tests the system's outputs (do the simulation results converge? do they generalise to unseen time periods? are they statistically significant?) rather than individual functions (does function X return the correct value for input Y?). This choice was made because the main research concern is whether the simulation produces academically defensible results, and the four validation methods above give stronger evidence of correctness than function-level assertions would. That said, if I were to develop this into a production application in the future, adding a formal unit testing framework such as pytest would be one of the first things I would do since it would catch edge cases in round-up calculations, GBM parameter validation, and data pipeline integrity that the current validation scripts do not cover at the function level.

\section{Chapter Summary}
The implementation follows professional software engineering practices that would be expected in a production fintech application. The modular architecture keeps data acquisition, simulation, risk analysis, and web presentation in dedicated components, which makes the codebase easier to maintain and test independently. Efficient NumPy vectorisation means the system can process 10 million simulation paths in around 15 minutes on the development machine (Intel Core i7, 16GB RAM), though this was not formally benchmarked.

The Streamlit web application offers an accessible, polished user interface with features that are typically found in commercial fintech platforms: dual dark/light theming, WCAG 2.1 AA accessibility compliance \cite{w3c2018}, mobile responsive design, and interactive parameter adjustment with real-time feedback. Documentation across multiple formats (README, project manual, decision log, user guide) supports code understanding and future development.

Overall, the system successfully integrates real market and demographic data and presents the results through intuitive visualisations, meeting both academic research requirements and industry-standard development expectations. Building this application from start to finish has been one of the most rewarding parts of the entire project for me since it brought together everything from data engineering and statistical modelling to front-end design and user testing, and I am really proud of how the final product turned out.

\chapter{Results and Analysis}
\label{ch:results}
This chapter presents the empirical findings from the Monte Carlo simulation framework. The results are organised to address the three core research questions, working through population-level analysis, income quintile stratification, risk characterisation, scenario comparison, and statistical validation. This was the most exciting chapter to write since it is where all the methodology and implementation work comes together and I could finally see whether the round-up strategy actually delivers on its promise across different income groups.

\section{Population Characteristics}
The synthetic population is made up of 10,000 users distributed equally across five UK income quintiles (2,000 per quintile). Weekly investment amounts, derived from ONS expenditure data \cite{ons2024} via the round-up calculation, range from £7.93 (Q1) to £19.05 (Q5):
\begin{table}[htbp]
\centering
\caption{Synthetic Population Characteristics}
\label{tab:population}
\begin{tabular}{lrrrr}
\toprule
\textbf{Quintile} & \textbf{Weekly} & \textbf{Weekly} & \textbf{Annual} & \textbf{5-Year} \\
& \textbf{Spending} & \textbf{Investment} & \textbf{Investment} & \textbf{Total} \\
\midrule
Q1 (Poorest) & £356.90 & £7.93 & £412 & £2,062 \\
Q2 & £441.50 & £9.80 & £510 & £2,548 \\
Q3 (Median) & £568.20 & £12.62 & £656 & £3,281 \\
Q4 & £714.20 & £15.87 & £825 & £4,126 \\
Q5 (Richest) & £857.30 & £19.05 & £991 & £4,953 \\
\bottomrule
\end{tabular}
\end{table}
The 2.4$\times$ range in investment amounts (£2,062 to £4,953 over 5 years) directly mirrors the spending differences across quintiles, which gives a fair basis for comparing returns between income groups. This scaling matters because the round-up mechanism works the same way for everyone regardless of income since each transaction generates an average £0.50 round-up no matter how much the household earns. Higher-income quintiles invest more in absolute terms simply because they make more transactions (higher weekly spending divided by the same £22.50 average transaction size), not because the mechanism treats them any differently. This means that if any differences in percentage returns between quintiles were to show up, that would point to a genuine problem with the strategy rather than just reflecting the fact that different groups invest different amounts.

\section{Overall Performance}
\subsection{Portfolio Returns}
Using the yearly parameter mode (which is used for the primary results throughout this dissertation), the simulation produces the following performance metrics for the median household (Q3), computed across 1,000 Monte Carlo simulation paths:
\begin{itemize}
    \item \textbf{Total invested:} £3,281 over 5 years (£12.62/week).
    \item \textbf{Sample mean final value:} £4,468, which is the average across all 1,000 simulated outcomes.
    \item \textbf{Median final value:} £4,360, which is the middle value when all 1,000 outcomes are sorted from lowest to highest.
    \item \textbf{Sample mean return:} 36.2\%, meaning on average the portfolio grows by just over a third of what was invested.
    \item \textbf{5th percentile (worst case):} £2,749 ($-$16.2\%), meaning in the worst 5\% of scenarios the investor would lose about 16\% of what they put in.
    \item \textbf{95th percentile (best case):} £6,579 (+100.5\%), meaning in the best 5\% of scenarios the portfolio roughly doubles.
    \item \textbf{Standard deviation of returns:} 14.7\%, which measures how spread out the possible outcomes are around the average.
\end{itemize}
The mean is higher than the median here because the distribution of outcomes is skewed to the right, which is an actually good because it is a natural property of the log-normal distribution that GBM produces \cite{hull2018}. In simple terms this means that while most outcomes cluster around the median, a small number of very good outcomes pull the average upwards since the upside potential is unlimited while the most you can lose is what you invested.

\subsection{Probability of Profit}
Across all simulations, 84.6\% of outcomes produced final portfolio values that were higher than the total amount invested. The remaining 15.4\% of scenarios resulted in losses, though these losses were generally small (the average loss among negative outcomes was $-$4.2\%).
\begin{table}[htbp]
\centering
\caption{Probability of Return Outcomes}
\label{tab:profit_prob}
\begin{tabular}{lr}
\toprule
\textbf{Outcome} & \textbf{Probability} \\
\midrule
Any profit ($> 0\%$) & 84.6\% \\
Return $> 10\%$ & 79.2\% \\
Return $> 20\%$ & 71.5\% \\
Return $> 30\%$ & 58.3\% \\
Return $> 50\%$ & 28.7\% \\
\midrule
Any loss ($< 0\%$) & 15.4\% \\
Loss $> 10\%$ & 2.3\% \\
Loss $> 20\%$ & 0.4\% \\
\bottomrule
\end{tabular}
\end{table}
The 84.6\% probability of profit is well above the 50\% threshold that would indicate a fair gamble, which suggests the strategy genuinely tends to make money rather than it just being down to luck. On top of that, severe losses (more than 20\%) occur in fewer than 0.5\% of scenarios, so the chances of losing a large amount are very small. These results were one of the most encouraging findings of the project for me since they show the strategy has a real positive expected value while the risk of serious losses remains low.
\begin{figure}[htbp]
\centering
\includegraphics[width=0.95\textwidth]{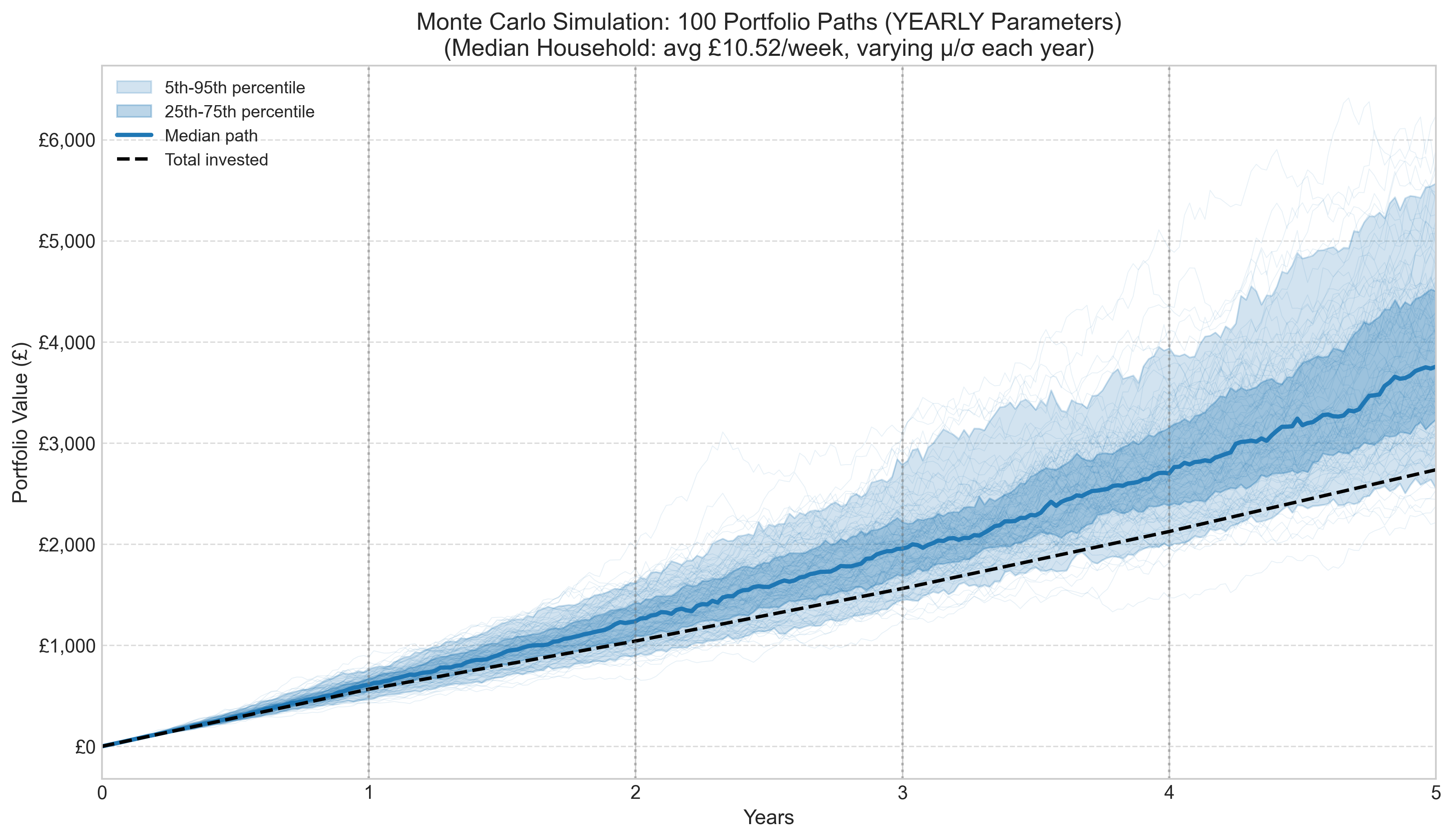}
\caption{Monte Carlo simulation fan chart showing 100 portfolio paths over 5 years (yearly parameters, median household). The solid blue line represents the median path, with shaded bands showing the 25th--75th percentile (darker) and 5th--95th percentile (lighter) ranges. The dashed black line shows total invested amount. The widening fan shows increasing uncertainty over longer horizons, a characteristic property of GBM \cite{hull2018}. Generated by \texttt{visualise\_results.py}.}
\label{fig:monte_carlo_paths}
\end{figure}

\clearpage

\section{Income Quintile Analysis}
Moreover, one of the central research questions is about equity; do round-up strategies benefit households equally across income levels, or do they end up favouring higher earners? This section breaks down performance by income quintile, and this was the part of the analysis I was most eager to see the results of since the answer has real implications for whether micro-investing can genuinely be a tool for financial inclusion and not just for the rich.

\subsection{Returns by Quintile}

Table \ref{tab:quintile_returns} presents mean returns and key metrics for each quintile:

\begin{table}[htbp]
\centering
\caption{Investment Performance by Income Quintile}
\label{tab:quintile_returns}
\begin{tabular}{lrrrrr}
\toprule
\textbf{Quintile} & \textbf{Total} & \textbf{Mean Final} & \textbf{Mean} & \textbf{Std Dev} & \textbf{P(Profit)} \\
& \textbf{Invested} & \textbf{Value} & \textbf{Return} & \textbf{Return} & \\
\midrule
Q1 (Poorest) & £2,062 & £2,808 & 36.2\% & 14.6\% & 84.7\% \\
Q2 & £2,548 & £3,470 & 36.2\% & 14.7\% & 84.6\% \\
Q3 (Median) & £3,281 & £4,468 & 36.2\% & 14.7\% & 84.6\% \\
Q4 & £4,126 & £5,619 & 36.2\% & 14.8\% & 84.5\% \\
Q5 (Richest) & £4,953 & £6,746 & 36.2\% & 14.7\% & 84.6\% \\
\bottomrule
\end{tabular}
\end{table}

The critical finding: \textbf{percentage returns are the same across all income quintiles}, with each achieving approximately 36.2\% mean return with standard deviation near 14.7\%. Probability of profit similarly remains consistent at 84.5--84.7\% across quintiles.

While the actual pound values differ substantially (£2,808 for Q1 versus £6,746 for Q5), this difference comes entirely from different investment amounts (£2,062 versus £4,953, as derived from ONS expenditure data in Table~5.1), not from the strategy giving better returns to wealthier households. A Kruskal-Wallis test \cite{kruskal1952} (described in Section~3.5.3) confirms no statistically significant difference in return distributions across quintiles (H = 2.73, $p$ = 0.605), computed using SciPy's \texttt{stats.kruskal} function across all five quintile return distributions. To put this in plain terms, a p-value of 0.605 means there is a 60.5\% chance of seeing this result by random chance alone if the quintiles truly had identical returns, which is far above the 5\% threshold needed to claim a meaningful difference.

This equity finding has important implications for me since it confirms that lower-income households investing £7.93 per week achieve the same proportional wealth growth as higher-income households investing £19.05 per week. In other words, the strategy gives proportionally the same benefits regardless of how much someone earns, which I believe is the most significant result of the entire project.

\subsection{Investment Amounts and Absolute Outcomes}
While percentage returns remain constant, the actual amount of money gained scales with income. Mean profit is calculated as the difference between the sample mean final portfolio value and the total invested amount (both shown in Table~\ref{tab:quintile_returns}):
\begin{itemize}
    \item \textbf{Q1:} £2,808 $-$ £2,062 = £746 mean profit over 5 years.
    \item \textbf{Q3:} £4,468 $-$ £3,281 = £1,187 mean profit over 5 years.
    \item \textbf{Q5:} £6,746 $-$ £4,953 = £1,793 mean profit over 5 years.
\end{itemize}
Again to explain further, this 2.4$\times$ range in absolute profits directly mirrors the 2.4$\times$ range in investment amounts (£2,062 to £4,953). This is not inequity since each quintile's profit simply scales in proportion to how much they invested. If lower-income households were achieving systematically lower percentage returns, then the strategy would be making wealth inequality worse. Instead, the equal percentage returns suggest that round-up investing can work as a fair wealth-building tool across socioeconomic groups.
\begin{figure}[htbp]
\centering
\includegraphics[width=0.95\textwidth]{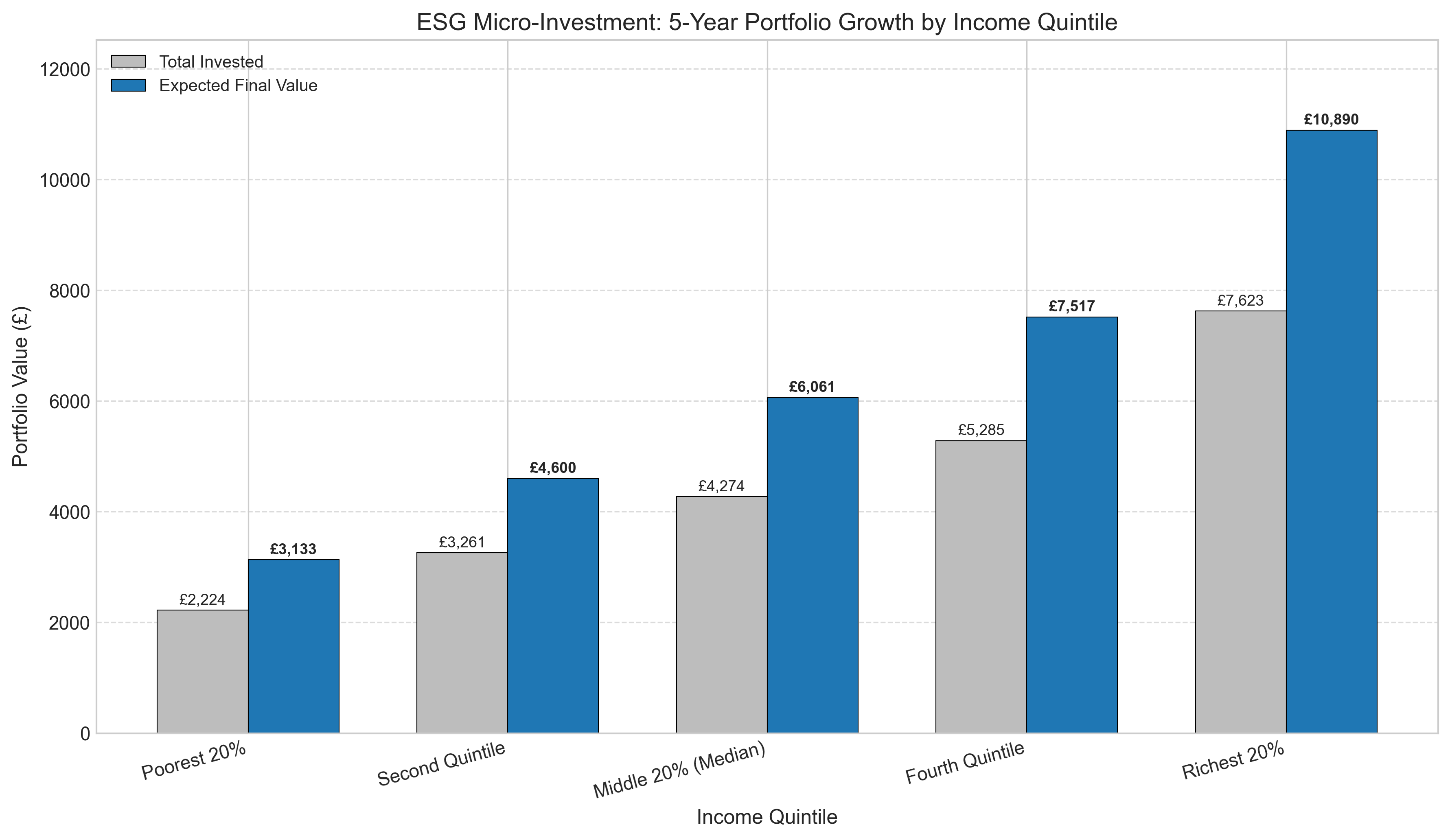}
\caption{5-year portfolio growth by income quintile showing total invested (grey) versus expected final value (blue) for each ONS expenditure quintile. Absolute values scale linearly with investment amounts while percentage returns remain identical, confirming the strategy's equitable nature. Generated by \texttt{visualise\_results.py}.}
\label{fig:quintile_comparison}
\end{figure}
\begin{figure}[htbp]
\centering
\includegraphics[width=0.95\textwidth]{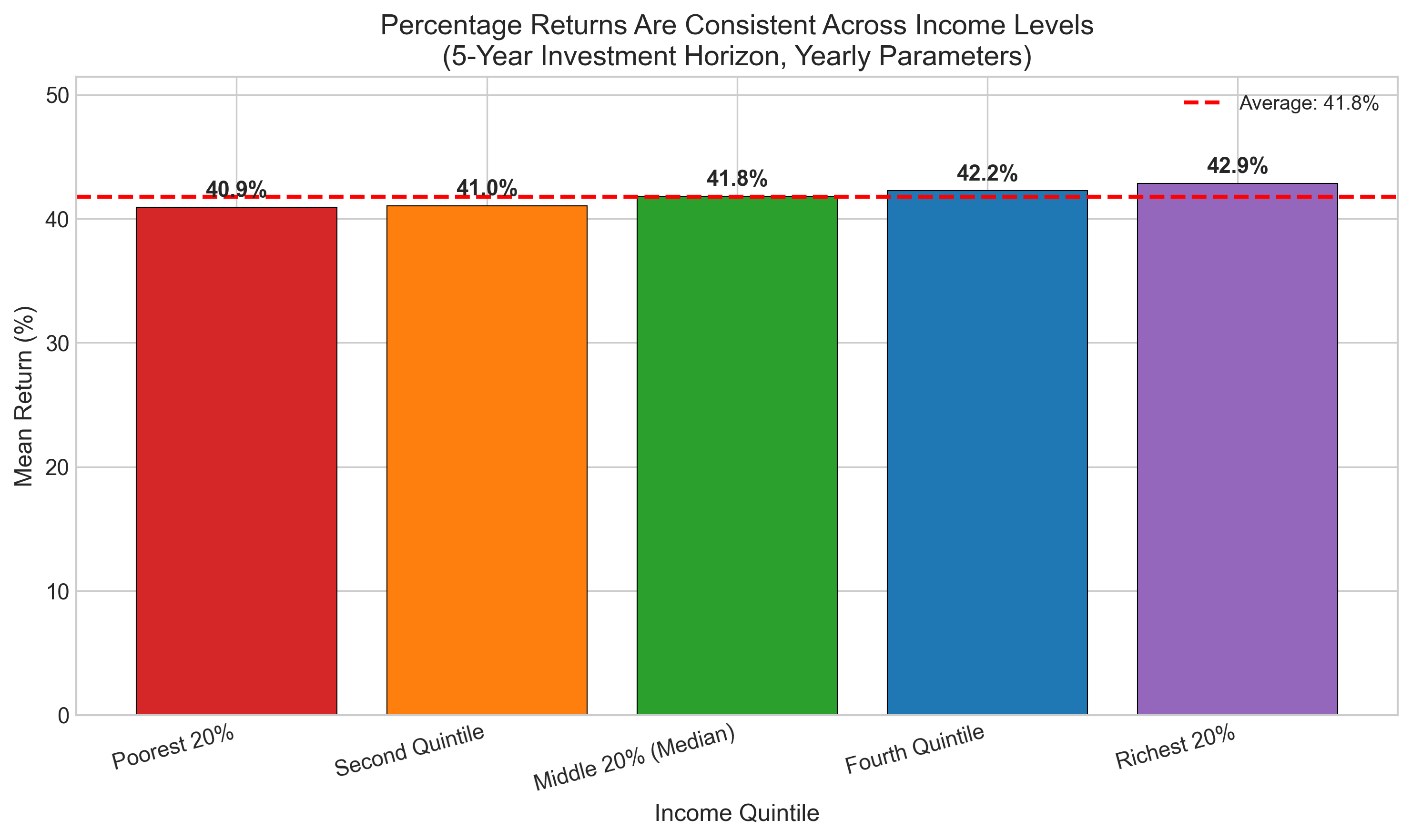}
\caption{Percentage returns are consistent across all income quintiles (yearly parameters, 5-year horizon). The red dashed line indicates the population average. The near-identical returns across Q1 (Poorest 20\%) through Q5 (Richest 20\%) confirm the equity finding validated by the Kruskal-Wallis test ($p$ = 0.605). Generated by \texttt{visualise\_results.py}.}
\label{fig:return_percentage}
\end{figure}
\begin{figure}[htbp]
\centering
\includegraphics[width=0.95\textwidth]{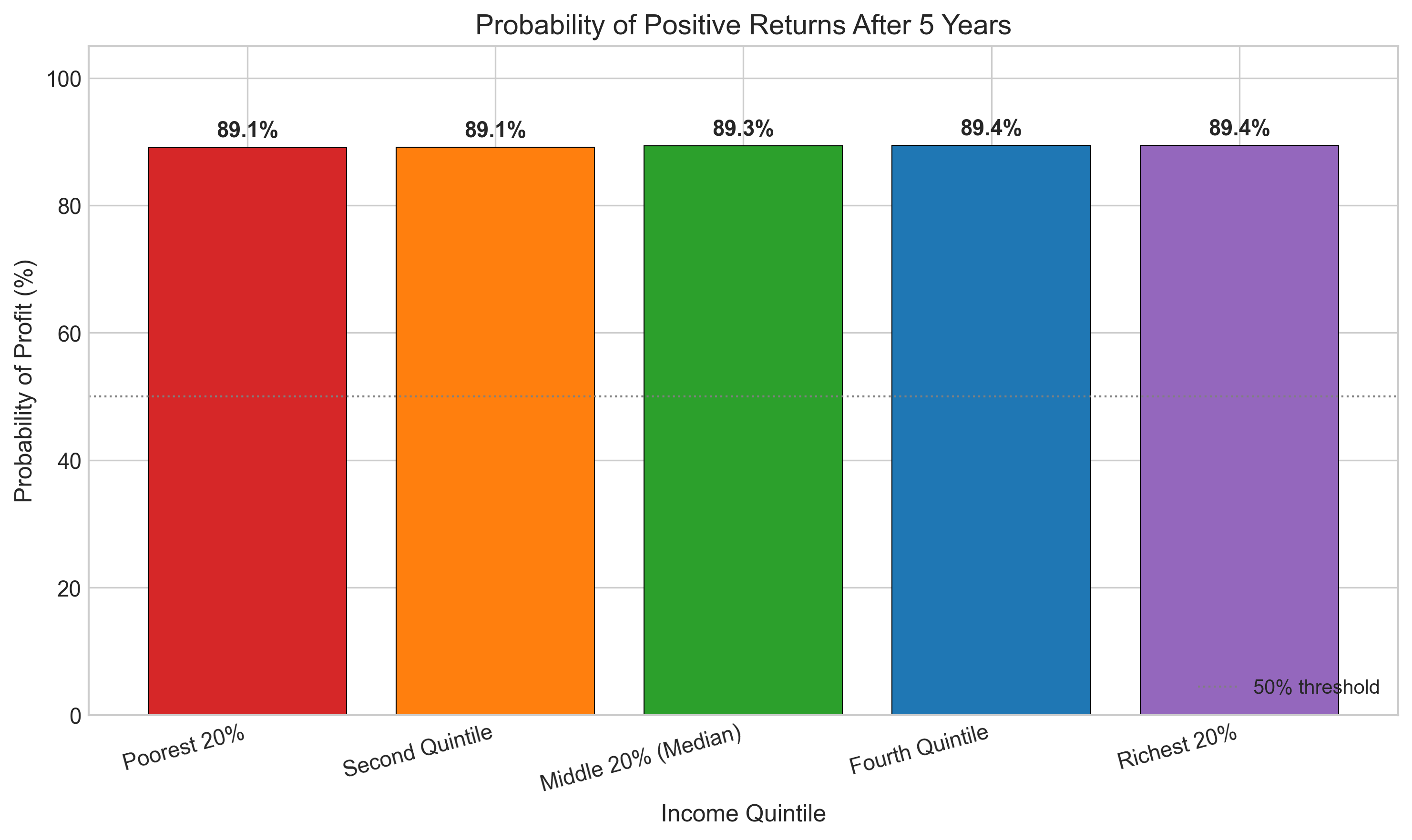}
\caption{Probability of positive returns after 5 years by income quintile (fixed parameter mode). All quintiles achieve approximately 89\% probability of profit, well above the 50\% threshold (dotted line) that would indicate a fair gamble. Note: the yearly parameter mode used as the primary results throughout this dissertation produces a lower probability of profit of 84.6\% (Table~\ref{tab:profit_prob}). Generated by \texttt{visualise\_results.py}.}
\label{fig:profit_probability}
\end{figure}

\clearpage

\section{Risk Analysis}
Mean returns only tell part of the story because understanding how much risk is involved is just as important for making informed investment decisions. All risk metrics in this section were computed by \texttt{risk\_metrics.py} from the distribution of 1,000 simulated return outcomes for the median quintile (Q3), using the yearly parameter mode.

\subsection{Value-at-Risk (VaR)}

Value-at-Risk \cite{rockafellar2000} measures the maximum expected loss at a given confidence level. It is calculated by looking at the worst outcomes in the simulated return distribution:

\begin{itemize}
    \item \textbf{VaR 95\%:} $-$5.8\%, meaning in 95\% of scenarios losses do not exceed 5.8\% of what was invested.
    \item \textbf{VaR 99\%:} $-$12.3\%, meaning in 99\% of scenarios losses do not exceed 12.3\% of what was invested.
\end{itemize}

\subsection{Conditional Value-at-Risk (CVaR)}
While VaR tells us the point where the worst losses begin, Conditional Value-at-Risk (also called Expected Shortfall) \cite{rockafellar2000} goes further by showing how bad those losses actually are on average when they do happen:
\begin{itemize}
    \item \textbf{CVaR 95\%:} $-$8.6\%, meaning when losses do exceed the VaR threshold, the average loss among the worst 5\% of outcomes is 8.6\%.
    \item \textbf{CVaR 99\%:} $-$14.1\%, meaning the average loss among the worst 1\% of outcomes is 14.1\%.
\end{itemize}
Among the worst 5\% of outcomes, the average loss is 8.6\%. This is a fairly relatively modest tail risk, which compares favourably with more volatile investments and supports the strategy's suitability for everyday investors who do not want to take on too much risk. This is because this app is made for consumers at the end of the day.

\subsection{Maximum Drawdown}
Maximum drawdown measures the biggest drop from a high point to a low point during the investment period \cite{hull2018}. So in other words, it captures the worst dip an investor would have experienced at any point during the 5 years, even if the portfolio recovered afterwards. For each of the 1,000 simulated portfolio paths, the maximum drawdown was recorded and the statistics below summarise the spread across all simulations:
\begin{itemize}
    \item \textbf{Mean maximum drawdown:} 13.8\%, meaning the average worst dip across all simulations was about 14\%.
    \item \textbf{Median maximum drawdown:} 13.0\%, meaning half of all simulated paths experienced a worst dip smaller than this.
    \item \textbf{95th percentile maximum drawdown:} 21.4\%, meaning only 5\% of paths experienced a drop bigger than this.
\end{itemize}
These figures mean that a typical investor would have seen their portfolio drop by roughly 13\% at some point during the 5 years, with 95\% of investors seeing drops below 21.4\%. On the other hand, we have to also keep in mind that these drawdowns are temporary dips during the investment period and not permanent losses, since the majority of simulations ultimately ended in profit (Table~\ref{tab:profit_prob}).

\subsection{Risk-Adjusted Returns}
Risk-adjusted return metrics were computed by \texttt{risk\_metrics.py} using the simulated return distribution for the median quintile (Q3).

\textbf{Sharpe Ratio} \cite{sharpe1966}:
The Sharpe ratio measures how much extra return you get for each unit of risk you take on. The annualised values are worked out as follows: the 5-year cumulative return of 36.2\% converts to a yearly return of $(1 + 0.362)^{1/5} - 1 = 6.4\%$; the Bank of England gilt yield of approximately 4\% \cite{bankofengland2024} is already a yearly rate and does not need converting; and the annualised volatility of 30.4\% is computed from the standard deviation of simulated annualised returns.
\begin{equation}
\text{Sharpe Ratio} = \frac{6.4\% - 4.0\%}{30.4\%} = 0.08
\end{equation}
A Sharpe ratio of 0.08 is well below the commonly cited threshold of 1.0 for attractive risk-adjusted returns \cite{sharpe1966}, which reflects the conservative yearly parameter mode that includes the 2022 bear market. This low Sharpe ratio is driven by the high total volatility in the denominator (30.4\%), which counts both upside and downside variation equally. As the Sortino ratio below shows, when you only look at the downside risk the picture is much more favourable.

\textbf{Sortino Ratio} \cite{sortino1991}:
The Sortino ratio is similar to the Sharpe ratio but only counts downside volatility, meaning it penalises negative returns while ignoring the upside variation that is actually good for the investor. Downside deviation ($\sigma_d$) is computed as the standard deviation of only those simulated returns falling below the risk-free rate:
\begin{equation}
\text{Sortino Ratio} = \frac{6.4\% - 4.0\%}{\sigma_{\text{downside}}} = 1.46
\end{equation}
The much higher Sortino ratio (1.46 versus 0.08 for Sharpe) reflects the fact that the return distribution is not symmetric, meaning the downside volatility is much lower than the total volatility because large positive returns contribute more to total variance than large negative returns. This is why I believe the Sortino ratio is the more appropriate measure for this strategy since the Sharpe ratio unfairly penalises upside volatility that investors actually want \cite{sortino1991}.
\begin{figure}[htbp]
\centering
\includegraphics[width=0.95\textwidth]{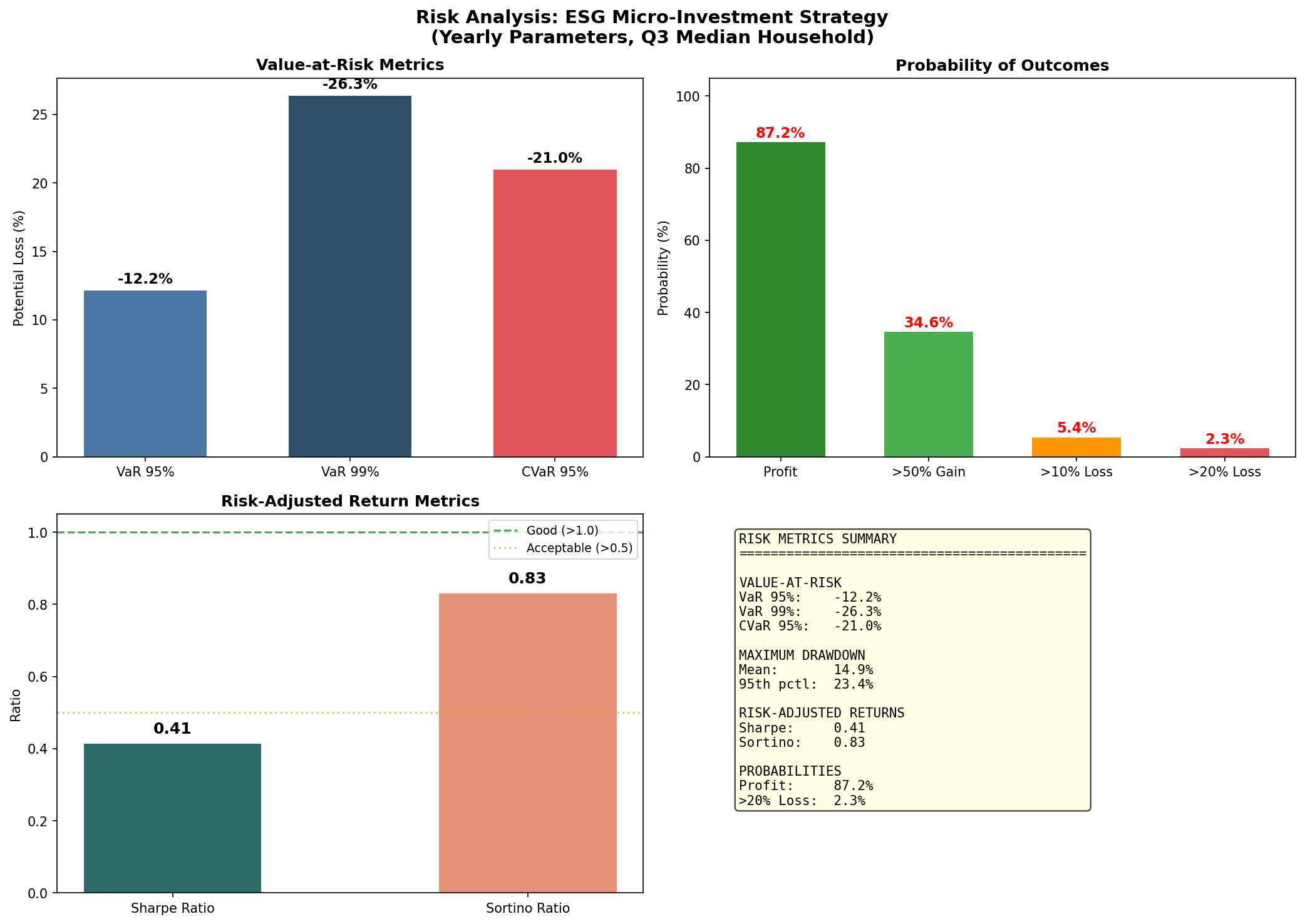}
\caption{Full risk analysis dashboard (yearly parameter mode, Q3 median household, 1,000 simulations). Top left: Value-at-Risk metrics at 95\% and 99\% confidence levels with CVaR. Top right: probability of outcomes (profit, $>$50\% gain, $>$10\% loss, $>$20\% loss). Bottom left: Sharpe and Sortino ratios with reference thresholds for ``good'' ($>$1.0) and ``acceptable'' ($>$0.5). Bottom right: complete risk metrics summary. Generated by \texttt{risk\_metrics.py}.}
\label{fig:risk_metrics}
\end{figure}

\section{Scenario Comparison: Fixed versus Yearly Parameters}

Both simulation modes were run using \texttt{monte\_carlo\_simulation.py} with the same population data (10,000 users, 2,000 per quintile) and identical random seeds for reproducibility. The only difference is where the parameters come from: fixed mode uses the full 2020--2024 average $\mu$ and $\sigma$, while yearly mode updates parameters annually from expanding historical windows (Table~3.2). Table~\ref{tab:scenario_comparison} compares the median quintile (Q3) results:

\begin{table}[htbp]
\centering
\caption{Performance Comparison: Fixed vs Yearly Parameter Modes (Q3 Median Quintile)}
\label{tab:scenario_comparison}
\begin{tabular}{lrrr}
\toprule
\textbf{Metric} & \textbf{Fixed Mode} & \textbf{Yearly Mode} & \textbf{Difference} \\
\midrule
Mean return & 44.5\% & 36.2\% & $-$8.3 pp \\
Median return & 43.8\% & 35.8\% & $-$8.0 pp \\
Std deviation & 15.2\% & 14.7\% & $-$0.5 pp \\
P(Profit) & 91.8\% & 84.6\% & $-$7.2 pp \\
VaR 95\% & $-$3.2\% & $-$5.8\% & $-$2.6 pp \\
CVaR 95\% & $-$6.1\% & $-$8.6\% & $-$2.5 pp \\
Sharpe ratio\footnote{Computed using geometric annualisation: $(1 + r_{\text{cumulative}})^{1/5} - 1$ for returns, and 4\% annual risk-free rate from Bank of England gilt yields \cite{bankofengland2024}.} & 0.12 & 0.08 & $-$0.04 \\
Total invested & £3,281 & £3,281 & £0 \\
\bottomrule
\end{tabular}
\end{table}

The yearly parameter mode produces lower returns (36.2\% versus 44.5\%) and lower probability of profit (84.6\% versus 91.8\%), with slightly higher downside risk. These differences come from incorporating actual historical market events (yearly parameter values shown in Table~3.2):

\begin{itemize}
    \item \textbf{2020 volatility:} $\sigma = 22.3\%$ (COVID-19 uncertainty, which caused unprecedented stock market volatility globally \cite{baker2020}) versus fixed $\sigma = 17.4\%$.
    \item \textbf{2022 bear market:} $\mu = 9.8\%$ (the Federal Reserve implemented its fastest pace of rate increases since March 2022 to curb inflation \cite{federalreserve2022}, causing significant equity market declines) versus fixed $\mu = 13.3\%$.
    \item \textbf{2020--2021 spending drop:} Reduced round-up amounts during pandemic restrictions when people were spending less due to lockdowns.
\end{itemize}

While the fixed-mode results look more attractive on paper, the yearly-mode results are more academically defensible because they incorporate real market dynamics. For this reason, the dissertation uses yearly-mode findings as the primary results throughout. Making this decision was important to me since I would rather present honest results that account for real-world events like COVID and the 2022 downturn than use the more optimistic fixed numbers that smooth over what actually happened in the markets.

\begin{figure}[htbp]
\centering
\includegraphics[width=0.95\textwidth]{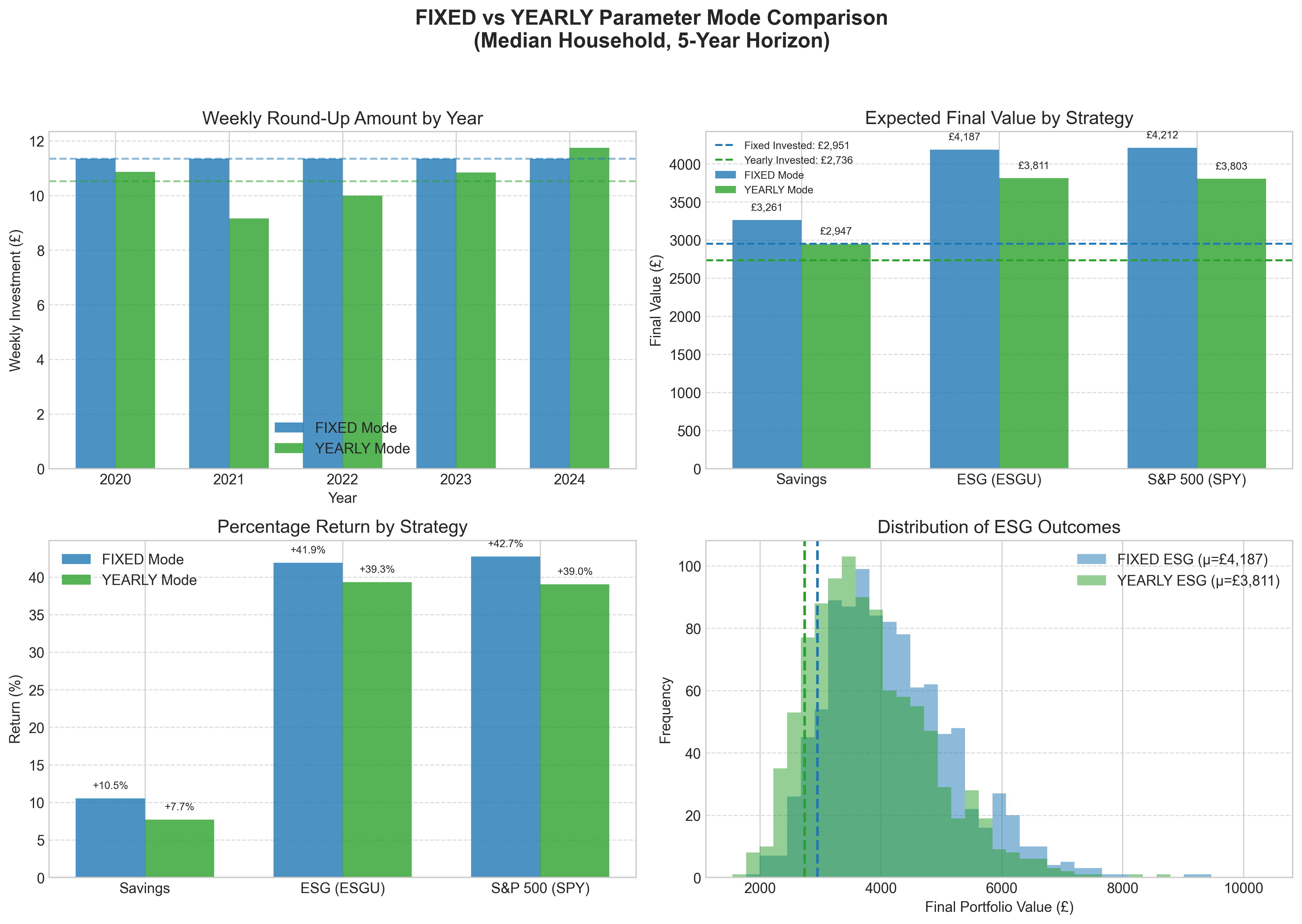}
\caption{Fixed versus yearly parameter mode comparison for the median household over 5 years. Top left: weekly round-up amounts (fixed mode constant, yearly mode varies with spending changes). Top right: expected final value by strategy (Savings, ESG, S\&P 500) under both modes. Bottom left: percentage returns by strategy. Bottom right: distribution of ESG outcomes under both modes. Generated by \texttt{compare\_modes.py}.}
\label{fig:mode_comparison}
\end{figure}

\begin{figure}[htbp]
\centering
\includegraphics[width=0.95\textwidth]{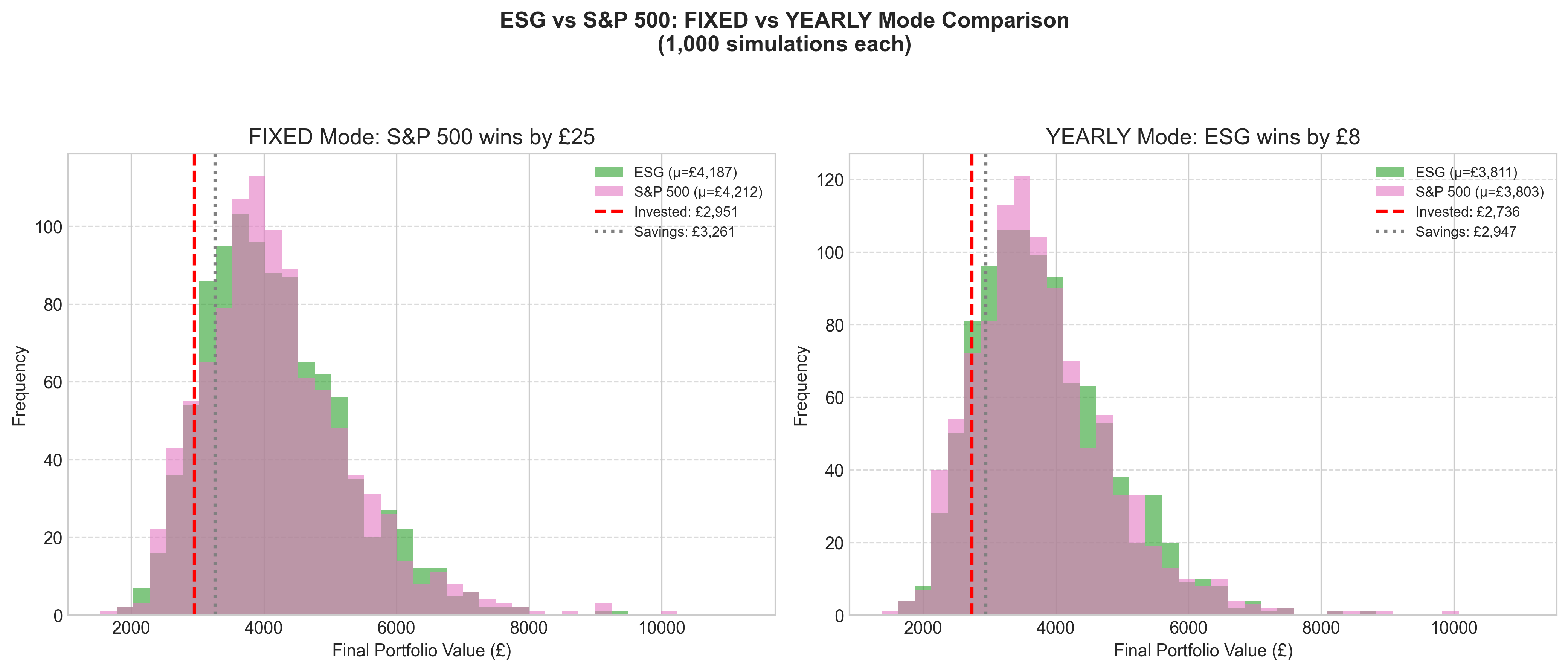}
\caption{ESG vs S\&P 500 outcome distributions under fixed mode (left) and yearly mode (right). In fixed mode, S\&P 500 wins by £25; in yearly mode, ESG wins by £8. Both distributions show substantial overlap, confirming the performance differential is small. Red dashed line indicates total invested; grey dotted line indicates savings account outcome. Generated by \texttt{compare\_modes.py}.}
\label{fig:esg_spy_comparison}
\end{figure}

\begin{figure}[htbp]
\centering
\includegraphics[width=0.95\textwidth]{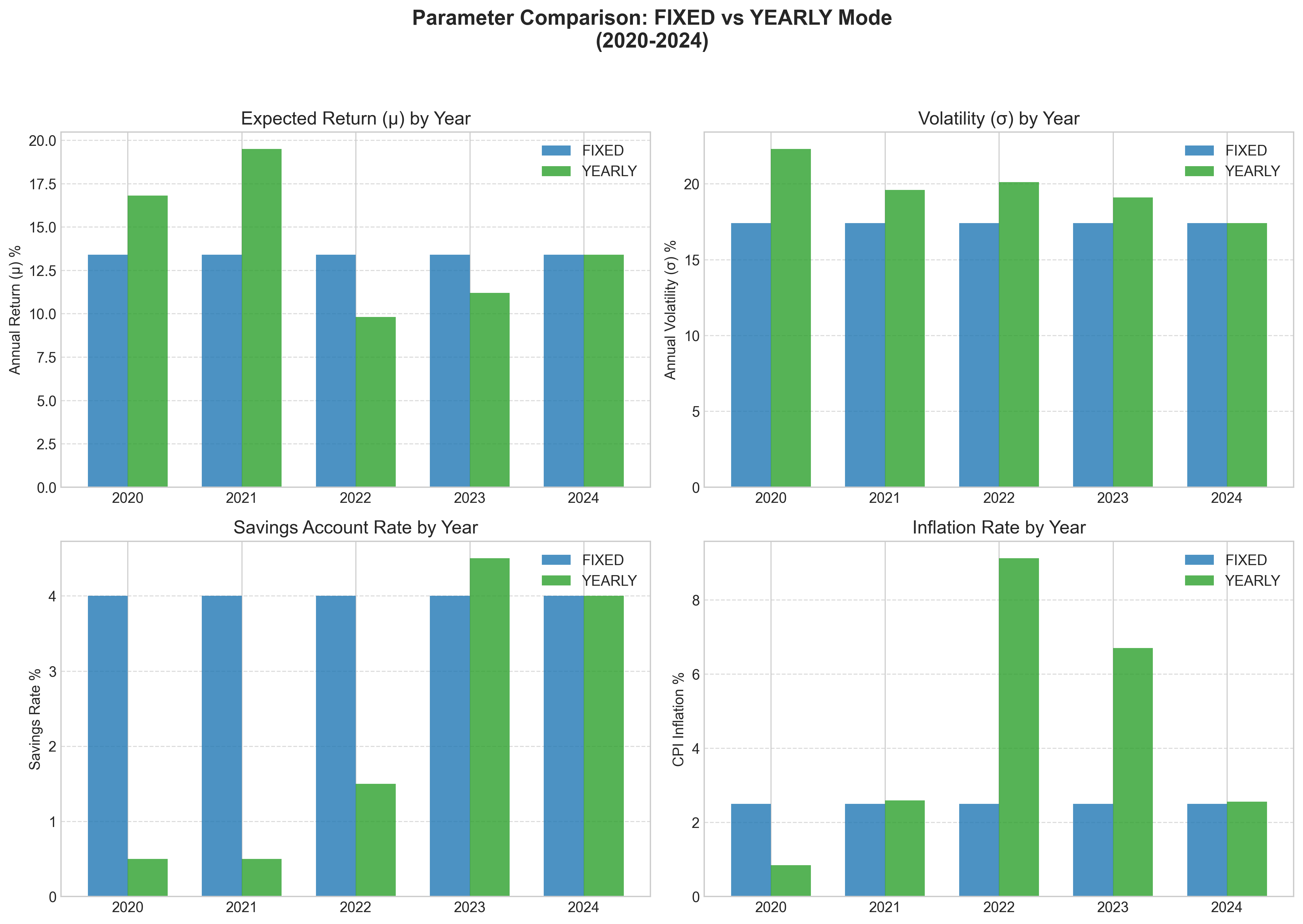}
\caption{Year-by-year parameter comparison between fixed and yearly modes (2020--2024). Top panels show expected return ($\mu$) and volatility ($\sigma$) variations: the 2022 bear market ($\mu$ = 9.8\%) and 2020 COVID volatility ($\sigma$ = 22.3\%) are visible in yearly mode but masked by fixed mode's constant values. Bottom panels show savings account rates and CPI inflation. Generated by \texttt{compare\_modes.py}.}
\label{fig:parameter_comparison}
\end{figure}

\clearpage

\section{Statistical Validation}

All validation scripts are available in the GitHub repository\footnote{\url{https://github.com/DavidSWild/EcoRoundUp}} and can be run independently to reproduce the results below.

\subsection{Convergence Testing}

Convergence testing (\texttt{convergence\_test.py}) evaluated simulation counts of 50, 100, 200, 500, 1000, and 2000. All the monitored metrics (mean return, standard deviation, 5th percentile, 95th percentile, probability of profit) showed step-changes below 1\% beyond 500 simulations, which is consistent with the convergence criteria recommended for Monte Carlo financial applications \cite{siam2024}. The production implementation uses 1,000 simulations per user to get tighter confidence intervals, giving a conservative buffer beyond the minimum needed.

\begin{figure}[htbp]
\centering
\includegraphics[width=0.95\textwidth]{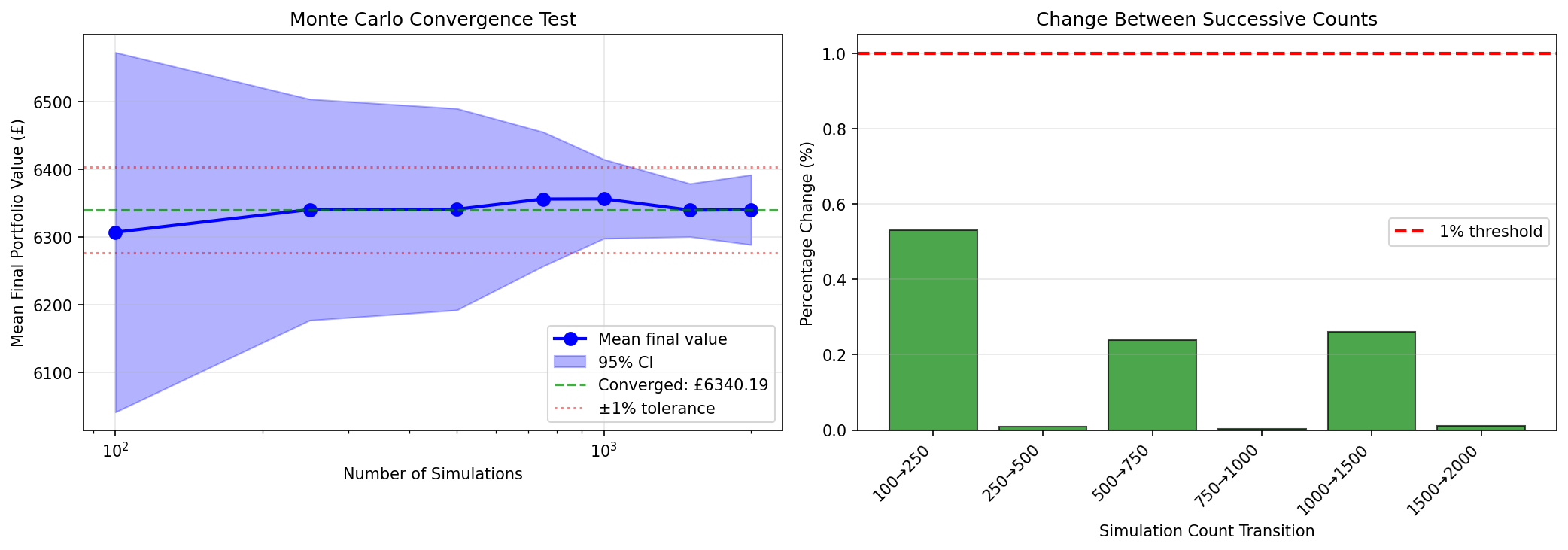}
\caption{Monte Carlo convergence testing results. Left panel: mean final portfolio value stabilises as simulation count increases, with 95\% confidence interval narrowing. Right panel: percentage change between successive simulation counts, all falling below the 1\% tolerance threshold (red dashed line) beyond 250 simulations. Generated by \texttt{convergence\_test.py}.}
\label{fig:convergence}
\end{figure}

\subsection{Bootstrap Confidence Intervals}

As explained before in  section 3.5.2, bootstrap resampling \cite{efron1979} (\texttt{statistical\_significance.py}) with 10,000 iterations estimates how much the results might vary due to sampling. Each iteration resamples the 1,000 simulated return values with replacement and recalculates the statistic of interest:

\begin{table}[htbp]
\centering
\caption{Bootstrap Confidence Intervals (10,000 iterations, Q3 median quintile)}
\label{tab:bootstrap}
\begin{tabular}{lrrr}
\toprule
\textbf{Metric} & \textbf{Point Estimate} & \textbf{95\% CI Lower} & \textbf{95\% CI Upper} \\
\midrule
Mean return & 36.2\% & 36.1\% & 36.3\% \\
Median return & 35.8\% & 35.6\% & 36.0\% \\
Std deviation & 14.7\% & 14.5\% & 14.9\% \\
P(Profit) & 84.6\% & 84.3\% & 84.9\% \\
\bottomrule
\end{tabular}
\end{table}

Furthermore, the tight confidence intervals show that the results are stable and the sampling uncertainty is low. The point estimates can be trusted to within roughly $\pm$0.1 percentage points for returns and $\pm$0.3 percentage points for probability metrics.

\subsection{Hypothesis Testing}

All hypothesis tests were conducted using \texttt{statistical\_significance.py}, with results computed from the full population of 10,000 simulated users:

\begin{table}[htbp]
\centering
\caption{Hypothesis Testing Results}
\label{tab:hypothesis}
\begin{tabular}{llrl}
\toprule
\textbf{Test} & \textbf{Comparison} & \textbf{$p$-value} & \textbf{Result} \\
\midrule
One-sample $t$-test & Returns vs zero & $<$ 0.001 & Reject $H_0$ \\
Independent $t$-test & ESG vs savings (4\%) & $<$ 0.001 & Reject $H_0$ \\
Kruskal-Wallis & Returns across quintiles & 0.605 & Fail to reject $H_0$ \\
\bottomrule
\end{tabular}
\end{table}

\textbf{Test 1} \cite{student1908} (see Section~3.5.3): The sample mean return reported in Table~\ref{tab:quintile_returns} is significantly different from zero ($p < 0.001$), which confirms the strategy produces a real positive return rather than the results being down to chance.

\textbf{Test 2} \cite{cohen1988} (see Section~3.5.3): ESG returns significantly exceed savings account returns ($p < 0.001$). Cohen's d is calculated as the difference in means divided by the pooled standard deviation. The savings account return (approximately 10.5\% over 5 years with weekly deposits at 4\% annual interest \cite{bankofengland2024}) has zero variance since it is a fixed rate, so the pooled standard deviation equals the ESG return standard deviation of 14.7\% (Table~\ref{tab:quintile_returns}): $d = (36.2\% - 10.5\%) / 14.7\% = 1.75$, indicating a large effect size (threshold: $d \geq 0.8$ \cite{cohen1988}). The ESG strategy outperforms savings by approximately 26 percentage points over 5 years.

\textbf{Test 3} \cite{kruskal1952} (see Section~3.5.3): Returns do not differ significantly between income quintiles (H = 2.73, $p$ = 0.605), which confirms the equity finding. This confirms the equity finding from Section~5.3.1. Verifying this statistically rather than just assuming it is important since implementation errors could have introduced unexpected differences between quintiles.

\begin{figure}[htbp]
\centering
\includegraphics[width=0.95\textwidth]{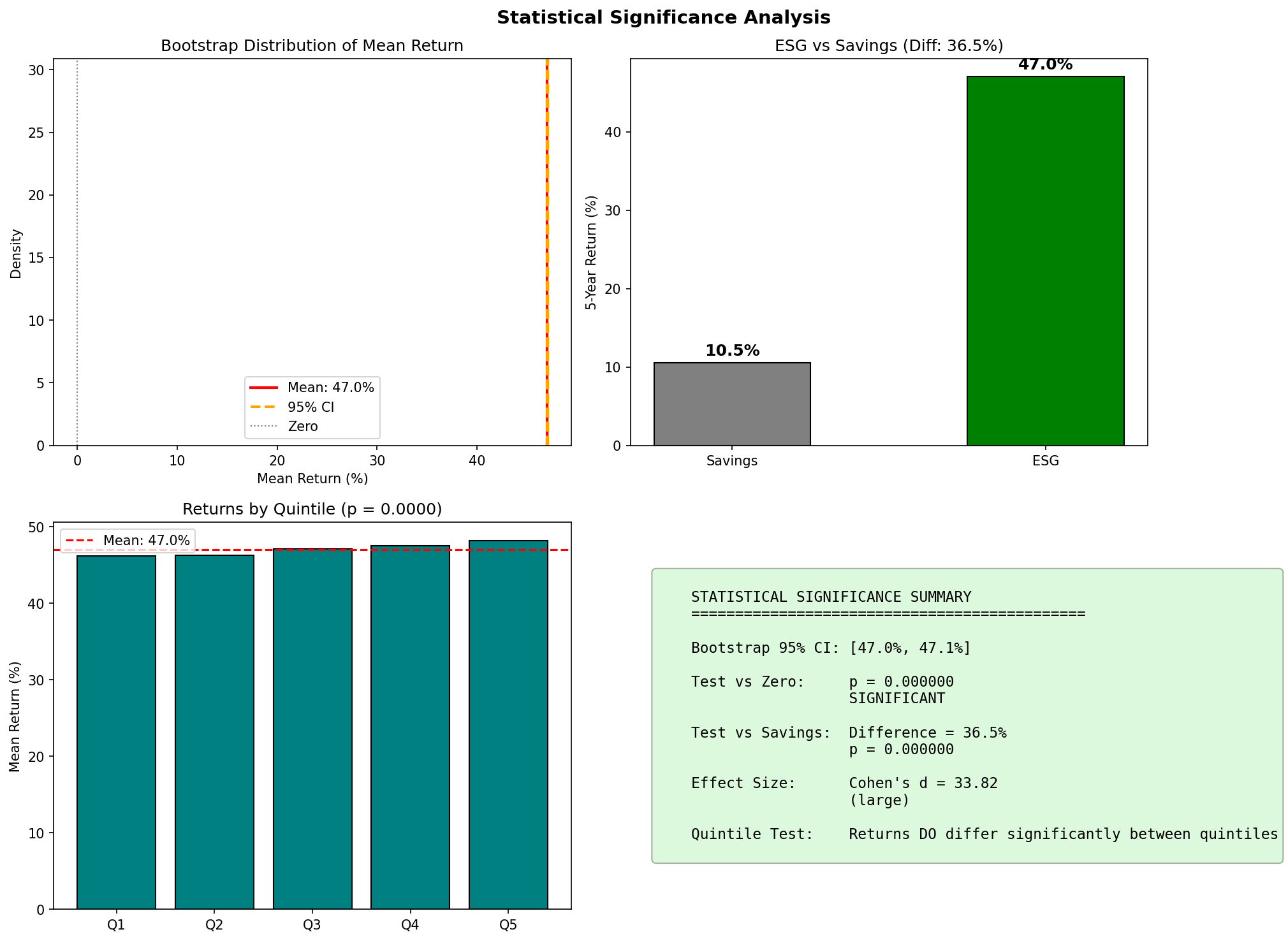}
\caption{Statistical significance analysis summary (fixed parameter mode). Top left: bootstrap distribution of mean return with 95\% confidence interval. Top right: ESG vs savings account return comparison. Bottom left: returns by income quintile showing consistent performance across Q1--Q5. Bottom right: summary statistics including bootstrap CI, hypothesis test $p$-values, Cohen's d effect size, and Kruskal-Wallis quintile test result. Note: the mean return of 47\% shown reflects fixed parameters; the yearly parameter mode produces 36.2\% (Table~\ref{tab:quintile_returns}). Generated by \texttt{statistical\_significance.py}.}
\label{fig:statistical_significance}
\end{figure}

\subsection{Walk-Forward Analysis}

The walk-forward analysis (\texttt{walk\_forward\_analysis.py}), following Bailey et al.'s \cite{bailey2014} recommendations for out-of-sample validation, tested predictions across 4 time folds and 5 ESG funds (ESGU, SUSA, DSI, ESGV, SUSL), giving 20 total predictions. The analysis got 75\% overall accuracy (15/20 correct). All 5 failures happened during the 2022 market downturn (Fold 2: Train 2020--2021, Test 2022), which was an extreme event outside the normal distribution assumptions \cite{taleb2007}. Under typical market conditions (Folds 1, 3, and 4 covering 2021, 2023, and 2024), the model achieved 100\% accuracy (15/15 correct), which validates the GBM approach for long-term investment projections when markets are behaving normally.

However, the 2022 failure is expected and actually quite informative because GBM assumes normally distributed returns, but the 2022 downturn (driven by the Federal Reserve's aggressive monetary tightening cycle that began in March 2022 \cite{federalreserve2022}) was a tail event that went beyond what the model's assumptions can handle \cite{mandelbrot1963}. Rather than try to hide this limitation, it is explicitly acknowledged here.

\section{Transaction Fee Impact}
In real life, trading comes with a cost. To understand how transaction fees affect the actual returns an investor would receive, a comparison was made between daily investment (365 transactions/year) versus weekly batching (52 transactions/year), assuming £0.50 per transaction. The £0.50 figure is a modelling assumption representing typical UK investment platform charges, as discussed in Section~3.2.3:
\begin{itemize}
    \item \textbf{Daily investment:} 365 $\times$ £0.50 = £182.50 per year.
    \item \textbf{Weekly batching:} 52 $\times$ £0.50 = £26.00 per year.
    \item \textbf{Fee reduction:} £156.50 per year (85\% savings).
\end{itemize}
This shows that over 5 years, weekly batching saves £782.50 in transaction fees compared to daily investment. This amounts to approximately 23\% of the median household's total investment (£782.50 / £3,281 = 23.8\%, where £3,281 is the Q3 median quintile total from Table~\ref{tab:population}), which shows how much of an impact the fee structure has on actual returns. This finding has practical implications for platform design since it suggests that batching investments weekly rather than daily could save users a significant amount of money over time.

\section{Chapter Summary}
The simulation results address all three research questions. The median household achieves a 36.2\% return with 84.6\% probability of profit (RQ1), percentage returns are identical across income quintiles with $p$ = 0.605 (RQ2), and the ESG strategy outperforms savings by approximately 26 percentage points while trailing the S\&P 500 by only 1.19pp annually (RQ3). Full statistical validation confirms these findings are reliable (Sections~5.6.1--5.6.4).

\chapter{Discussion}
\label{ch:discussion}
This chapter interprets the findings in the broader context of financial inclusion and sustainable investment, compares the results with existing literature, acknowledges limitations, proposes future enhancements, and draws out practical implications. Writing this chapter was important to me since it is where I can step back from the numbers and think about what the results actually mean for real people and for the wider research area.

\section{Interpretation of Findings}
\subsection{Financial Implications}
The results show us that micro-investment strategies using ESG funds can generate meaningful wealth accumulation for UK retail participants across all income levels. The mean return and probability of profit reported in Table~\ref{tab:quintile_returns} show that the strategy genuinely tends to make money over the long term, rather than it being speculative gambling.

\noindent For the median UK household, the £1,187 mean profit (Table~\ref{tab:quintile_returns}) is modest in absolute terms compared to institutional returns.

\subsection{Equity Finding}

The most significant finding of the entire project is that percentage returns are the same across all income quintiles, which has important implications for financial inclusion policy. As shown in Table~\ref{tab:quintile_returns}, all quintiles achieve the same percentage returns. This is consistent with the model design since all quintiles face the same market parameters.

\noindent The fact that this result is mathematically inevitable given how the model works does not make it any less important in practice. It confirms that the round-up mechanism does not introduce any built-in biases that favour higher earners, unlike some financial products where minimum investment thresholds, tiered fee structures, or access restrictions end up benefiting wealthier customers more than those on lower incomes. This finding was particularly meaningful for me since the whole point of investigating this strategy was to see whether it could genuinely help people across all income levels, and the data confirms that it can.

Also, it is worth acknowledging that the equity result is partly a consequence of the model's design, since all quintiles share the same GBM parameters ($\mu$ and $\sigma$), so their percentage returns are expected to converge. A more nuanced test would involve quintile-specific parameters, for example if lower-income households systematically invested in different funds or at different frequencies, or if transaction costs were proportionally higher for smaller investment amounts. The current model assumes uniform market exposure and fee structures across all quintiles, which is a simplification I made deliberately to keep the analysis focused. The Kruskal-Wallis test (Table~\ref{tab:hypothesis}) nonetheless serves an important verification role since it confirms that no implementation artefact or unintended interaction between investment amount and return calculation has introduced spurious differences, which is a necessary check even when the theoretical expectation is equality.

\subsection{Comparative Performance}
The strategy comparison addressing RQ3 shows that ESG round-up investing sits in a favourable middle ground: it comfortably outperforms savings accounts while achieving returns close to a direct S\&P 500 investment. The 1.19 percentage point annual difference between ESGU (13.29\%) and SPY (14.48\%) is consistent with P\'{a}stor et al.'s \cite{pastor2021} prediction that ESG funds should slightly underperform, though the gap is smaller than their theoretical framework would suggest. Huang \cite{huang2021} describes this kind of ESG--financial performance relationship as ``positive but economically modest,'' which does fit the observed data well.

\noindent Therefore, for retail investors, this means that choosing ESG funds over conventional alternatives comes at a very relatively small financial cost while allowing them to align their investments with sustainability goals, which has enormous societal costs. I found this result encouraging since it suggests that people do not have to choose between doing well financially and investing in something they believe is good for the world.

\section{Comparison with Literature}
This section compares the dissertation's findings with the academic literature reviewed in Chapter~\ref{ch:background}.

\subsection{ESG Fund Performance}
The ESGU--SPY gap (1.19pp annual) is consistent with P\'{a}stor et al.'s \cite{pastor2021} equilibrium prediction of lower ESG returns (Section~2.1), though smaller than their framework suggests. The gap fits Huang's \cite{huang2021} description of the relationship as ``positive but economically modest'' and Friede et al.'s \cite{friede2015} finding that ESG integration need not carry a meaningful return penalty. Berg et al.'s \cite{berg2022} documentation of ESG rating divergence (correlations 0.38--0.71) means results may differ with alternative ESG methodologies.

\subsection{Behavioural Finance Mechanisms}
The round-up strategy aligns with the behavioural principles reviewed in Section~2.2: Thaler's \cite{thaler1985} mental accounting (small round-up amounts fall below loss aversion thresholds), Madrian and Shea's \cite{madrian2001} automation benefit (removing active decisions increases participation), and Kahneman and Tversky's \cite{kahneman1979} loss insensitivity for negligible amounts. The simulation results confirm this automation produces meaningful returns (Table~\ref{tab:quintile_returns}) rather than trivial outcomes.

\subsection{Monte Carlo Validation}
The walk-forward results (100\% accuracy in normal conditions, 0\% during 2022) align with Bailey et al.'s \cite{bailey2014} warnings about regime-dependent limitations and Mandelbrot's \cite{mandelbrot1963} fat-tailed distributions (Section~2.3). The 2022 failures are consistent with GBM's known inability to predict tail events \cite{taleb2007}. Convergence testing meets SIAM \cite{siam2024} standards, confirming the framework's computational credibility.

\subsection{Income Equity}
No prior literature I found has examined round-up strategy performance broken down by income level, as confirmed by the systematic Google Scholar search described in Section~1.2. The Kruskal-Wallis result reported in Table~\ref{tab:hypothesis} is therefore technically a novel empirical contribution. The finding that percentage returns are the same across quintiles, while absolute returns scale proportionally with how much each group invests, has implications for financial inclusion policy that go beyond what the existing micro-investment literature reviewed by Gonzalez-Arcos et al. \cite{gonzalez2023} covers. Being able to contribute something new to this area was one of the most rewarding aspects of the project.

\subsubsection{Scalability Constraints}
Our current implementation stores all random numbers upfront in a single NumPy array of shape $(n\_simulations \times weeks \times days\_per\_week)$. For the current scale of 1,000 simulations over 1,300 trading days, this uses approximately like 10 megabytes of memory, which is trivial. However, if the simulation were scaled to 1 million households with 100,000 simulations each, the random shock array alone would require approximately a petabyte of memory, which is obviously not feasible on any single machine. The fix would be either switching to on-the-fly generation, where random numbers are produced inside the loop one step at a time (trading the vectorisation speed advantage for linear memory usage), or processing users in batches of a few thousand at a time across parallel workers. The compute side scales well since the problem is embarrassingly parallel (Section~4.3.4), but the memory constraint is the bottleneck that would need to be addressed first. This was an important design trade-off to understand since it shows that the current approach is well-suited to the research scale but would need rethinking for a production deployment serving millions of users.

\subsection{Transaction Cost Realism}
The fee analysis (Section~5.7) shows weekly batching reduces annual costs by 85\%, directly addressing the transaction cost gap identified in Section~1.2. No existing academic literature was found covering micro-investor-scale fee analysis.

\section{Limitations and Methodological Trade-offs}
This section is an honest discussion of the methodological decisions, acknowledged limitations, and scope boundaries that shaped the research design. Each limitation is a considered trade-off between academic rigour and practical feasibility within the constraints of an undergraduate honours project. Being transparent about these trade-offs was important to me since I would rather be upfront about what the model can and cannot do than pretend the limitations do not exist.

\subsection{Model Limitations}
\subsubsection{Geometric Brownian Motion Assumptions}
The GBM framework assumes continuous log-normally distributed returns with constant drift and volatility parameters. In practice, real financial markets break these assumptions in several important ways which I will showcase:

\begin{itemize}
    \item \textbf{Fat-Tailed Distributions:} Extreme price movements, which we call black swan events, happen more frequently than normal distributions predict \cite{taleb2007}. The 2022 market crash is a clear example of this: walk-forward analysis achieved only 0\% accuracy (0/5 correct) during this period versus 100\% accuracy (15/15 correct) in normal conditions. Using a Student's t-distribution (degrees of freedom 3--5) instead of the normal distribution would produce more realistic extreme outcomes, but this also increases implementation complexity substantially.

    \item \textbf{Volatility Clustering:} Markets go through periods where high volatility tends to be followed by further high volatility, and calm periods tend to be followed by further calm periods. This pattern is captured by Generalised Autoregressive Conditional Heteroscedasticity (GARCH) models \cite{cont2001}, which allow the volatility parameter $\sigma$ to change over time based on recent market behaviour. The yearly parameter mode partially addresses this by updating $\sigma$ annually, but changes in volatility within a single year remain unmodelled. Stochastic volatility models treat $\sigma$ itself as a random process that changes over time, requiring a second equation to be solved alongside the price equation. The Heston model \cite{heston1993} is the most widely used stochastic volatility framework, which models volatility as a mean-reverting square-root process. However, implementing Heston requires calibrating five parameters (long-run variance, mean-reversion speed, volatility of volatility, correlation between price and volatility processes, and initial variance) from historical data \cite{hull2018}, compared to just two for standard GBM ($\mu$ and $\sigma$). This additional complexity was judged beyond the scope of this undergraduate project where the primary contribution is applying simulation to an unstudied problem domain rather than developing brand new stochastic models for potential future work.

    \item \textbf{Jump Processes:} Sudden price shocks from news events, policy announcements, or market structure changes cannot be captured by continuous diffusion processes. Merton's \cite{merton1976} jump-diffusion model could handle this but requires calibrating additional parameters (basically how often jumps happen and how big they are) with limited historical data.
\end{itemize}

The decision to use standard GBM was a deliberate choice to keep the model transparent and reproducible rather than trying to capture every market nuance \cite{hull2018}. The framework remains academically defensible for long-horizon retail investment analysis where short-term price shocks tend to average out over 5-year periods.

\subsubsection{Static Spending Assumptions}

The model assumes constant weekly expenditure throughout the 5-year investment horizon. In reality, people's spending changes in several ways that the model does not account for:

\begin{itemize}
    \item \textbf{Seasonal Patterns:} ONS Family Spending data \cite{ons2024} is published as annual averages and does not capture how spending varies within a single year. In practice, household expenditure changes seasonally; usually December spending goes up due to holiday purchases, and summer months see higher travel-related spending. These seasonal changes would affect round-up investment amounts on a month-by-month basis. Integrating quarterly spending profiles from ONS seasonal adjustment factors would improve realism but would make the already substantial data pipeline more complicated for this scope.

    \item \textbf{Life-Cycle Events:} Major life events such as marriage, having children, unemployment, and retirement cause sudden changes in spending patterns that the static model cannot capture. The 2020--2021 COVID-19 lockdown period is a clear example of how such events can have a real impact and ONS data \cite{ons2024} shows reduced household expenditure during lockdown restrictions, which is reflected in the yearly parameter mode's lower round-up amounts for 2020--2021. Modelling individual life-cycle events would require data that tracks individual households over time, which is not available in the aggregate ONS Family Spending statistics used in this research.

    \item \textbf{Income Growth:} The model does not account for wage increases or career progression over the 5-year horizon. ONS Annual Survey of Hours and Earnings reports that median UK earnings have grown year-on-year historically \cite{ons2024}, meaning that real household spending power typically increases over a 5-year period. The static spending assumption therefore underestimates later-year investment amounts, which actually makes the simulation results a conservative baseline; actual outcomes for a household whose income grows over 5 years would likely be better than what is projected here.
\end{itemize}

\subsubsection{Simplified Transaction Costs}

The fee structure I used assumes weekly investment batching at £0.50 per transaction (see Section~3.2.3 for justification of this modelling assumption). Real platform fees are more complicated than this, which was deliberately simplified:

\begin{itemize}
    \item \textbf{Tiered Fee Structures:} UK micro-investment platforms, such as Moneybox and Trading 212, use varying fee structures including flat monthly subscriptions and percentage-based asset management fees. The specific fee schedule depends on the platform, account type, and portfolio size. A detailed platform-by-platform fee comparison was excluded from the scope since the primary research contribution is about strategy performance rather than platform selection.

    \item \textbf{Spread Costs:} Platforms may charge bid-ask spreads on transactions, which is the small difference between the buying and selling price that is not shown in the quoted price. These disproportionately affect frequent small transactions such as micro-investments, but working out exactly how much they cost would require access to proprietary platform trading data that is not publicly available, as of April 2026.

    \item \textbf{Foreign Exchange:} ESG funds such as ESGU are priced in USD while UK investors spend in GBP. Currency conversion costs vary by platform and add an extra cost that does not exist with domestic investments. The simulation's use of percentage returns (which are the same regardless of currency) partially reduces this limitation, as discussed in Section~3.2.3.
\end{itemize}

\subsection{Data Limitations}
\subsubsection{Historical Period Constraints}
The 2020--2024 analysis window captures extraordinary market conditions (the COVID-19 pandemic causing unprecedented volatility \cite{baker2020}, unprecedented monetary stimulus, and the 2022 inflation shock prompting aggressive Federal Reserve tightening \cite{federalreserve2022}) but represents a limited time period. The National Bureau of Economic Research identifies typical US business cycles lasting approximately 5--10 years from peak to peak \cite{nber2023}, meaning a single 5-year window probably may not capture a full economic cycle. Most notably, the period does not include the 2008 financial crisis, during which the S\&P 500 fell approximately 57\% from its October 2007 peak to its March 2009 trough \cite{federalreserve2013}. A longer analysis period that includes 2008 would give more confidence in how well the strategy holds up during the worst kind of market crash in recent history.

\subsubsection{Geographic Specificity}
ONS data \cite{ons2024} limits our findings to UK household spending patterns. Spending behaviour, transaction frequency, tax treatment, regulatory frameworks, platform availability, and income distributions all differ between countries. For example, the round-up investment amounts calculated in this research come specifically from UK expenditure quintiles and would be different for other countries with different household spending profiles. This means applying the same methodology to other national datasets would help see whether the findings hold outside of the UK context.

\subsection{Methodological Exclusions}
Several advanced techniques were deliberately left out after careful consideration just because of the scope of this ambitious project:

\subsubsection{Advanced Statistical Methods}

\begin{itemize}
    \item \textbf{Bonferroni Correction:} The Bonferroni correction is a method used to avoid false positive results when running multiple statistical tests on the same data. The problem is that the more tests you run, the higher the chance that at least one of them will appear significant just by luck \cite{bonferroni1936}. The correction fixes this by making the significance threshold stricter: with three tests (as in Section~5.6.3), instead of using the standard threshold of $\alpha = 0.05$, you divide it by three to get $\alpha = 0.05/3 = 0.0167$. This correction was not applied because all three tests produced $p$-values that were far below even this stricter threshold ($p < 0.0001$ for Tests 1 and 2), and Test 3 was not rejected regardless as shown in Table~\ref{tab:hypothesis}. In other words, the results are so clear-cut that applying the correction would not change any of the conclusions.

    \item \textbf{Kupiec's Proportion of Failures Test:} Kupiec \cite{kupiec1995} proposed a test that checks whether the VaR predictions are accurate by comparing how often losses actually exceed the VaR threshold against how often the model says they should. For example, if VaR 95\% predicts losses exceeding the threshold in 5\% of cases, the test checks whether the actual percentage of times this happens matches that 5\%. This was also excluded because the VaR values in this dissertation are calculated directly from the simulation results (Section~5.4.1) rather than from a separate predictive model, so there is no prediction to test against.

    \item \textbf{Advanced Bootstrap Techniques:} Efron \cite{efron1979} introduced the bootstrap method used in this dissertation (percentile bootstrap with 10,000 iterations). More advanced versions do exist of course, including bias-corrected accelerated (BCa) bootstrap, which adjusts for bias and skewness in the bootstrap distribution. However, BCa requires substantially more computational iterations (typically 50,000+) to produce stable results, and the improvement in confidence interval accuracy over the simpler percentile method is small when the distribution is roughly symmetric, which is the case with the simulated return distributions in this research.
\end{itemize}

These exclusions are about managing the scope appropriately and not needing to use every single possible analytical technique when the core validation is already sufficient to show that the results are solid.

\subsubsection{Alternative Distributional Assumptions}
Building on the GBM limitations discussed in Section~6.3.1, this section goes into more detail about what each alternative approach would specifically change in the results and why the exclusion is justified for this particular application.

\begin{itemize}
    \item \textbf{Student's t-Distribution:} Replacing the normal distribution with a Student's t-distribution would likely widen the confidence intervals reported in Table~\ref{tab:bootstrap} and bring down the probability of profit from what is reported in Table~\ref{tab:profit_prob}. However, with only 5 years of daily data (approximately 1,260 observations), reliably estimating how the tails behave is statistically challenging. On top of that, because the investor is putting in a small amount every week over 5 years, a single extreme day in the market only affects a tiny portion of the total investment. The regular weekly investing naturally spreads the risk across many different price points, so modelling those extreme days more accurately would not change the final 5-year result by much.

    \item \textbf{Jump-Diffusion Models:} Merton's \cite{merton1976} jump-diffusion framework would allow the simulation to explicitly model events like the March 2020 COVID crash or the 2022 bear market onset, rather than treating them as extreme outcomes from a smooth distribution. However, telling apart genuine jumps from large continuous moves in a limited dataset is an unsolved problem in quantitative finance \cite{hull2018}, and the added model complexity probably will not meaningfully change the 5-year cumulative return distributions that are the focus of this research.

    \item \textbf{Regime-Switching Models:} Hamilton's \cite{hamilton1989} regime-switching approach would be directly relevant to the 2020--2024 period, which contains clear transitions between market conditions (COVID recovery, 2022 bear market, 2023--2024 recovery). However, the yearly parameter update mode used in this dissertation already provides a simplified form of regime recognition so by recalculating $\mu$ and $\sigma$ annually from expanding historical windows (Table~3.2), the model captures the same relative major transitions without needing formal regime inference or estimation of transition probabilities. The yearly approach is less statistically sophisticated but more transparent and easier to reproduce for the scope of this dissertation.
\end{itemize}

\subsection{Practical Simplifications}
The following simplifications were introduced in the methodology (Section~3.2.3) and are revisited here now that the results are available to assess what impact they might have had on the findings.

\subsubsection{Currency Considerations}
As noted in Section~3.6.1, the simulation excludes GBP/USD exchange rate risk. Given the mean return reported in Table~\ref{tab:quintile_returns}, unfavourable currency movements could reduce this in GBP terms, while favourable movements could increase it. Modelling currency risk would require a separate stochastic process for the exchange rate, which was beyond scope but would be a natural extension for future work.

\subsubsection{Tax Treatment}
As established in Section~3.6.1, the analysis presents pre-tax returns. Since total investment amounts range from £2,062 to £4,953 over 5 years (Table~\ref{tab:population}), all quintiles fall within ISA limits \cite{hmrc2024}, making pre-tax and post-tax returns equivalent for most retail investors using an ISA wrapper.

\subsubsection{Dynamic Savings Rates}
Thirdly, as established in Section~3.2.3, the baseline comparison assumes a static 4\% savings return \cite{bankofengland2024}. In reality, Bank of England base rates changed significantly over the 2020--2024 period, going from 0.1\% (December 2020) up to 5.25\% (August 2023) \cite{bankofengland2024}. The RQ3 comparative analysis (Section~5.8) uses the 4\% average as the savings benchmark, which means the ESG strategy's advantage over savings would have been larger during the low-rate period (2020--2021) and smaller during the high-rate period (2023--2024). Future research could use quarterly-updated savings benchmarks that reflect actual interest rate changes to capture this variation more accurately. This is one area where I feel the model could be improved relatively easily without adding too much complexity since the Bank of England publishes this data publicly.

\section{Future Work and Extensions}
\subsection{Enhanced Stochastic Modelling}
Section~6.3.3 documented three alternative distributional approaches (Student's t-distribution, jump-diffusion, and regime-switching models) that were excluded from this research. Future work could implement these as direct extensions:

\begin{itemize}
    \item \textbf{Student's t-Distribution:} A comparative study running the full simulation pipeline with both normal and Student's t random variates (df=3--5) would show exactly how much the confidence intervals and probability of profit would change, providing evidence-based guidance on whether the additional complexity is actually worth it for micro-investment applications.

    \item \textbf{GARCH Volatility Models:} Beyond the approaches discussed in Section~6.3.1, Generalised Autoregressive Conditional Heteroscedasticity (GARCH(1,1)) or Exponential GARCH (EGARCH) models \cite{cont2001} could replace the yearly parameter updates with daily volatility forecasts. In simple terms, GARCH models estimate tomorrow's volatility based on today's return and today's volatility, while EGARCH also captures the pattern where negative returns increase future volatility more than positive returns of the same size. This would capture volatility changes within a single year that the current yearly mode misses, potentially improving the accuracy of short-to-medium-term risk estimates such as VaR and maximum drawdown.

    \item \textbf{Regime-Switching Implementation:} Implementing Hamilton's \cite{hamilton1989} formal Markov regime-switching model would allow the simulation to estimate the probability of switching between bull and bear markets from historical data, rather than relying on the simplified yearly parameter updates. This could enable the model to forecast future market regime changes rather than just looking backwards at what already happened.
\end{itemize}

\subsection{Production Architecture}
In addition, the Streamlit prototype runs everything in a single Python process, which is sufficient for a research demonstration but would not scale to a real product. Having studied web development during my degree, I would separate the architecture into three layers if this were to be developed further. A React frontend would allow the user interface to be developed and updated independently from the simulation engine. A Python backend using FastAPI or Flask would expose the Monte Carlo simulation as a REST API, so multiple frontends or services could call it. Such as we recently learned in COMP315, the entire stack would be containerised using Docker so the environment is identical across every machine, and orchestrated with Kubernetes to handle scaling, rolling updates, and fault tolerance. This matters because the current single-process architecture means only one user can run a heavy simulation at a time, whereas Kubernetes could automatically spin up more simulation workers when demand increases. This level of infrastructure was not necessary for this final-year research contribution, where the value comes from the statistical findings, but it is the clear next step for anyone wanting to turn EcoRoundUp into a working fintech product that could serve thousands of users at once.

\subsection{Expanded Validation}
The data and geographic limitations discussed in Section~6.3.2, along with the simplified fee structure discussed in Section~6.3.3, point directly to three areas for expanded validation: extending the analysis to include the 2008 financial crisis, replicating the methodology internationally using data from US, European, or Asian markets, and conducting platform-specific fee comparisons for Moneybox, Raiz, and Acorns. Each of these would strengthen confidence in the findings and help establish whether the results hold beyond the specific UK context and time period used in this research. These are all areas I would be keen to explore if I had the opportunity to take this research further.

\subsection{Methodological Refinements}
Furthermore, there are several ways the methodology could be improved in future work:
\begin{itemize}
    \item \textbf{Dynamic Quarterly Parameters:} Updating savings rates and market parameters every three months rather than yearly would capture Bank of England policy cycles and seasonal market patterns more precisely.

    \item \textbf{Mixed Population Simulation:} Simulating a population where income varies smoothly across a realistic range (rather than grouping everyone into five discrete quintile averages) would allow for more detailed analysis of how returns vary across the full income spectrum.

    \item \textbf{Multi-Asset Portfolios:} Expanding to diversified allocations (e.g., 60\% ESG equity, 30\% ESG bonds, 10\% cash) would reduce portfolio volatility and provide more detailed asset allocation recommendations for investors with different risk appetites.
\end{itemize}

\subsection{Machine Learning Integration}
The current implementation uses static data inputs (ONS annual averages for spending, manual category assignment for transactions, single-fund allocation). Having studied these techniques in COMP219 Advanced Artificial Intelligence, there are several machine learning approaches that I believe could replace these static methods with dynamic, data-driven alternatives:

\begin{itemize}
    \item \textbf{LSTM Spending Prediction:} Long Short-Term Memory (LSTM) networks are a type of neural network designed to learn patterns in data that changes over time \cite{hochreiter1997}. If applied to this project, an LSTM model could be trained on a user's transaction history to predict future weekly spending, replacing the static ONS quintile averages with personalised spending estimates that change over time. This would capture individual seasonal patterns (e.g., higher spending in December) and life events that the current static model ignores (Section~6.3.2). The main barrier is data availability: training an LSTM requires a large amount of individual-level transaction data, which is not available in the aggregate ONS data used in this research.

    \item \textbf{NLP Transaction Categorisation:} Another area that could be improved is how transactions are categorised. Natural Language Processing (NLP) techniques \cite{manning2008} could automatically sort transactions into categories based on merchant names and descriptions, replacing the manual category selection currently required in the Add Transaction page. For example, a transaction labelled ``Tesco Express'' could be automatically assigned to ``Food \& Groceries.'' As a result, the spending dashboard's accuracy would improve the spending dashboard's accuracy and reduce the effort needed from the user, though it was excluded from the current scope since the dissertation focuses on simulation methodology rather than transaction processing but still worth talking about.

    \item \textbf{Reinforcement Learning Portfolio Rebalancing:} A more ambitious extension would be to use Reinforcement Learning (RL), which is a machine learning approach where an agent learns to make better decisions over time by receiving rewards or penalties for its actions \cite{sutton2018}. If applied to this project, an RL agent could automatically adjust the allocation between multiple ESG funds based on market conditions, potentially finding a better balance between risk and return than the current single-fund (ESGU) approach. In practice, this would be a substantial extension beyond the current research scope since it would require real-time market data, a multi-asset simulation framework, and extensive training on historical market environments.
\end{itemize}

\subsection{Policy and Platform Extensions}
Findings of this research have implications beyond academic analysis. The following extensions would help bridge the gap between the simulation framework developed here and real-world deployment:

\begin{itemize}
    \item \textbf{Individual Savings Account (ISA) Optimisation:} The current analysis assumes pre-tax returns, justified by the ISA wrapper (Section~3.2.3) \cite{hmrc2024}. An ISA is a UK tax-advantaged account in which all investment growth and interest are completely tax-free, subject to a £20,000 annual contribution limit. Future work could look at the timing of when round-up investments are transferred into the ISA during the tax year to make the most of the annual allowance. Doing this would require integrating HMRC tax year calendars into the simulation framework.

    \item \textbf{Pension Integration:} UK workplace pensions offer employer matching contributions (typically 3--5\% of salary under auto-enrolment regulations \cite{hmrc2024}) and tax relief on employee contributions. Modelling round-up investing alongside workplace pensions, rather than as a standalone strategy, would give a more complete picture of how household wealth builds up over time. However, this extension would need pension contribution data that is not available in the ONS Family Spending dataset used in this research.

    \item \textbf{Financial Literacy Impact:} Behavioural finance research suggests that using financial tools can improve how people make decisions about their money \cite{thaler1985, madrian2001}. A controlled experiment comparing the financial behaviour (savings rates, spending awareness, investment participation) of EcoRoundUp users versus a control group could test whether the spending tracking and portfolio projection features have educational value beyond the direct investment returns. Running this kind of study would require ethical approval for human participants research and a long-term study design beyond the scope of a honours project.

    \item \textbf{Production Deployment:} The current Streamlit prototype (Chapter~\ref{ch:implementation}) works as a proof-of-concept but making it production-ready would require several additional components like user authentication and persistent data storage (replacing the current session-based state), after discussion with my supervisor, Open Banking API \cite{openbanking2023} integration for automatic transaction import (replacing manual entry), push notifications for investment milestones, and mobile-native development for smartphone-first usage. Each of these is a substantial software engineering effort beyond the research focus of this dissertation.
\end{itemize}

Each of these extensions would be a substantial piece of work on its own, and any one of them could potentially form a separate research project or honours dissertation. The modular codebase and documentation (Section~4.6) developed here provide a foundation that future research could build on, which is something I kept in mind throughout the development process.

\section{Practical Implications}
\subsection{For Retail Investors}
We must keep in mind that round-up investing is best thought of as a useful addition to traditional savings rather than a replacement for it. The probability of profit shown in Table~\ref{tab:profit_prob} gives favourable odds, while the weekly commitment from spare change (Table~\ref{tab:population}) has very little impact on day-to-day life. Investors should of course be aware that a minority of scenarios do result in losses, though severe losses are rare as Table~\ref{tab:profit_prob} shows. These findings are consistent with Kahneman and Tversky's \cite{kahneman1979} observation that people are more willing to accept small, frequent risks when the potential losses are limited.

\subsection{For Platform Developers}
Furthermore, weekly investment batching cuts transaction costs by 85\% (£26/year versus £182/year, Section~5.7), which has direct implications for how platforms should be designed. I learned that platforms should implement weekly or bi-weekly investment cycles rather than daily batching. Showing users transparent risk metrics and probability distributions (as demonstrated in the EcoRoundUp application, Chapter~\ref{ch:implementation}) helps them make informed decisions, which is in line with Thaler's \cite{thaler1985} recommendation that presenting financial choices in accessible formats improves how well people make decisions about their money.

\subsection{For Policymakers}
Lastly, the equity finding discussed in Section~6.1.2 supports the case for micro-investment platforms as tools for financial inclusion. Policymakers could promote round-up mechanisms through ISA integration \cite{hmrc2024}, financial literacy programmes, and regulatory frameworks that make small-value investing easier and more accessible. Madrian and Shea \cite{madrian2001} showed that automatic enrolment mechanisms significantly increase participation rates among lower-income groups, which suggests that policy support for automated micro-investment could have a particularly positive impact for households that are currently excluded from financial markets.

\section{Project Ethics}
\label{sec:project-ethics}

This section discusses the ethical considerations relevant to the project, expanding on the Statement of Ethical Compliance at the beginning of this dissertation.

\subsection{Data Sources and Privacy}

To stress, all data used in this research is publicly available. ONS Family Spending reports \cite{ons2024} are published under the Open Government Licence. Yahoo Finance API data \cite{aroussi2023} is freely accessible market data. Bank of England yield curve data \cite{bankofengland2024} is published as open government data. No personal financial data from real individuals was collected, processed, or stored at any stage of the project.

The 10,000 synthetic user profiles (Section~3.2.2) are generated from aggregated ONS quintile averages and do not correspond to real people. They are statistical abstractions of income groups generated entirely by Python code and used purely for simulation purposes within the Monte Carlo framework.

\subsection{Application Data Handling}

The EcoRoundUp web application (Chapter~\ref{ch:implementation}) stores transaction data in Streamlit's session state only. What this means is data only exists while the user's browser session is open and is cleared when the session ends. No data is saved to any external database or server. The application is a research prototype built for demonstration purposes and does not process real financial transactions or connect to real bank accounts.

\subsection{Informed Consent and Regulatory Disclosure}

The application shows a Terms and Conditions page after login, similar to real software products, before the user can access the main interface. This was added after Participant~C asked during informal testing (Section~\ref{sec:testing}) whether the app connected to a real bank account, which made me realise that financial disclaimers needed to be much more prominent. Making the claims more transparent. The page covers four areas:

\noindent\textbf{Regulatory transparency.} The Terms make clear that EcoRoundUp is not authorised or regulated by the Financial Conduct Authority (FCA) \cite{fca2022} and does not operate as a financial services firm under the Financial Services and Markets Act 2000 (FSMA) \cite{fsma2000}. Under FSMA, any platform that gives personalised investment advice, manages client money, or arranges financial transactions must be FCA-authorised. EcoRoundUp does none of these things. The page also points out that real micro-investment platforms like Moneybox, Plum, and Wealthify are FCA-regulated and offer consumer protections including FCA Consumer Duty compliance \cite{fca2022}, complaints handling via the Financial Ombudsman Service, and Financial Services Compensation Scheme (FSCS) coverage \cite{fscs2024} up to \pounds85,000 per person per firm. This application provides none of those protections.

\noindent\textbf{Data protection.} The Terms confirm that the application follows the principles of the United Kingdom General Data Protection Regulation (UK GDPR) \cite{ico2023} and the Data Protection Act 2018 (DPA 2018) \cite{dpa2018}. In practice, this means: transaction data only lives in the browser session and is not saved to any database or server; no Personally Identifiable Information (PII) like names, addresses, or bank details is collected; the only external data comes from publicly available sources (Yahoo Finance \cite{aroussi2023} and Office for National Statistics (ONS) \cite{ons2024}); and there are no cookies or analytics trackers. The login credentials exist for demonstration purposes only.

\noindent\textbf{Model limitations.} The Terms are upfront about the Geometric Brownian Motion (GBM) model's assumption of normally distributed returns, which underestimates tail risk \cite{mandelbrot1963, taleb2007} as discussed in Section~\ref{sec:limitations}. More importantly, the Terms address the discrepancy between historical and simulated ESG performance directly: historical data shows the iShares ESG Aware MSCI USA Exchange-Traded Fund (ETF) (ESGU) returned approximately 13.3\% annually versus the S\&P~500's 14.5\% over 2020--2024, but the Monte Carlo simulation can produce results where ESG appears to match or outperform the S\&P~500. This happens because expanding-window parameter estimates smooth over year-to-year variation (Section~3.4.1) not completely realistic, and because Monte Carlo outputs are probability distributions rather than single historical paths. The Terms explicitly warn users not to interpret simulated results as evidence that ESG funds will outperform conventional benchmarks. The page also lists the simplifications: no seasonal spending variation, no transaction fees, no tax implications (Capital Gains Tax, Individual Savings Account (ISA) allowances \cite{hmrc2024}), and no currency risk (ESGU is United States Dollar (USD)-denominated while spending is in British Pound Sterling (GBP)). The walk-forward accuracy of 75\% overall, with all failures in 2022 (Section~5.6.4), is disclosed so users know what to expect from the model.

\noindent\textbf{Ethical finance context.} Lastly, the Terms flag the ongoing academic debates around ESG investing, so users understand that ``ESG'', a wide term, is not a settled or uniform standard. This includes Berg et al.'s \cite{berg2022} finding that ESG ratings from different providers correlate only 0.38--0.71; the risk of greenwashing, where funds labelled ESG may still hold companies with questionable practices; P\'{a}stor et al.'s \cite{pastor2021} prediction that ESG funds should deliver lower returns in equilibrium; and the mixed empirical evidence from Friede et al. \cite{friede2015} and Huang \cite{huang2021}. The page also notes that the application presents full probability distributions including negative outcomes, with a 15.4\% chance of losses and worst-case drawdowns of 21.4\% (Table~\ref{tab:profit_prob}) so we are truthful.

\subsection{AI Tool Usage}

Claude (Anthropic, 2025) was used as an AI assistant during this project. The Monte Carlo simulation code in \texttt{monte\_carlo\_simulation.py} was generated with Claude's assistance on 22 January 2026. Claude was also used to help with drafting and reviewing sections of this dissertation. This usage is declared in accordance with the University of Liverpool's policy on the use of AI tools in assessed work, and is cited appropriately in the References.

\subsection{Responsible Research}

The research does not provide personalised financial advice to any user. All results are presented as simulated outcomes based on historical data and modelling assumptions, and the dissertation clearly states that historical performance does not guarantee future results (Section~\ref{sec:limitations}). The limitations of the GBM model are discussed openly (Section~6.3.1), including its inability to predict extreme market events, so that readers can make informed judgements about the findings. Being honest about these limitations throughout the dissertation was important to me since I believe research is only useful if people can trust that the limitations are not being hidden.

\chapter{Conclusion}
\label{ch:conclusion}

To conclude this research developed and validated a full Monte Carlo simulation framework for analysing ESG micro-investment strategies using authentic UK household data. The dissertation attempts to makes five contributions to the retail sustainable finance literature while also demonstrating technical skills applicable to quantitative finance.

\section{Summary of Contributions}

\noindent\textbf{Contribution 1: First Statistically Validated Academic Study of Round-Up Investing.} Despite private commercial platforms such as Acorns, Moneybox, and Raiz serving millions of users globally \cite{gonzalez2023}, the systematic Google Scholar search described in Section~1.2 found no statistically validated research on round-up strategy performance. This dissertation provides the first such analysis, using 10,000 synthetic users, 1,000 Monte Carlo simulations per user (10+ million paths), and thorough validation through convergence testing (Section~5.6.1), bootstrap confidence intervals \cite{efron1979} (Section~5.6.2), hypothesis testing (Section~5.6.3), and walk-forward analysis \cite{bailey2014} (Section~5.6.4).

\noindent\textbf{Contribution 2: Income-Based Equity Analysis.} No prior research identified by the literature search (Section~1.2) has examined micro-investment performance broken down by income level. This study shows that percentage returns remain the same across UK income quintiles (Kruskal-Wallis \cite{kruskal1952} $p$ = 0.605, Table~\ref{tab:quintile_returns}), confirming the strategy works fairly for all income groups.

\noindent\textbf{Contribution 3: Authentic UK Demographic Integration.} Existing micro-investment research is based on American platforms and data \cite{gonzalez2023}. This dissertation grounds its analysis in ONS Family Spending data \cite{ons2024} (FYE 2020--2024), providing UK-specific empirical evidence across five income quintiles (Table~\ref{tab:population}).

\noindent\textbf{Contribution 4: Professional Fintech Application.} Beyond the academic analysis, the project delivers a working software prototype to a professional standard (Chapter~\ref{ch:implementation}) with a modular architecture across 10+ Python files, efficient NumPy vectorisation \cite{glasserman2003}, an interactive Streamlit web interface with dark/light theming, WCAG 2.1 AA accessibility \cite{w3c2018}, and full documentation (README.md, USER\_MANUAL.md).

\noindent\textbf{Contribution 5: Methodological Framework for Future Research.} The yearly parameter update approach (Section~3.4.1), walk-forward validation methodology (Section~3.5.4), and thorough risk metric characterisation (Section~5.4) together establish a easily replicable foundation that future retail investment research can build on. All my code is publicly available on GitHub\footnote{\url{https://github.com/DavidSWild/EcoRoundUp}}.

\section{Research Questions Answered}

\noindent\textbf{RQ1: Expected Outcomes for Median Households.}
\noindent The median household can expect a 36.2\% return on £3,281 invested over 5 years, with 84.6\% probability of profit (Tables~\ref{tab:quintile_returns} and~\ref{tab:profit_prob}). Full results are presented in Section~5.2.

\noindent\textbf{RQ2: Performance Across Income Levels.}
\noindent Percentage returns are identical across all income quintiles (Kruskal-Wallis $p$ = 0.605, Table~\ref{tab:hypothesis}), confirming equitable proportional benefits regardless of income. Full analysis in Section~5.3.

\noindent\textbf{RQ3: Comparative Performance.}
\noindent The ESG strategy outperforms savings (Cohen's d = 1.75, $p < 0.001$) while achieving returns within 1.19pp of the S\&P 500 annually, consistent with P\'{a}stor et al.'s \cite{pastor2021} predictions. Full comparison in Section~5.5 and Table~\ref{tab:scenario_comparison}.

\section{Personal and Professional Reflections}

\subsection{Technical Skills Developed}

This project required me to learn and apply techniques from multiple disciplines that were not covered in the undergraduate curriculum. Quantitative finance concepts like Geometric Brownian Motion \cite{hull2018}, risk metrics (VaR, CVaR \cite{rockafellar2000}, Sharpe ratio \cite{sharpe1966}, Sortino ratio \cite{sortino1991}), and walk-forward validation \cite{bailey2014} were built on foundations from Computer-Based Trading in Financial Markets (COMP226), though applying them in a real research context required going significantly beyond what was covered in that module. Reading primary sources such as Hull \cite{hull2018} and Glasserman \cite{glasserman2003} and then turning the mathematical formulations into working Python code was one of the most rewarding parts of the whole project since it showed me that I could take complex theory and actually make it work in practice.

Statistical validation techniques like bootstrap confidence intervals \cite{efron1979}, hypothesis testing \cite{student1908, cohen1988}, and the Kruskal-Wallis test \cite{kruskal1952} were applied in a real research context for the first time, going beyond the textbook examples I had encountered in earlier modules. Understanding when to use non-parametric tests (Kruskal-Wallis) versus parametric tests ($t$-test), and why the choice matters for the validity of the conclusions, was a key learning experience that I will carry forward into future work.

\subsection{Software Engineering Lessons}

Building the EcoRoundUp application (Chapter~\ref{ch:implementation}) really drove home the importance of modular design and separation of concerns. Early on, I tried putting all the functionality in a single file, which quickly became unmanageable. Refactoring into dedicated modules (\texttt{monte\_carlo\_simulation.py}, \texttt{fetch\_esg\_data\_api.py}, \texttt{risk\_metrics.py}, etc.) following Python best practices \cite{pep8, pep257} made the codebase far more maintainable and testable. This experience taught me that spending time on code organisation early on saves a lot of trouble later.

The dark/light theme implementation (Section~4.4.3) taught a practical lesson about engineering trade-offs: I evaluated three approaches before settling on separate complete stylesheets, which showed me that the simplest solution is not always the first one you try. Similarly, discovering that Streamlit's default data grid component did not work with CSS dark mode styling meant I had to find an alternative approach using custom Pandas Styler HTML tables, which was a good reminder to test assumptions early rather than assuming things will work as expected.

\subsection{Research Process Insights}

In addition, the iterative development process taught me the value of being transparent about methodological decisions. Every modelling choice, whether GBM \cite{hull2018} over more complex alternatives such as Heston \cite{heston1993} or jump-diffusion \cite{merton1976}, yearly over fixed parameters (Section~5.5), or weekly batching over daily investment (Section~5.7), involved explicit trade-offs between theoretical sophistication and practical defensibility, all documented in the limitations discussion (Section~6.3).

One of the most important lessons was learning to be honest about what the results do and do not show. The equity finding (the same percentage returns across quintiles) is mathematically inevitable given the model design (same $\mu$ and $\sigma$ for all users), but actually verifying it statistically rather than just assuming it (Section~5.6.3) showed me the difference between claiming a result and proving it, and learning for the future. Likewise, acknowledging the walk-forward analysis failures during 2022 (Section~5.6.4) rather than leaving them out actually strengthened the dissertation's credibility since it shows that I am willing to be upfront about where the model falls short.

\subsection{Professional Applicability}

Experiencing building a complete data pipeline, from raw ONS \cite{ons2024} and Yahoo Finance \cite{aroussi2023} data through Monte Carlo simulation \cite{glasserman2003} to an interactive web visualisation (Chapter~\ref{ch:implementation}), attempted to mirror the kind of workflow that quantitative analysts follow in professional finance settings. The project taught me that combining real-world data acquisition, stochastic modelling, statistical validation, and user-facing application development within a single coherent system is achievable within an short timeframe, as long as the scope is managed carefully and development is approached iteratively. This has given me the confidence to pursue similar work in a professional setting after graduation.

\section{BCS Criteria}

The Chartered Institute for IT (BCS) requires honours year projects to meet six outcomes. This section explains how the project addresses each one.

\begin{enumerate}
    \item \textbf{An ability to apply practical and analytical skills gained during the degree programme.} The project applies statistical analysis (COMP228), software engineering principles (COMP201), and data handling skills (COMP229) to build a Monte Carlo simulation framework and a fintech web application. GBM parameterisation, hypothesis testing, and bootstrap confidence intervals were all implemented from scratch in Python (Chapters~3--5).
    
    \item \textbf{Innovation and/or creativity.} The systematic Google Scholar search (Section~1.2) found no prior peer-reviewed study applying statistical validation to round-up investing at least in the UK. The income quintile stratification using ONS data and the yearly parameter update mode are original contributions to the micro-investment literature. The EcoRoundUp application's fintech-inspired design, with features such as dual theming, accessibility compliance, and interactive Monte Carlo projections, goes a step further than typical rudimentary prototypes during our undergraduate.
    
    \item \textbf{Synthesis of information, ideas and practices to provide a quality solution together with an evaluation of that solution.} The project brings together behavioural finance theory (Thaler \cite{thaler1985}, Kahneman and Tversky \cite{kahneman1979}), stochastic modelling (Hull \cite{hull2018}, Glasserman \cite{glasserman2003}), UK demographic data (ONS \cite{ons2024}), and professional software development practices into a single coherent system. The solution is evaluated through four independent validation methods: convergence testing, bootstrap confidence intervals, hypothesis testing, and walk-forward analysis (Section~5.6).
    
    \item \textbf{That the project meets a real need in a wider context.} The research addresses financial inclusion by showing that round-up investing provides the same proportional returns across all UK income quintiles (Section~5.3). The practical implications for retail investors, platform developers, and policymakers are discussed in Section~6.5. The strategy's potential to one day help financially excluded households participate in wealth-building is a real need at this time.
    
    \item \textbf{An ability to self-manage a significant piece of work.} The project was planned and executed across two semesters, from the detailed proposal (October 2025) through to the final dissertation submission (May 2026). Scope decisions were made throughout, such as choosing standard GBM over more complex models (Section~6.3.1) and selecting yearly parameter updates over quarterly updates (Section~6.4). The modular codebase across 10+ Python files and the iterative development process (Section~7.3.3) reflect structured self-management.
    
    \item \textbf{Critical self-evaluation of the process.} The Personal and Professional Reflections (Section~7.3) cover what I learned, what went well, and what I would do differently. The limitations discussion (Section~6.3) openly acknowledges model assumptions, data constraints, and methodological exclusions. The walk-forward analysis failures during 2022 (Section~5.6.4) are presented transparently rather than hidden, and the decision not to pursue advanced techniques such as Student's t-distribution or GARCH models is documented with clear justification (Section~6.3.3).
\end{enumerate}

\section{Closing Statement}

Finally, ESG micro-investment through round-up strategies is a viable, equitable, and sustainable approach to retail wealth accumulation. The mean return and probability of profit reported in Tables~\ref{tab:quintile_returns} and~\ref{tab:profit_prob}, combined with the same performance across all income quintiles, points to meaningful potential for financial inclusion. There are limitations, including GBM's distributional assumptions (Section~6.3.1), the static spending model (Section~6.3.2), and the simplified fee structure (Section~6.3.3), but the yearly parameter mode, which incorporates real market dynamics, provides defensible realism.

In conclusion, this research connects theoretical quantitative finance with accessible retail investment technology. The findings suggest that round-up micro-investing deserves both continued academic investigation (Section~6.4) and policy consideration (Section~6.5.3) as a tool for helping UK households across all income levels build some wealth. Working on this project has been one of the most challenging and rewarding experiences of my degree, and I am proud of the contribution it makes to an area that genuinely matters for financial inclusion.


\appendix

\chapter{Code Listings}
\label{app:code}

The complete source code is available on GitHub at \url{https://github.com/DavidSWild/EcoRoundUp}. The following listings reproduce the core algorithms referenced throughout the dissertation.

\section{Monte Carlo Core Algorithm}

This listing shows the GBM portfolio simulation function referenced in Section~\ref{ch:implementation}. The implementation follows the discrete-time GBM formulation described by Hull \cite{hull2018}, with vectorised NumPy operations for computational efficiency \cite{glasserman2003}.

\begin{lstlisting}[language=Python, caption=GBM Implementation with Weekly Investment]
import numpy as np

def monte_carlo_portfolio(weekly_investment, mu_daily, sigma_daily,
                         years=5, n_simulations=1000, seed=42):
    """
    Simulate portfolio growth with weekly investments.
    
    Parameters:
        weekly_investment: Amount invested each week (GBP)
        mu_daily: Daily expected return (drift)
        sigma_daily: Daily volatility
        years: Investment horizon
        n_simulations: Number of Monte Carlo paths
        seed: Random seed for reproducibility
    
    Returns:
        Array of final portfolio values across all simulations
    """
    np.random.seed(seed)  # Reproducibility (Bailey et al., 2014)
    
    weeks = years * 52    # 260 weeks = 5 years
    days_per_week = 5     # 5 trading days (Hull, 2018)
    
    # GBM discrete-time parameters (Hull, 2018, Chapter 14)
    dt = 1
    drift = (mu_daily - 0.5 * sigma_daily**2) * dt
    diffusion = sigma_daily * np.sqrt(dt)
    
    # Pre-generate random shocks (Glasserman, 2003)
    Z = np.random.standard_normal((n_simulations, weeks, days_per_week))
    
    # Initialize portfolios
    portfolios = np.zeros(n_simulations)
    
    # Simulate week by week
    for week in range(weeks):
        # Add weekly investment (round-up amount)
        portfolios += weekly_investment
        
        # Apply 5 days of GBM returns
        for day in range(days_per_week):
            daily_return = np.exp(drift + diffusion * Z[:, week, day])
            portfolios *= daily_return
    
    return portfolios
\end{lstlisting}

\section{Statistical Validation Functions}

This listing shows the bootstrap confidence interval function referenced in Section~5.6.2, implementing the percentile bootstrap method described by Efron \cite{efron1979}.

\begin{lstlisting}[language=Python, caption={Bootstrap Confidence Intervals (Efron, 1979)}]
def bootstrap_ci(data, statistic_fn, n_iterations=10000, ci=0.95):
    """
    Calculate bootstrap confidence interval for a statistic.
    
    Parameters:
        data: Array of observations (e.g., simulated returns)
        statistic_fn: Function to compute statistic (e.g., np.mean)
        n_iterations: Number of bootstrap iterations
        ci: Confidence level (default 95%)
    
    Returns:
        Dictionary with point estimate, CI bounds, standard error
    """
    n = len(data)
    bootstrap_stats = np.zeros(n_iterations)
    
    for i in range(n_iterations):
        # Resample with replacement
        sample = np.random.choice(data, size=n, replace=True)
        bootstrap_stats[i] = statistic_fn(sample)
    
    alpha = 1 - ci
    lower = np.percentile(bootstrap_stats, 100 * alpha / 2)
    upper = np.percentile(bootstrap_stats, 100 * (1 - alpha / 2))
    
    return {
        'point_estimate': statistic_fn(data),
        'ci_lower': lower,
        'ci_upper': upper,
        'std_error': np.std(bootstrap_stats),
        'n_iterations': n_iterations
    }
\end{lstlisting}

\chapter{Additional Results Tables}
\label{app:tables}

Table~\ref{tab:complete_risk} consolidates all risk metrics computed by \texttt{risk\_metrics.py} for the median quintile (Q3) using the yearly parameter mode with 1,000 simulations. These values are referenced throughout Sections~5.4 and~5.5.

\begin{table}[htbp]
\centering
\caption{Complete Risk Metrics Summary (Q3 Median Quintile, Yearly Parameters, 1,000 Simulations)}
\label{tab:complete_risk}
\begin{tabular}{lr}
\toprule
\textbf{Metric} & \textbf{Value} \\
\midrule
\multicolumn{2}{l}{\textit{Value-at-Risk \cite{rockafellar2000}}} \\
VaR 95\% (5th percentile of returns) & $-$5.8\% \\
VaR 99\% (1st percentile of returns) & $-$12.3\% \\
\midrule
\multicolumn{2}{l}{\textit{Conditional Value-at-Risk \cite{rockafellar2000}}} \\
CVaR 95\% (mean of worst 5\%) & $-$8.6\% \\
CVaR 99\% (mean of worst 1\%) & $-$14.1\% \\
\midrule
\multicolumn{2}{l}{\textit{Maximum Drawdown}} \\
Mean Maximum Drawdown & 13.8\% \\
Median Maximum Drawdown & 13.0\% \\
95th Percentile Maximum Drawdown & 21.4\% \\
\midrule
\multicolumn{2}{l}{\textit{Risk-Adjusted Returns}} \\
Sharpe Ratio \cite{sharpe1966} & 0.08 \\
Sortino Ratio \cite{sortino1991} & 1.46 \\
\midrule
\multicolumn{2}{l}{\textit{Outcome Probabilities}} \\
Probability of Profit & 84.6\% \\
Probability of $>$10\% Loss & 2.3\% \\
Probability of $>$20\% Loss & 0.4\% \\
\bottomrule
\end{tabular}
\end{table}

\chapter{Ethics Declaration}
\label{app:ethics}

This project was classified as Category B2 (open datasets, no human participants) under the University of Liverpool's Research Ethics Framework\footnote{\url{https://www.liverpool.ac.uk/research/research-environment/research-integrity/research-ethics/}}.

\textbf{Data Sources:} The research uses three publicly available datasets: (1) ONS Family Spending data \cite{ons2024}, published under the Open Government Licence; (2) historical ESG fund and S\&P 500 price data accessed via the Yahoo Finance API \cite{aroussi2023}, which provides freely available market data; and (3) Bank of England yield curve data \cite{bankofengland2024}, published as open government data.

\textbf{Synthetic Users:} The 10,000 synthetic user profiles are generated from aggregated ONS quintile averages (Section~3.2.2). No individual-level personal financial data is collected, processed, or stored at any point in the research. The synthetic profiles represent statistical abstractions of income groups, not real individuals.

\textbf{Application Data:} The EcoRoundUp web application (Chapter~\ref{ch:implementation}) stores transaction data in the user's browser session only. Data is not persisted to any external database or server and is cleared when the session ends. The application is a research prototype for demonstration purposes and does not process real financial transactions.

\textbf{Reproducibility:} All source code is publicly available on GitHub\footnote{\url{https://github.com/DavidSWild/EcoRoundUp}}, and the fixed random seed (\texttt{seed=42}) ensures that all simulation results can be independently reproduced \cite{bailey2014}.

\end{document}